\documentclass[aps,prd,nofootinbib,twocolumn,superscriptaddress,preprintnumbers]{revtex4-1}

\usepackage{amssymb}
\usepackage{amsmath}
\usepackage{epsfig}
\usepackage{hyperref}
\usepackage{breakurl}
\usepackage{bm}
\usepackage{color}
\usepackage{tikz}
\usepackage[utf8]{inputenc}
\usepackage[caption=false]{subfig}
\usetikzlibrary{snakes}
\usetikzlibrary{decorations}
\usetikzlibrary{trees}
\usetikzlibrary{decorations.pathmorphing}
\usetikzlibrary{decorations.markings}
\usetikzlibrary{external}
\usetikzlibrary{intersections}
\usetikzlibrary{shapes,arrows}
\usetikzlibrary{arrows.meta}
\usetikzlibrary{calc}
\usetikzlibrary{shapes.misc}
\usetikzlibrary{decorations.text}
\usetikzlibrary{backgrounds}
\usetikzlibrary{fadings}
\usetikzlibrary{tikzmark,calc,arrows,shapes,decorations.pathreplacing}

\usepackage{subcaption}

\makeatletter
\long\def\@makecaption#1#2{%
  \par
  \vskip\abovecaptionskip
  \begingroup
    \small\rmfamily
    \sbox\@tempboxa{%
      \let\\\heading@cr
      \@make@capt@title{#1}{#2}%
    }%
    \@ifdim{\wd\@tempboxa >\hsize}{%
      \begingroup
        \samepage
        \flushing
        \let\footnote\@footnotemark@gobble
        \@make@capt@title{#1}{#2}\par
      \endgroup
    }{%
      \hb@xt@\hsize{\unhbox\@tempboxa\hfil}%
    }%
  \endgroup
  \vskip\belowcaptionskip
}%
\makeatother

\makeatletter
\def\simgt{\mathrel{\lower2.5pt\vbox{\lineskip=0pt\baselineskip=0pt
           \hbox{$>$}\hbox{$\sim$}}}}
\def\simlt{\mathrel{\lower2.5pt\vbox{\lineskip=0pt\baselineskip=0pt
           \hbox{$<$}\hbox{$\sim$}}}}
\def\fig#1{Fig.~\ref{#1}}

\makeatother

\def\spa#1.#2{\left\langle#1\,#2\right\rangle}
\def\spb#1.#2{\left[#1\,#2\right]}
\def\sand#1.#2.#3{%
\left\langle#1{\vphantom1}\right|{#2}\left|#3\right]}%
\def\sandmp#1.#2.#3{%
\left\langle#1{\vphantom1}\right|{#2}\left|#3\right]}%
\def\sandpm#1.#2.#3{%
\left[#1{\vphantom1}\right|{#2}\left|#3\right\rangle}%
\def\sandmm#1.#2.#3{%
\left\langle#1{\vphantom1}\right|{#2}\left|#3\right\rangle}%
\def\sandpp#1.#2.#3{%
\left[#1{\vphantom1}\right|{#2}\left|#3\right]}%

\def\Section#1{\vskip .15 cm 
\noindent {\it #1}}
\newcommand{\be}{\begin{equation}}
\newcommand{\ee}{\end{equation}}

\renewcommand{\imath}{\mathrm{i}}

\renewcommand{\imath}{\mathrm{i}}

\newcommand{\EH}[1]{\textcolor{purple}{#1--EH}}
\newcommand{\MR}[1]{\textcolor{violet}{#1--MR}}
\newcommand{\MS}[1]{\textcolor{orange}{#1--MS}}
\renewcommand{\SS}[1]{\textcolor{blue}{#1--SS}} 
\definecolor{csteal}{RGB}{0,128,128}
\newcommand{\CS}[1]{\textcolor{csteal}{#1--CS}}      
\newcommand{\CSadd}[1]{\textcolor{csteal}{#1}}       

\def\draftnote#1{{\textcolor{red}{\it #1}}}

\def\topbotatom#1{\hbox{\hbox to 0pt{$#1\bot$\hss}$#1\top$}}

\allowdisplaybreaks

\begin{document}

\title{
Binary Black Hole Dynamics at Fifth Order in Newton's Constant }

\author{Zvi Bern}
\affiliation{
Mani L. Bhaumik Institute for Theoretical Physics,
University of California at Los Angeles,
Los Angeles, CA 90095, USA}

\author{Radu~Roiban}
\affiliation{Institute for Gravitation and the Cosmos and 
Institute for Computational and Data Sciences\\
Pennsylvania State University,
University Park, PA 16802, USA}

\author{Michael~S.~Ruf}
\affiliation{
Stanford Linear Accelerator Center, Menlo Park, United States
}

\author{Matteo Sergola}
\affiliation{
Mani L. Bhaumik Institute for Theoretical Physics,
University of California at Los Angeles,
Los Angeles, CA 90095, USA}

\author{Sid~Smith}
\affiliation{School of Mathematics and Hamilton Mathematics Institute, Trinity College, Dublin 2, Ireland}

\author{Matthias Wilhelm}
\affiliation{
Center for Quantum Mathematics, Department of Mathematics and Computer Science,
University of Southern Denmark, Campusvej 55, 5230 Odense M, Denmark
}

\author{Mao Zeng}
\affiliation{Higgs Centre for Theoretical Physics, University of Edinburgh, Edinburgh, EH9 3FD, United Kingdom}

\begin{abstract}
We present the complete impulse at the fifth post-Minkowskian order, including both conservative and dissipative contributions, thereby determining the scattering angle and total radiated energy in relativistic nonspinning black-hole encounters to $\mathcal{O}(G^5)$. We use an efficient integration-by-parts algorithm, incorporating insights from computational algebraic geometry and machine learning. This algorithm aligns well with relativistic worldline methods and allows us to overcome one of the main obstacles in ongoing post-Minkowskian computations, enabling the complete integral reduction to be run on a personal computer, rather than requiring supercomputers.
We express the result analytically in terms of Chen iterated integrals whose kernels involve functions related to elliptic and Calabi--Yau geometries.
Agentic AI tools have been instrumental in establishing an efficient workflow.
We show that spurious singularities that appear in partial results cancel when physical boundary conditions are imposed.
We also provide an efficient evaluator which produces high-precision numerical results. 
Our results reproduce known post-Newtonian results, determine a previously unknown constant in the Tutti-Frutti approach, and match post-Minkowskian and ultra-relativistic results wherever they overlap.

\end{abstract}

\maketitle

\Section{Introduction---}
\label{sec:intro}
The observation of gravitational waves~\cite{LIGOScientific:2016aoc, LIGOScientific:2017vwq} ushered in a new era of physics, providing new means to probe the universe. Planned advances in gravitational-wave detectors~\cite{Punturo:2010zz, Reitze:2019iox, LIGOasharp, LISA:2024hlh, ET:2025xjr} promise substantial improvements in sensitivity and access to a broader frequency range. Fully exploiting the wealth of information contained in future observations will require theoretical predictions of much higher precision across a wide range of physical parameters. Achieving this goal presents a major challenge that calls for continued progress in several complementary approaches, including numerical relativity~\cite{Pretorius:2005gq, Campanelli:2005dd, Baker:2005vv, Damour:2014afa}, gravitational self-force (SF) theory~\cite{Mino:1996nk, Quinn:1996am, Poisson:2011nh, Barack:2018yvs}, effective field theory (EFT)~\cite{Goldberger:2004jt}, and post-Newtonian (PN)~\cite{Droste:1916, Droste:1917, Eddington:1938, Einstein:1938yz, Ohta:1973je, Blanchet:2013haa} and post-Minkowskian (PM)~\cite{Bertotti:1956pxu, Kerr:1959zlt, Bertotti:1960wuq, Westpfahl:1979gu, Portilla:1980uz, Bel:1981be} expansions.  
%
In the PM framework used in this Letter, 
reaching the 6th order and beyond in Newton's constant appears to be necessary to match the precision of planned gravitational-wave detectors in certain regions of parameter space~\cite{Buonanno:2022pgc}.  
Results from different methods must ultimately be combined to construct precise, reliable gravitational-waveform models, such as those based on the effective-one-body (EOB) framework~\cite{Buonanno:1998gg, Buonanno:2000ef}. 

By resumming the velocity dependence at fixed order in Newton's constant, the PM expansion naturally describes gravitational interactions in the relativistic regime. This covers both scattering configurations and bound binaries on highly eccentric trajectories~\cite{Khalil:2022ylj}.  
The PM approach has been rejuvenated in recent years with the introduction of methods from quantum field theory, which naturally preserve Lorentz invariance.
This includes scattering-amplitude-based approaches combined with EFT matching (see e.g.~\cite{Bjerrum-Bohr:2018xdl, Cheung:2018wkq, Bern:2019nnu, Bern:2021dqo}) or the eikonal phase (see e.g.~\cite{Parra-Martinez:2020dzs, DiVecchia:2020ymx,  DiVecchia:2021bdo, Bjerrum-Bohr:2021wwt}), the heavy-mass effective field theory  (see e.g.~\cite{Damgaard:2019lfh, Aoude:2020onz, Brandhuber:2021kpo, Brandhuber:2023hhy}), the Kosower--Maybee--O'Connell (KMOC) observables formalism (see e.g.~\cite{Kosower:2018adc, Herrmann:2021tct, Cristofoli:2021vyo, Cristofoli:2021jas}), worldline EFT (see e.g.~\cite{Goldberger:2004jt, Kalin:2020mvi, Mougiakakos:2021ckm}), worldline quantum field theory (WQFT) (see e.g.~\cite{Mogull:2020sak, Jakobsen:2021smu, Jakobsen:2022psy}), and effective theories for extreme-mass-ratio systems~\cite{Cheung:2023lnj, Kosmopoulos:2023bwc}.
These developments have advanced calculations to 3PM (see e.g.~\cite{Bern:2019nnu, Bern:2019crd, Parra-Martinez:2020dzs, Kalin:2020fhe, DiVecchia:2021bdo, Brandhuber:2021eyq, DiVecchia:2023frv}), 4PM~\cite{Bern:2021dqo, Dlapa:2021npj, Bern:2021yeh, Dlapa:2021vgp, Dlapa:2022lmu, Jakobsen:2023ndj, Damgaard:2023ttc, Jakobsen:2023hig} and more recently to 5PM~\cite{Driesse:2024xad, Bern:2024adl, Driesse:2024feo, Bern:2025zno, Bern:2025wyd, Driesse:2026qiz}, where partial results are available, with particularly extensive progress for non-spinning black holes.  We note that the PN approach has also made enormous progress using both traditional and 
EFT approaches~ (see e.g.~\cite{Foffa:2016rgu, Levi:2018nxp, Foffa:2019rdf, Bini:2019nra, Bini:2020nsb, Blumlein:2020pyo, Blumlein:2021txe, Blanchet:2023bwj, Brunello:2025gpf,  Porto:2026fsd, Brunello:2026anu, Brunello:2026mkv}), which are also of critical importance for confirming PM results, including here.

Modern methods for multi-loop integration~\cite{Chetyrkin:1981qh, Tkachov:1981wb, Kotikov:1990kg, Bern:1993kr, Remiddi:1997ny, Gehrmann:1999as, Henn:2013pwa} are common to all field-theory-based approaches to classical gravity.
Progress in the underlying amplitude-based calculations has, in turn, relied on developments in generalized unitarity~\cite{Bern:1994zx, Bern:1994cg, Bern:1997sc, Bern:2004cz, Britto:2004nc,  Bern:2007ct}, color-kinematics duality and the double-copy construction  \cite{Kawai:1985xq, Bern:2008qj, Bern:2010ue, Bern:2019prr}.  In particular, the generalized unitarity method not only can be used to construct integrands but also offers basic checks for integrands constructed by other means, as we discuss below.

In this paper, we compute the complete impulse and energy loss at fifth post-Minkowskian (5PM) order for the scattering of two nonspinning compact objects in Einstein's gravity. At fifth order, conservative and dissipative contributions are entangled, a feature also encountered in second-order gravitational self-force calculations~\cite{Pound:2012nt, Gralla:2012db, Pound:2014koa, Pound:2019lzj, Blanco:2026wwi}.  This makes it difficult to compute only the conservative part without introducing an ad hoc prescription~\cite{Driesse:2026qiz}.  Here we avoid this issue by computing the entangled dissipative and conservative contributions simultaneously.

The primary obstacle at 5PM is reducing the four-loop integrals to master integrals using integration-by-parts (IBP) identities~\cite{Chetyrkin:1981qh, Laporta:2000dsw, Laporta:2000dsw}. This reduction was the critical bottleneck in earlier partial calculations at $\mathcal{O}(G^5)$, which relied heavily on substantial supercomputer resources~\cite{Driesse:2024xad, Bern:2024adl, Bern:2025zno, Bern:2025wyd, Driesse:2026qiz}.  
We overcome this bottleneck with a significantly upgraded version of a private IBP program, \texttt{PRISM}~\cite{PRISM}, which appropriately brings together multiple complementary techniques.  This greatly speeds up IBP reduction, completely bypassing the need for supercomputers at 5PM.  

We observe that our IBP reduction strategy meshes particularly well with the organization of the worldline integrand; a recently released public program for efficiently generating worldline integrands {\tt FeynRIR}~\cite{Kalin:2026txf}\footnote{We thank Gregor K\"alin for providing a prepublication version of his paper and program output.} provided a good starting point.

We complete the full 5PM IBP reduction in under 500 core-hours, or a few days on a personal computer. This addresses the IBP bottleneck that has impeded progress at 5PM and indicates that calculations at even higher orders are feasible.

Another important aspect of the calculation is evaluating the required master integrals. We address this problem by deriving canonical differential equations~\cite{Henn:2013pwa} and solving the master integrals in terms of Chen iterated integrals \cite{Chen:1977oja} with kernels associated with elliptic curves, K3 surfaces, and Calabi--Yau threefolds. 

In carrying out this research, we made extensive use of public versions of Claude from Anthropic\footnote{We are especially grateful to Anthropic for providing generous resources through its AI for Science Program.} and Codex from OpenAI to greatly accelerate the pace of this project. In particular, AI-assisted rapid prototyping allowed us to efficiently compare computational strategies and formalisms before settling on a final production scheme. These tools also enabled us to quickly import {\tt FeynRIR} and adapt it to our IBP code. The tools wrote and optimized code for solving the differential equations numerically to high precision and helped construct their canonical forms. In addition, they implemented and ran numerous consistency checks on the integrand using generalized unitarity and independent integrand generation. Finally, the AI tools orchestrated computations on computer clusters, which were especially important for earlier slower versions of the code.  These tools were critical in helping us push the IBP reduction to the level reported here, well beyond  5PM computational requirements.

\Section{Basic setup---}
%
Bodies whose separation is much greater than their characteristic size are effectively point-like.
In this regime, EFT methods 
provide a systematic, manifestly gauge-invariant means to carry out calculations at any PN and PM order~\cite{Goldberger:2004jt}.
We consider two non-spinning compact bodies of masses $m_i$, incoming energies $E_i$ and momenta  $p_i^\mu=m_iu_i^\mu$, $u_i^2=1$, with $i=1,2$,   and relative Lorentz factor $\sigma=u_1\cdot u_2$. The bodies initially move along the lines $x_i^\mu(\tau) = b_i^\mu + u_i^\mu \tau$. 
Other important quantities are the total mass  $M=m_1+m_2$, the symmetric mass ratio $\nu=m_1m_2/M^2 \le 1/4$, the total energy in the incoming center-of-mass frame $E=M\Gamma=\sqrt{m_1^2+m_2^2+2m_1m_2\sigma}$, and the incoming center-of-mass momentum $p^\text{com}_\infty=m_1m_2\sqrt{\sigma^2-1}/E$. 
The impact parameter $b^\mu=b_2^\mu-b_1^\mu$, defined as in Ref.~\cite{Driesse:2024feo}, is transverse $b\cdot u_1=b\cdot u_2=0$ and Fourier conjugate to the momentum transfer $q^\mu$. 
We work in the post-Minkowskian expansion, i.e. at large separation and weak field, $|b|\gg GM$ and $|b|v^2 \gg GM$ with relative velocity $v = \sqrt{\sigma^2-1}/\sigma$.

It is convenient to parametrize the impulse in terms of its projections onto the basis\footnote{The coefficient of the fourth linearly independent vector ${\epsilon^\mu}_{\nu\rho\sigma} {\check u}_1^\nu {\check u}_2^\rho b^\sigma$ vanishes by parity invariance of the underlying interactions.} spanned by vectors $b^\mu$ and ${\check u}_i^\mu = (\sigma u_{i+1}^\mu - u_i^\mu)/{(\sigma^2-1)}$, defined cyclically such that $u_i\cdot {\check u}_j=\delta_{ij}$.
Thus, the impulse of particle~1 is
\begin{align}
\Delta p_1^\mu = \Delta p_{1,1}\,{\check u}_1^\mu + \Delta p_{1,2}\,{\check u}_2^\mu + \Delta p_{1,b}\,\frac{b^\mu}{|b|}\, ,
\label{eq:impulseb}
\end{align}
with $\Delta p_{1,b}>0$ because gravity is attractive.
The impulse of particle $2$ follows by
relabeling $1\leftrightarrow 2$ and $b^\mu\rightarrow -b^\mu.$ 

Gravitational radiation carries away energy $E_{\mathrm{rad}}$ and four-momentum $P_{{\rm rad}}^{\mu}=-(\Delta p_1^{\mu}+\Delta p_2^{\mu})$.
In the center of mass, two asymptotic observables are associated with the impulse: the radiated energy $E_{\rm rad}$ and the relative scattering angle $\chi$.
In the incoming center-of-mass frame, where the outgoing center of mass recoils with $\Delta P^\text{com}=-P_{\rm rad}$,  they are~\cite{Bini:2021gat, Jakobsen:2022psy, Driesse:2024feo}
\begin{align}
\tan\chi&=\frac{\Delta p_{1,b}+\frac{E_1}{E}P_{{\rm rad},b}}{p^\text{com}_\infty+\Delta p_{1,z}+\frac{E_1}{E}P_{{\rm rad},z}}\,,\,
\label{eq:CSangle}
\\
 E_{\mathrm{rad}}&=\frac{(p_1+p_2)\cdot P_{{\rm rad}}}{E}\, ,
\label{eq:CSErad}
\end{align}
with $\Delta p_{i,z}=\frac{1}{\sqrt{\sigma^2-1}} \left(\frac{E_1}{m_1} \Delta p_{i,2}-\frac{E_2}{m_2} \Delta p_{i,1}\right)$. 
We organize the weak-field relativistic (PM) expansion of observables as
\begin{align}
\hskip -.2 cm 
\chi&=\sum_{n\ge1} \Bigl(\frac{GM}{b}\Bigr)^n\chi^{(n)}
, \quad 
E_{\rm rad}=\sum_{n\ge3}\left(\frac{GM}{b}\right)^n E^{(n)}_{\rm rad}\,.
\end{align}
At each PM order, Lorentz invariance constrains the covariant structure of the impulses, while their polynomial dependence on the masses, dimensional analysis, and exchange symmetry restrict the allowed mass structures~\cite{Damour:2019lcq, Bini:2021gat}. The resulting decomposition organizes the independent contributions according to the self-force expansion.  At 5PM, it is
\begin{align}
\chi^{(5)}&=\Gamma\Big[\chi^{(5)}_{0}+\nu\,\chi^{(5)}_{1}+\nu^2\chi^{(5)}_{2}+\frac{\nu^3}{\Gamma^2}\chi^{(5)}_{3}\Big]\,,\nonumber\\
E^{(5)}_{\rm rad}&=\frac{M\nu^2}{\Gamma}\Big[E^{(5)}_{2}+\nu E^{(5)}_{3}\Big]\, .
\label{eq:CSexpansion}
\end{align}
The 0SF and 1SF terms, including $\chi^{(5)}_{3}$,  which is given by Eq.~\eqref{eq:CSangle} in terms of 1SF data,  are known~\cite{Driesse:2024xad, Driesse:2024feo}.
Below we compute for the first time the complete 2SF terms, $\chi^{(5)}_{2}$ and $E^{(5)}_{3}$.  

\Section{Computational Setup---}
%
We use the worldline EFT of Ref.~\cite{Kalin:2020mvi} implemented in the public code {\tt FeynRIR}~\cite{Kalin:2026txf}.
All propagators are retarded, as follows from solving the classical equations of motion iteratively with retarded boundary conditions in the WEFT construction~\cite{Kalin:2020mvi, Kalin:2026txf}.  This prescription is the appropriate one~\cite {Jakobsen:2022psy} for the complete conservative plus dissipative impulse.
Upon Fourier transforming from momentum transfer $q$ to impact parameter $b$, the terms along $q^\mu$ in the integrand produce the $b^\mu$ part of the impulse~\eqref{eq:impulseb}.

We choose to group the scalar integrals into 67 individual families, of which 38 are planar. 
The computation can be carried out in terms of a smaller set of 10 families, but in practice we forgo using all possible planarizations of the integrand to manifestly conserve the retarded prescriptions while maximizing the number of integrals in planar families. 

Each family contains four-loop scalar Feynman integrals, depending only on $\sigma$ and the spacetime dimension $d$, whose numerators contain up to nine irreducible scalar products and whose denominators include up to four squared propagators.
Previously, their IBP reduction to master integrals constituted the central bottleneck for this calculation.
Here, we perform this reduction using a significantly upgraded version of the private software
\texttt{PRISM}~\cite{PRISM}, which solves the IBP identities on a set of spanning cuts~\cite{Larsen:2015ped}. 
On a given cut, a subset of propagators is placed on shell, so every integral lacking any of these propagators vanishes and the IBP system shrinks considerably.
We consider the minimal number of cuts such that every master integral of the family appears at least once. This dovetails with the 
worldline approach, where explicit delta functions act as cut propagators. 
The resulting IBP identities yield a reduced evaluation time when they are solved over prime fields at numerical values of $\sigma$ and $d$.
We use a modified version of \texttt{FiniteFlow}~\cite{Peraro:2019svx} for the finite-field arithmetic and rational reconstruction~\cite{vonManteuffel:2014ixa}. We also rely on improved master integral bases~\cite{Usovitsch:2020jrk, Smirnov:2020quc}, syzygy equations in computational algebraic geometry~\cite{Gluza:2010ws, Schabinger:2011dz, Ita:2015tya, Bohm:2017qme, Bohm:2018bdy, Wu:2023upw},  separation of equations according to symmetries~\cite{Grozin:2006xm, Parra-Martinez:2020dzs, Bern:2024adl}, presolving IBP relations~\cite{FIRE7}, improved seeding strategies~\cite{Bern:2024adl, Driesse:2024xad, Guan:2024byi, Lange:2025fba}, and when useful, we employ machine-learning-inspired tube-seeding~\cite{Berman:2026jgq} to further optimize the system of IBP equations. 
By combining these methods appropriately, we can carry out the full reduction on a personal computer.
We also used \texttt{FIRE7}~\cite{FIRE7}, \texttt{KIRA}~\cite{Maierhofer:2017gsa, Klappert:2020nbg}, and \texttt{Ratracer}~\cite{Magerya:2022hvj} for tasks such as basis changes and crosschecks.

To evaluate the master integrals, we derived differential equations \cite{Kotikov:1990kg, Remiddi:1997ny, Gehrmann:1999as,Bern:1993kr} using \texttt{FIRE7}~\cite{FIRE7}. These equations naturally decompose by parity \cite{Grozin:2006xm, Parra-Martinez:2020dzs} into two sectors containing 2,622 and 2,591 master integrals, respectively, the majority of which start to contribute at 2SF. In practice, we organize their manipulation and solution around a representative set of 10 families, the largest of which contains 652 master integrals. We then bring the equations to canonical form \cite{Henn:2013pwa}: 
\begin{equation}
    \partial_\sigma I=\epsilon\sum_i k_i(\sigma) A_i I\,,
    \label{eq:Diffeq}
\end{equation}
where the $A_i$ are rational matrices, $\epsilon=(4-d)/2$ is the dimensional-regularization parameter, and the kernels $k_i$ are Fuchsian, with at most simple poles, including at infinity. Finding this canonical form draws on a broad range of methods \cite{Lee:2014ioa, Adams:2018yfj, Dlapa:2022wdu, Wang:1981, Pogel:2022ken, Pogel:2022vat, Gorges:2023zgv, Duhr:2025lbz, Bree:2025maw, Bree:2025tug, Forner:2026vby}.

\begin{figure}[tb]
\centering{\setlength{\tabcolsep}{0pt}
\begin{tabular}{c@{\hskip .15cm}c@{\hskip .15cm}c@{\hskip .15cm}c}
\small $PPPP$ & \small $RPPP$ & \small $RRPP$ & \small $RRRP$\\[1pt]
\includegraphics[scale=0.75]{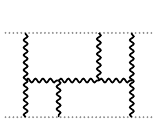} & \includegraphics[scale=0.75]{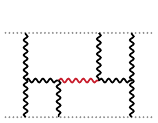} &
\includegraphics[scale=0.75]{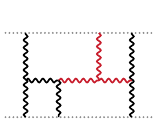} & \includegraphics[scale=0.75]{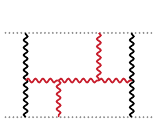}
\end{tabular}}
\caption{
A four-loop worldline diagram with representative routings of the four momentum-space regions. Dotted lines represent the worldlines, black wiggly lines are potential gravitons and red wiggly lines are radiation gravitons.}
\label{fig:regionDiags}
\end{figure}

\begin{figure*}[t]
\centering
\includegraphics[width=\textwidth]{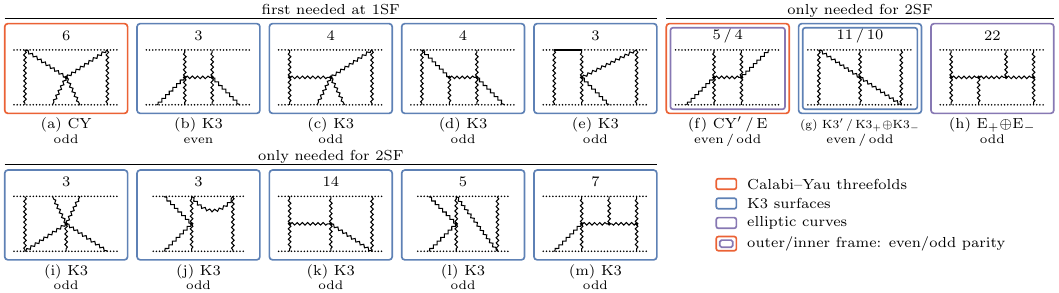}
\caption{
Topologies related to the special functions encountered in the 5PM integrals. Some of the topologies have been studied in Refs.~\cite{Frellesvig:2023bbf, Klemm:2024wtd, Driesse:2024feo,Driesse:2026qiz}, while this paper provides the first complete account by identifying the final set associated with the parity-odd parts of topologies (f), (g) and (h) corresponding to topologies 37, 40, 42 of Ref.~\cite{Brammer:2025rqo}.
The geometries associated with the even sectors of (b) and (g) cancel in the observables.}
\label{sm:geo:fig}
\end{figure*}

Solving this system involves several new geometries in addition to polylogarithmic kernels. 
Two Calabi–Yau geometries (CY, CY$'$) and two K3 surfaces (K3, K3$'$) have already been discussed in the literature~\cite{Bern:2021dqo, Driesse:2024feo, Klemm:2024wtd, Frellesvig:2024rea, Frellesvig:2023bbf, Driesse:2026qiz, Brammer:2025rqo}. 
The odd sector also includes three elliptic curves, E and E${}{\pm}$, and two K3 surfaces, K3${}{\pm}$,  with the members of each $\pm$ pair related by $u_2\to -u_2$ and with the K3 differential operator the symmetric square of the E operator. The corresponding graphs are shown in Fig.~\ref{sm:geo:fig}.

We determine the boundary conditions by evaluating the integrals in the static limit, $v\to0$, using the method of regions ~\cite{Beneke:1997zp, Jantzen:2011nz} and including contributions from the $PPPP$, $RPPP$, $RRPP$, and $RRRP$ regions illustrated in \fig{fig:regionDiags}. $P$ refers to the potential region, $(\ell_0, \bm \ell)\sim q (v, 1)$,  and $R$ to the radiation region, $(\ell_0, \bm \ell)\sim q (v, v)$.
This gives the full value of the integral in contrast to previous partial calculations.
In most cases, we evaluated the required boundary conditions analytically; for the remainder, we resorted to numerical evaluation and reconstructed the analytic values using integer-relation algorithms. Whenever possible~\cite{Foffa:2016rgu, Damour:2017ced, Lee:2009dh, Lee:2011jt, Driesse:2024feo, Driesse:2026qiz}, we recover known results within existing literature.

Starting from Eq.~\eqref{eq:Diffeq}, we can obtain expansions to arbitrary order in the dimensional regularization parameter $\epsilon$ in terms of  Chen iterated integrals~\cite{Chen:1977oja, Henn:2013pwa, Henn:2014qga}. One particularly interesting feature of this calculation is that sectors with special geometries can mix, leading to iterated integrals that depend on multiple geometries.

We observe that generic solutions to the differential equations can diverge at the singular points in the physical region $\sigma\geq1$ with singularities located at  $\sigma=1$ (the static point), $\sigma=5/4$ ($v\approx 0.6$) and $\sigma=3$ ($v\approx 0.943$)
as identified by non-integer local exponents.
However, solutions determined by physical boundary conditions imposed at the static point are smooth at these points.\footnote{This check was performed by transporting boundary data from $\sigma=1$ to $\sigma=5/4$ and $\sigma=3$ and verifying that the coefficients of $(\sigma-\tfrac54)^{-3/2+6\epsilon}$, $(\sigma-\tfrac54)^{6\epsilon}$ and $(\sigma-3)^{1/2+9\epsilon}$ are zero to at least 30 digits for several terms in the series expansion. }
Furthermore, when expressed in terms of master integrals, the amplitude has coefficients with higher-order poles at $\sigma=3$ that cancel when inserting the values of the master integrals. We conclude that our results are smooth across the physical region. The differential equations have further singular points outside of the physical region, located at $\sigma=0,\,\pm\tfrac12,\,-1,\,-\tfrac54,\,-3$ (and the high-energy point $\sigma=\infty$), as well as apparent singularities that are artifacts of our choice of reduction basis. 
In contrast, individual regions exhibit spurious singularities~\cite{MRAmplitudes2023, Bern:2023ccb, Bern:2025wyd, Driesse:2026qiz} which lead to unphysical conclusions.

\medskip
\Section{5PM Results--- }
Using the analytic results for the master integrals, we evaluate the components of the impulse \eqref{eq:impulseb} organized following their mass dependence,
%
\begin{equation}
\begin{aligned}\label{eq:momexp}
& \Delta p_{1,i}\big|_{G^5} = \frac{G^5}{|b|^5}\sum_{k=1}^{5} m_1^{k}\, m_2^{6-k}\, P^{(k)}_i(\sigma) \,,
\end{aligned}
\end{equation} 
with $i\in \{1, 2, b\}$. The terms $k = 1, 2, 3$ are respectively the 0SF, 1SF and 2SF contributions, and $k = 5, 4$ are the 0SF and 1SF contributions with the two masses exchanged.\footnote{The mass dependence can alternatively be organized using $M$, $\nu$, and the signed mass difference $(m_1-m_2)/M$.}  For instance, the function \texttt{impulseCoefficient[k,i]} in \texttt{5PM\_impulse.m} in Ref.~\cite{ancillaryFile} returns  $P_i^{(k)}(\sigma)$. Explicitly, the $P_i^{(k)}$ are sums of products of coefficients and iterated integrals, $P_i^{(k)} = \sum_n c^{(k)}_{i,n} F_n$. 
The transcendental functions $F_n$ are products of Chen iterated integrals 
of length up to 4 in the complete impulse and of length up to 3 in the 2SF term. Their coefficients are algebraic functions of $\sigma$ times $\pi, \log 2$ and the functions associated with the geometries shown in Fig. \ref{sm:geo:fig}.
%
%
We also provide a standalone, fast, high-precision numerical evaluator \texttt{Observables5PMevaluator.m}.

Unlike in the even sector, where cancellations were observed in Refs.~\cite{Driesse:2024xad, Driesse:2024feo, Driesse:2026qiz, Bern:2024adl, Bern:2025zno, Bern:2025wyd}, no such cancellations occur in the odd sector, and the geometries associated with Fig.~\ref{sm:geo:fig} (f)--(h) survive in the final result. This is expected based on the mechanism described in Ref.~\cite{Bern:2026oqp}.

For small energies we obtain the following post-Newtonian series expansions which match the existing literature in overlap regions~\cite{Bini:2025vuk, Driesse:2026qiz, Porto:2026fsd, Brunello:2026mkv}:
\begin{align}
  \chi^{(5)}_{2}
  ={}& \frac{2}{5 v^6}+\frac{53}{5 v^4}
     -\frac{896}{15 v^3}
     \nonumber\\&
     +\left(\frac{45341}{360}-\frac{41 \pi^2}{12}\right)\frac{1}{v^{2}}
     -\left(\frac{79952}{1575}+\frac{37\pi^2}{10}\right)\frac{1}{v}
     \nonumber\\&
     +\frac{34014301}{10800}-\frac{221597 \pi^2}{720}+\frac{2816}{45}\log(2v)
     \nonumber\\&
     -\left(\frac{1267984}{6615}+\frac{2911\pi^2}{560}\right) v
     \nonumber\\&
     +\left(\frac{56803741063}{10584000}-\frac{6230951\pi^2}{10080}\right.
     \nonumber\\&\qquad\left.-\frac{13888}{225}\log(2v)\right) v^2
     +\mathcal{O}(v^3)\,,\\
    E^{(5)}_{3}
  ={}& \pi\bigg[-\frac{201}{10\, v}+\frac{47539}{1680}\, v
     +\left(\frac{296}{25}-\frac{2817\pi^2}{280}\right) v^2
     \nonumber\\&
     +\left(\frac{118161}{1120}-\frac{4059\pi^2}{640}\right) v^3
     \nonumber\\&
     +\left(-\frac{2389}{105}+\frac{1401\pi^2}{896}\right) v^4
     +\mathcal{O}(v^5)\bigg]\,.
\label{eq:CSchi52PN}
\end{align}
This also fixes the unknown coefficient of the Tutti-Frutti approach in Ref.~\cite{Bini:2025vuk} as  
\begin{equation}
E^{1}_{5,9} = -\frac{432881}{525} + \frac{401889\,\pi^{2}}{4480} \, . 
\end{equation}
We note that $\chi^{(5)}_2$ has no $(\log v)^2$. It would be interesting to explore this observation and its consequences at higher orders.

\begin{figure*}[t]
    \centering
    \includegraphics[width=\linewidth]{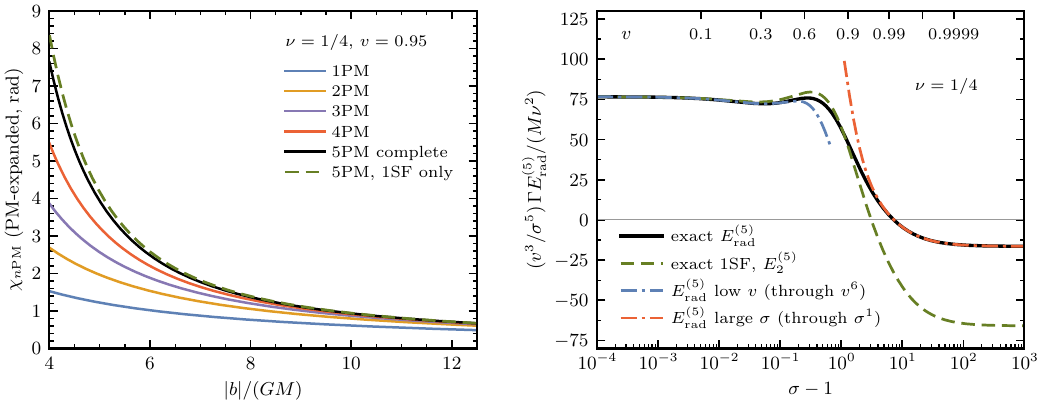}
    \caption{
    Left: the scattering angle $\chi$ versus the impact parameter $b$, for PM predictions including up to $n$PM predictions. For comparison, the dashed (green) curve is the 5PM 1SF scattering angle. 
    Right: The 5PM radiated energy versus the incoming particles' relative velocity encoded as $\sigma-1$. $E_\text{rad}^{(5)}$ is rescaled so that its low- and high-energy limits are constants.
    The dashed (green) curve is the 5PM 1SF radiated energy.
    The dot-dashed curves show the small-velocity and high-energy expansions. 
    }
\label{fig:angleVb}
\end{figure*}

Fig.~\ref{fig:angleVb} shows the 5PM scattering angle and radiated energy~$E^{(5)}_\text{rad}$, their 1SF parts, and the high-energy and low-velocity series of $E^{(5)}_\text{rad}$ for $\nu = 1/4$.
The new 2SF contribution accounts for only a small fraction of the observables at velocities $v\lesssim 0.9$, contributing less than $14\%$ and $6\%$ of the 5PM correction to the angle and energy, respectively. 
The ultimate relevance of the 2SF contributions will depend on their size relative to higher-order PM terms,
which are expected to be necessary to reach the desired precision in waveform models~\cite{Buonanno:2022pgc}.
At the velocity chosen in Fig.~\ref{fig:angleVb}, $v=0.95$, the 2SF contribution to the scattering angle is $34\%$ of the entire 5PM order, about $9\%$ of the angle through 5PM at $b=4GM$ and $0.4\%$ at $b=12.5 GM$.
In general, for sufficiently high energies the 1SF and 2SF contributions are comparable. 


\Section{Checks---}
To validate the integrand, we (1)~introduced gauge-fixing parameters and observed their nontrivial cancellation, (2)~verified that the generalized cuts of the integrand reproduce their direct evaluation from independently derived worldline trees and graviton amplitudes, and (3)~verified that the integrand reproduces that of WQFT derived via a numerical Berends--Giele recursion, which also demonstrates the equivalence of the WEFT and WQFT integrands.

To check the integration setup, we also computed all integrals using local series 
solutions, matching at seven regular and singular points \cite{Laporta:2000dsw, Pozzorini:2005ff, Lee:2017qql, Moriello:2019yhu, Hidding:2020ytt}. At all points we use series with at least 250 orders, achieving a precision of at least 6 digits in the observables. 

The final results pass a number of physics consistency checks:
(1)~While individual integrals are both divergent as $\epsilon\to 0$ and imaginary, observables are finite in dimensional regularization. Furthermore, imaginary parts cancel, providing a stringent test of our pipeline.
(2)~ Although the differential equations and master-integral coefficients are singular at $\sigma=5/4$ and $\sigma=3$, all observables are smooth in the physical region $\sigma>1$.
(3)~ We verify that the outgoing momenta remain on shell~\cite{Kosower:2018adc}, $(m_1u_1+\Delta p_1)^2=m_1^2$, through $\mathcal{O}(G^5)$. Order by order in $G$, this condition fixes the component of $\Delta p_1$ along $u_1$ in terms of lower-order impulses, and our result agrees with those of Refs.~\cite{Herrmann:2021tct, Dlapa:2022lmu, Driesse:2026qiz}. The rest mass is unchanged at this order because horizon absorption, which would change it, first enters at $\mathcal{O}(G^7)$~\cite{Goldberger:2005cd, Jones:2023ugm}.

Our results compare well, in the overlap, with the $\mathcal{O}(G^5)$~ results available in the literature. 
(1)~We reproduce the $\mathcal{O}(G^5)$ scattering of a probe in Schwarzschild exactly~\cite{Kol:2021jjc} and the 1SF results of Ref.~\cite{Driesse:2024feo}. 
(2)~We reproduce all previously determined PN coefficients of the complete 2SF scattering angle in the overlapping orders in Refs.~\cite{Bini:2021gat, Bini:2025vuk,Porto:2026fsd,Brunello:2026mkv}.
(3)~Our high-energy expansion agrees with the impulse at $\mathcal{O}(G^5)$ of~Ref.~\cite{Saavedra:2026ttk}; in particular, the 2SF $b$-component of the impulse has no $\sigma^{6},\sigma^5,\sigma^4$ terms. 
(4)~By restricting to the potential region, we reproduce the results of Refs.~\cite{Bern:2025wyd, Driesse:2026qiz}.  We also numerically verified that, by choosing the $\gamma-3$ prescription, we recover the results of Ref.~\cite{Driesse:2026qiz}.
(5)~Our 2SF radiated energy~\eqref{eq:CSchi52PN} agrees for the common PN orders with the Tutti-Frutti method of Ref.~\cite{Bini:2025vuk} and determined the unknown coefficient~$E^{1}_{5,9}$ of that approach.
(6)~We verified that tail terms in the scattering angle are related to the odd part of the 4PM energy loss as 
%
%
$\frac{1}{2}\chi^{(5)}_2\bigr|_{\log v} = 
- 4((E^{(4)}_{\text{rad}} \bigr|_{v\text{-odd}})/p_\infty^{\text{com}}) \bigr|_{\nu^2}$.

\Section{Conclusions---} 
In this Letter, we computed the impulse, scattering angle, and radiated energy for the scattering of two nonspinning massive bodies at $\mathcal{O}(G^5)$. 
The key technical advance was overcoming the integration-by-parts bottleneck that hampered progress at 5PM and beyond. With our integration algorithms, we can carry out the entire integral reduction on a personal computer. To ensure the reliability of the results, we carried out numerous checks, as described above.

Exploring novel effects that require modifying the action, along with higher-order calculations in general relativity, leads to more complicated integrands, including higher powers of loop momenta in the numerators, which we expect will be amenable to our efficient IBP methods.
It would also be interesting to obtain the same observables within the amplitude-based observable formalism~\cite{Kosower:2018adc}, which would provide a useful cross-check. Although our integration methods are especially well-adapted to the worldline approach, their efficiency should be more than sufficient for this task.  One could also further enhance such calculations via integrand-level manipulations~\cite{Capatti:2024bid, Bautista:2026ozj} that expose cuts analogous to those of the worldline integrand.
Beyond gravitational physics, it will be very interesting to explore the broader applicability of our advances in IBP technology to scattering amplitudes and collider physics.

A priority is to incorporate our results into an EOB framework~\cite{Buonanno:1998gg, Buonanno:2000ef, Damour:2016gwp, Antonelli:2019ytb, Damour:2022ybd, Buonanno:2024vkx, Buonanno:2024byg, Damour:2025uka}, which requires devising a practically useful way to separate the ``conservative'' and ``dissipative'' contributions at 5PM and beyond. Relatedly, we would need to obtain fluxes~\cite{Herrmann:2021lqe, Herrmann:2021tct, Manohar:2022dea, Bini:2021gat, vandeMeent:2023ols}.  More generally, it would be important to explore improved resummation methods. Two promising directions are the high-energy limit~\cite{Damour:2017zjx, Saavedra:2026ttk} and incorporating self-force information near capture~\cite{Long:2024ltn, Barack:2026izc}. Further studies of the high-energy limit should also help 
devise improved waveform models that enforce the correct high-energy behavior. A better understanding of the relation between unbound and bound observables~\cite{Kalin:2019rwq, Kalin:2019inp, Cho:2021arx, Khalaf:2026jaz} is also desirable.

We expect that highly efficient integral reduction algorithms as presented here, together with control over the relevant special functions and continued use of AI tools, will enable calculations at 6PM and beyond. We look forward to using the resulting predictions to improve the precision of gravitational-wave models and deepen our understanding of gravity.

\Section{Acknowledgements---}
%
%
We thank Alessandra Buonanno, Thibault Damour, Liam Fitzpatrick, Avery Jackman, Siddharth Mishra-Sharma, Sebastian P\"ogel, and Michael Saavedra for helpful discussions. We especially thank Enrico Herrmann for his valuable contributions to the earlier stages of this project. We also thank Alexander Smirnov for collaborating on earlier related work and for developing and including numerous improvements to FIRE that made it very useful for the 5PM problem.  We also thank Gregor K\"alin for providing a prepublication version of Ref.~\cite{Kalin:2026txf}, an update of {\tt FeynRIR}, and its 5PM output.  
Z.B. and M.S. are supported by the European Research Council (ERC) Horizon Synergy Grant ``Making Sense of the Unexpected in the Gravitational-Wave Sky'' grant agreement no. GWSky-101167314.
Z.B. is also supported in part by the U.S. Department of Energy (DOE) under award number DE-SC0009937.
R.R.~is supported by the U.S.  Department of Energy (DOE) under award number~DE-SC00019066; part of this work was done while R.R. was also supported by a Senior Fellowship at the Institute for Theoretical Studies, ETH Z\"urich.
M.S.R. is supported by the Department of Energy (DOE), Contract DE-AC02-76SF00515. 
The work of S.S. is funded by the European Union (ERC, MaScAmp, 101167287). Views and opinions expressed are, however, those of the author(s) only and do not necessarily reflect those of the European Union or the European Research Council Executive Agency. Neither the European Union nor the granting authority can be held responsible for them.
M.W. is supported by the research grant 00025445 from Villum Fonden and by the Sapere Aude: DFF-Starting Grant 4251-00029B.
M.Z.'s work is supported in part by the U.K.~Royal Society through Grant URF\textbackslash R\textbackslash 251022. For the purpose of open access, the author has applied a Creative Commons Attribution (CC BY) license to any Author Accepted Manuscript version arising from this submission.
In carrying out this work, we made extensive use of public versions of Opus 5.5 and Fable 5.2 from Anthropic,  and Sol 6.1 and 6.2 from OpenAI, all under the direction of the authors, who take full responsibility for the results.  
We are especially grateful to Anthropic for providing the necessary token credits via their AI for Science Program.
This research used resources of the National Energy Research Scientific Computing Center (NERSC), a Department of Energy User Facility, using NERSC awards ERCAP0042784 and ERCAP0036211. We especially thank Wahid Bhimji at NERSC for his continued enthusiastic assistance. 
This work also made use of the SLAC Shared Scientific Data Facility (S3DF), which is a shared High-Performance Computing facility supporting the scientific and data-intensive computing needs of all experimental facilities and programs of the SLAC National Accelerator Laboratory. 
In addition, this work used computational and storage services associated with the Hoffman2 Cluster, which is operated by the UCLA Office of Advanced Research Computing’s Research Technology Group.
Parts of the computations were carried out on the UCloud interactive HPC system, which is managed by the eScience Center at the University of Southern Denmark. 
We are grateful to the Mani L. Bhaumik Institute for Theoretical Physics for support.
%

\bibliographystyle{apsrev4-1}
\bibliography{5PM_GR}

\begin{thebibliography}{183}%
\makeatletter
\providecommand \@ifxundefined [1]{%
 \@ifx{#1\undefined}
}%
\providecommand \@ifnum [1]{%
 \ifnum #1\expandafter \@firstoftwo
 \else \expandafter \@secondoftwo
 \fi
}%
\providecommand \@ifx [1]{%
 \ifx #1\expandafter \@firstoftwo
 \else \expandafter \@secondoftwo
 \fi
}%
\providecommand \natexlab [1]{#1}%
\providecommand \enquote  [1]{``#1''}%
\providecommand \bibnamefont  [1]{#1}%
\providecommand \bibfnamefont [1]{#1}%
\providecommand \citenamefont [1]{#1}%
\providecommand \href@noop [0]{\@secondoftwo}%
\providecommand \href [0]{\begingroup \@sanitize@url \@href}%
\providecommand \@href[1]{\@@startlink{#1}\@@href}%
\providecommand \@@href[1]{\endgroup#1\@@endlink}%
\providecommand \@sanitize@url [0]{\catcode `\\12\catcode `\$12\catcode
  `\&12\catcode `\#12\catcode `\^12\catcode `\_12\catcode `\%12\relax}%
\providecommand \@@startlink[1]{}%
\providecommand \@@endlink[0]{}%
\providecommand \url  [0]{\begingroup\@sanitize@url \@url }%
\providecommand \@url [1]{\endgroup\@href {#1}{\urlprefix }}%
\providecommand \urlprefix  [0]{URL }%
\providecommand \Eprint [0]{\href }%
\providecommand \doibase [0]{http://dx.doi.org/}%
\providecommand \selectlanguage [0]{\@gobble}%
\providecommand \bibinfo  [0]{\@secondoftwo}%
\providecommand \bibfield  [0]{\@secondoftwo}%
\providecommand \translation [1]{[#1]}%
\providecommand \BibitemOpen [0]{}%
\providecommand \bibitemStop [0]{}%
\providecommand \bibitemNoStop [0]{.\EOS\space}%
\providecommand \EOS [0]{\spacefactor3000\relax}%
\providecommand \BibitemShut  [1]{\csname bibitem#1\endcsname}%
\let\auto@bib@innerbib\@empty
\bibitem [{\citenamefont {Abbott}\ \emph {et~al.}(2016)\citenamefont {Abbott}
  \emph {et~al.}}]{LIGOScientific:2016aoc}%
  \BibitemOpen
  \bibfield  {author} {\bibinfo {author} {\bibfnamefont {B.~P.}\ \bibnamefont
  {Abbott}} \emph {et~al.} (\bibinfo {collaboration} {LIGO Scientific,
  Virgo}),\ }\href {\doibase 10.1103/PhysRevLett.116.061102} {\bibfield
  {journal} {\bibinfo  {journal} {Phys. Rev. Lett.}\ }\textbf {\bibinfo
  {volume} {116}},\ \bibinfo {pages} {061102} (\bibinfo {year} {2016})},\
  \Eprint {http://arxiv.org/abs/1602.03837} {arXiv:1602.03837 [gr-qc]}
  \BibitemShut {NoStop}%
\bibitem [{\citenamefont {Abbott}\ \emph {et~al.}(2017)\citenamefont {Abbott}
  \emph {et~al.}}]{LIGOScientific:2017vwq}%
  \BibitemOpen
  \bibfield  {author} {\bibinfo {author} {\bibfnamefont {B.~P.}\ \bibnamefont
  {Abbott}} \emph {et~al.} (\bibinfo {collaboration} {LIGO Scientific,
  Virgo}),\ }\href {\doibase 10.1103/PhysRevLett.119.161101} {\bibfield
  {journal} {\bibinfo  {journal} {Phys. Rev. Lett.}\ }\textbf {\bibinfo
  {volume} {119}},\ \bibinfo {pages} {161101} (\bibinfo {year} {2017})},\
  \Eprint {http://arxiv.org/abs/1710.05832} {arXiv:1710.05832 [gr-qc]}
  \BibitemShut {NoStop}%
\bibitem [{\citenamefont {Punturo}\ \emph {et~al.}(2010)\citenamefont {Punturo}
  \emph {et~al.}}]{Punturo:2010zz}%
  \BibitemOpen
  \bibfield  {author} {\bibinfo {author} {\bibfnamefont {M.}~\bibnamefont
  {Punturo}} \emph {et~al.},\ }\href {\doibase 10.1088/0264-9381/27/19/194002}
  {\bibfield  {journal} {\bibinfo  {journal} {Class. Quant. Grav.}\ }\textbf
  {\bibinfo {volume} {27}},\ \bibinfo {pages} {194002} (\bibinfo {year}
  {2010})}\BibitemShut {NoStop}%
\bibitem [{\citenamefont {Reitze}\ \emph {et~al.}(2019)\citenamefont {Reitze}
  \emph {et~al.}}]{Reitze:2019iox}%
  \BibitemOpen
  \bibfield  {author} {\bibinfo {author} {\bibfnamefont {D.}~\bibnamefont
  {Reitze}} \emph {et~al.},\ }\href@noop {} {\bibfield  {journal} {\bibinfo
  {journal} {Bull. Am. Astron. Soc.}\ }\textbf {\bibinfo {volume} {51}},\
  \bibinfo {pages} {035} (\bibinfo {year} {2019})},\ \Eprint
  {http://arxiv.org/abs/1907.04833} {arXiv:1907.04833 [astro-ph.IM]}
  \BibitemShut {NoStop}%
\bibitem [{\citenamefont {Fritschel}\ \emph {et~al.}()\citenamefont {Fritschel}
  \emph {et~al.}}]{LIGOasharp}%
  \BibitemOpen
  \bibfield  {author} {\bibinfo {author} {\bibfnamefont {P.}~\bibnamefont
  {Fritschel}} \emph {et~al.},\ }\href@noop {} {\enquote {\bibinfo {title}
  {{Report from the LSC Post-O5 Study Group}},}\ }\bibinfo {note} {Tech. Rep.
  T2200287 (LIGO, 2022)}\BibitemShut {NoStop}%
\bibitem [{\citenamefont {Colpi}\ \emph {et~al.}(2024)\citenamefont {Colpi}
  \emph {et~al.}}]{LISA:2024hlh}%
  \BibitemOpen
  \bibfield  {author} {\bibinfo {author} {\bibfnamefont {M.}~\bibnamefont
  {Colpi}} \emph {et~al.} (\bibinfo {collaboration} {LISA}),\ }\href@noop {} {\
   (\bibinfo {year} {2024})},\ \Eprint {http://arxiv.org/abs/2402.07571}
  {arXiv:2402.07571 [astro-ph.CO]} \BibitemShut {NoStop}%
\bibitem [{\citenamefont {Abac}\ \emph {et~al.}(2026)\citenamefont {Abac} \emph
  {et~al.}}]{ET:2025xjr}%
  \BibitemOpen
  \bibfield  {author} {\bibinfo {author} {\bibfnamefont {A.}~\bibnamefont
  {Abac}} \emph {et~al.} (\bibinfo {collaboration} {ET}),\ }\href {\doibase
  10.1088/1475-7516/2026/03/081} {\bibfield  {journal} {\bibinfo  {journal}
  {JCAP}\ }\textbf {\bibinfo {volume} {03}},\ \bibinfo {pages} {081} (\bibinfo
  {year} {2026})},\ \Eprint {http://arxiv.org/abs/2503.12263} {arXiv:2503.12263
  [gr-qc]} \BibitemShut {NoStop}%
\bibitem [{\citenamefont {Pretorius}(2005)}]{Pretorius:2005gq}%
  \BibitemOpen
  \bibfield  {author} {\bibinfo {author} {\bibfnamefont {F.}~\bibnamefont
  {Pretorius}},\ }\href {\doibase 10.1103/PhysRevLett.95.121101} {\bibfield
  {journal} {\bibinfo  {journal} {Phys. Rev. Lett.}\ }\textbf {\bibinfo
  {volume} {95}},\ \bibinfo {pages} {121101} (\bibinfo {year} {2005})},\
  \Eprint {http://arxiv.org/abs/gr-qc/0507014} {arXiv:gr-qc/0507014}
  \BibitemShut {NoStop}%
\bibitem [{\citenamefont {Campanelli}\ \emph {et~al.}(2006)\citenamefont
  {Campanelli}, \citenamefont {Lousto}, \citenamefont {Marronetti},\ and\
  \citenamefont {Zlochower}}]{Campanelli:2005dd}%
  \BibitemOpen
  \bibfield  {author} {\bibinfo {author} {\bibfnamefont {M.}~\bibnamefont
  {Campanelli}}, \bibinfo {author} {\bibfnamefont {C.~O.}\ \bibnamefont
  {Lousto}}, \bibinfo {author} {\bibfnamefont {P.}~\bibnamefont {Marronetti}},
  \ and\ \bibinfo {author} {\bibfnamefont {Y.}~\bibnamefont {Zlochower}},\
  }\href {\doibase 10.1103/PhysRevLett.96.111101} {\bibfield  {journal}
  {\bibinfo  {journal} {Phys. Rev. Lett.}\ }\textbf {\bibinfo {volume} {96}},\
  \bibinfo {pages} {111101} (\bibinfo {year} {2006})},\ \Eprint
  {http://arxiv.org/abs/gr-qc/0511048} {arXiv:gr-qc/0511048} \BibitemShut
  {NoStop}%
\bibitem [{\citenamefont {Baker}\ \emph {et~al.}(2006)\citenamefont {Baker},
  \citenamefont {Centrella}, \citenamefont {Choi}, \citenamefont {Koppitz},\
  and\ \citenamefont {van Meter}}]{Baker:2005vv}%
  \BibitemOpen
  \bibfield  {author} {\bibinfo {author} {\bibfnamefont {J.~G.}\ \bibnamefont
  {Baker}}, \bibinfo {author} {\bibfnamefont {J.}~\bibnamefont {Centrella}},
  \bibinfo {author} {\bibfnamefont {D.-I.}\ \bibnamefont {Choi}}, \bibinfo
  {author} {\bibfnamefont {M.}~\bibnamefont {Koppitz}}, \ and\ \bibinfo
  {author} {\bibfnamefont {J.}~\bibnamefont {van Meter}},\ }\href {\doibase
  10.1103/PhysRevLett.96.111102} {\bibfield  {journal} {\bibinfo  {journal}
  {Phys. Rev. Lett.}\ }\textbf {\bibinfo {volume} {96}},\ \bibinfo {pages}
  {111102} (\bibinfo {year} {2006})},\ \Eprint
  {http://arxiv.org/abs/gr-qc/0511103} {arXiv:gr-qc/0511103} \BibitemShut
  {NoStop}%
\bibitem [{\citenamefont {Damour}\ \emph {et~al.}(2014)\citenamefont {Damour},
  \citenamefont {Guercilena}, \citenamefont {Hinder}, \citenamefont {Hopper},
  \citenamefont {Nagar},\ and\ \citenamefont {Rezzolla}}]{Damour:2014afa}%
  \BibitemOpen
  \bibfield  {author} {\bibinfo {author} {\bibfnamefont {T.}~\bibnamefont
  {Damour}}, \bibinfo {author} {\bibfnamefont {F.}~\bibnamefont {Guercilena}},
  \bibinfo {author} {\bibfnamefont {I.}~\bibnamefont {Hinder}}, \bibinfo
  {author} {\bibfnamefont {S.}~\bibnamefont {Hopper}}, \bibinfo {author}
  {\bibfnamefont {A.}~\bibnamefont {Nagar}}, \ and\ \bibinfo {author}
  {\bibfnamefont {L.}~\bibnamefont {Rezzolla}},\ }\href {\doibase
  10.1103/PhysRevD.89.081503} {\bibfield  {journal} {\bibinfo  {journal} {Phys.
  Rev. D}\ }\textbf {\bibinfo {volume} {89}},\ \bibinfo {pages} {081503}
  (\bibinfo {year} {2014})},\ \Eprint {http://arxiv.org/abs/1402.7307}
  {arXiv:1402.7307 [gr-qc]} \BibitemShut {NoStop}%
\bibitem [{\citenamefont {Mino}\ \emph {et~al.}(1997)\citenamefont {Mino},
  \citenamefont {Sasaki},\ and\ \citenamefont {Tanaka}}]{Mino:1996nk}%
  \BibitemOpen
  \bibfield  {author} {\bibinfo {author} {\bibfnamefont {Y.}~\bibnamefont
  {Mino}}, \bibinfo {author} {\bibfnamefont {M.}~\bibnamefont {Sasaki}}, \ and\
  \bibinfo {author} {\bibfnamefont {T.}~\bibnamefont {Tanaka}},\ }\href
  {\doibase 10.1103/PhysRevD.55.3457} {\bibfield  {journal} {\bibinfo
  {journal} {Phys. Rev. D}\ }\textbf {\bibinfo {volume} {55}},\ \bibinfo
  {pages} {3457} (\bibinfo {year} {1997})},\ \Eprint
  {http://arxiv.org/abs/gr-qc/9606018} {arXiv:gr-qc/9606018} \BibitemShut
  {NoStop}%
\bibitem [{\citenamefont {Quinn}\ and\ \citenamefont
  {Wald}(1997)}]{Quinn:1996am}%
  \BibitemOpen
  \bibfield  {author} {\bibinfo {author} {\bibfnamefont {T.~C.}\ \bibnamefont
  {Quinn}}\ and\ \bibinfo {author} {\bibfnamefont {R.~M.}\ \bibnamefont
  {Wald}},\ }\href {\doibase 10.1103/PhysRevD.56.3381} {\bibfield  {journal}
  {\bibinfo  {journal} {Phys. Rev. D}\ }\textbf {\bibinfo {volume} {56}},\
  \bibinfo {pages} {3381} (\bibinfo {year} {1997})},\ \Eprint
  {http://arxiv.org/abs/gr-qc/9610053} {arXiv:gr-qc/9610053} \BibitemShut
  {NoStop}%
\bibitem [{\citenamefont {Poisson}\ \emph {et~al.}(2011)\citenamefont
  {Poisson}, \citenamefont {Pound},\ and\ \citenamefont
  {Vega}}]{Poisson:2011nh}%
  \BibitemOpen
  \bibfield  {author} {\bibinfo {author} {\bibfnamefont {E.}~\bibnamefont
  {Poisson}}, \bibinfo {author} {\bibfnamefont {A.}~\bibnamefont {Pound}}, \
  and\ \bibinfo {author} {\bibfnamefont {I.}~\bibnamefont {Vega}},\ }\href
  {\doibase 10.12942/lrr-2011-7} {\bibfield  {journal} {\bibinfo  {journal}
  {Living Rev. Rel.}\ }\textbf {\bibinfo {volume} {14}},\ \bibinfo {pages} {7}
  (\bibinfo {year} {2011})},\ \Eprint {http://arxiv.org/abs/1102.0529}
  {arXiv:1102.0529 [gr-qc]} \BibitemShut {NoStop}%
\bibitem [{\citenamefont {Barack}\ and\ \citenamefont
  {Pound}(2019)}]{Barack:2018yvs}%
  \BibitemOpen
  \bibfield  {author} {\bibinfo {author} {\bibfnamefont {L.}~\bibnamefont
  {Barack}}\ and\ \bibinfo {author} {\bibfnamefont {A.}~\bibnamefont {Pound}},\
  }\href {\doibase 10.1088/1361-6633/aae552} {\bibfield  {journal} {\bibinfo
  {journal} {Rept. Prog. Phys.}\ }\textbf {\bibinfo {volume} {82}},\ \bibinfo
  {pages} {016904} (\bibinfo {year} {2019})},\ \Eprint
  {http://arxiv.org/abs/1805.10385} {arXiv:1805.10385 [gr-qc]} \BibitemShut
  {NoStop}%
\bibitem [{\citenamefont {Goldberger}\ and\ \citenamefont
  {Rothstein}(2006{\natexlab{a}})}]{Goldberger:2004jt}%
  \BibitemOpen
  \bibfield  {author} {\bibinfo {author} {\bibfnamefont {W.~D.}\ \bibnamefont
  {Goldberger}}\ and\ \bibinfo {author} {\bibfnamefont {I.~Z.}\ \bibnamefont
  {Rothstein}},\ }\href {\doibase 10.1103/PhysRevD.73.104029} {\bibfield
  {journal} {\bibinfo  {journal} {Phys. Rev. D}\ }\textbf {\bibinfo {volume}
  {73}},\ \bibinfo {pages} {104029} (\bibinfo {year} {2006}{\natexlab{a}})},\
  \Eprint {http://arxiv.org/abs/hep-th/0409156} {arXiv:hep-th/0409156}
  \BibitemShut {NoStop}%
\bibitem [{\citenamefont {Droste}(1916)}]{Droste:1916}%
  \BibitemOpen
  \bibfield  {author} {\bibinfo {author} {\bibfnamefont {J.}~\bibnamefont
  {Droste}},\ }\href@noop {} {\bibfield  {journal} {\bibinfo  {journal} {Proc.
  Acad. Sci. Amst.}\ }\textbf {\bibinfo {volume} {19}},\ \bibinfo {pages} {447}
  (\bibinfo {year} {1916})}\BibitemShut {NoStop}%
\bibitem [{\citenamefont {Lorentz}\ and\ \citenamefont
  {Droste}(1917)}]{Droste:1917}%
  \BibitemOpen
  \bibfield  {author} {\bibinfo {author} {\bibfnamefont {H.}~\bibnamefont
  {Lorentz}}\ and\ \bibinfo {author} {\bibfnamefont {J.}~\bibnamefont
  {Droste}},\ }\href {\doibase 10.1007/978-94-015-3445-1} {\bibfield  {journal}
  {\bibinfo  {journal} {Versl. K. Akad. Wet. (English translation see doi
  link)}\ }\textbf {\bibinfo {volume} {26}},\ \bibinfo {pages} {392} (\bibinfo
  {year} {1917})}\BibitemShut {NoStop}%
\bibitem [{\citenamefont {Eddington}\ and\ \citenamefont
  {Clark}(1938)}]{Eddington:1938}%
  \BibitemOpen
  \bibfield  {author} {\bibinfo {author} {\bibfnamefont {A.}~\bibnamefont
  {Eddington}}\ and\ \bibinfo {author} {\bibfnamefont {G.}~\bibnamefont
  {Clark}},\ }\href {\doibase 10.1098/rspa.1938.0104} {\bibfield  {journal}
  {\bibinfo  {journal} {Proc. R. Soc. London A}\ }\textbf {\bibinfo {volume}
  {166}},\ \bibinfo {pages} {465–475} (\bibinfo {year} {1938})}\BibitemShut
  {NoStop}%
\bibitem [{\citenamefont {Einstein}\ \emph {et~al.}(1938)\citenamefont
  {Einstein}, \citenamefont {Infeld},\ and\ \citenamefont
  {Hoffmann}}]{Einstein:1938yz}%
  \BibitemOpen
  \bibfield  {author} {\bibinfo {author} {\bibfnamefont {A.}~\bibnamefont
  {Einstein}}, \bibinfo {author} {\bibfnamefont {L.}~\bibnamefont {Infeld}}, \
  and\ \bibinfo {author} {\bibfnamefont {B.}~\bibnamefont {Hoffmann}},\ }\href
  {\doibase 10.2307/1968714} {\bibfield  {journal} {\bibinfo  {journal} {Annals
  Math.}\ }\textbf {\bibinfo {volume} {39}},\ \bibinfo {pages} {65} (\bibinfo
  {year} {1938})}\BibitemShut {NoStop}%
\bibitem [{\citenamefont {Ohta}\ \emph {et~al.}(1973)\citenamefont {Ohta},
  \citenamefont {Okamura}, \citenamefont {Kimura},\ and\ \citenamefont
  {Hiida}}]{Ohta:1973je}%
  \BibitemOpen
  \bibfield  {author} {\bibinfo {author} {\bibfnamefont {T.}~\bibnamefont
  {Ohta}}, \bibinfo {author} {\bibfnamefont {H.}~\bibnamefont {Okamura}},
  \bibinfo {author} {\bibfnamefont {T.}~\bibnamefont {Kimura}}, \ and\ \bibinfo
  {author} {\bibfnamefont {K.}~\bibnamefont {Hiida}},\ }\href {\doibase
  10.1143/PTP.50.492} {\bibfield  {journal} {\bibinfo  {journal} {Prog. Theor.
  Phys.}\ }\textbf {\bibinfo {volume} {50}},\ \bibinfo {pages} {492} (\bibinfo
  {year} {1973})}\BibitemShut {NoStop}%
\bibitem [{\citenamefont {Blanchet}(2024)}]{Blanchet:2013haa}%
  \BibitemOpen
  \bibfield  {author} {\bibinfo {author} {\bibfnamefont {L.}~\bibnamefont
  {Blanchet}},\ }\href {\doibase 10.12942/lrr-2014-2} {\bibfield  {journal}
  {\bibinfo  {journal} {Living Rev. Rel.}\ }\textbf {\bibinfo {volume} {27}},\
  \bibinfo {pages} {4} (\bibinfo {year} {2024})},\ \Eprint
  {http://arxiv.org/abs/1310.1528} {arXiv:1310.1528 [gr-qc]} \BibitemShut
  {NoStop}%
\bibitem [{\citenamefont {Bertotti}(1956)}]{Bertotti:1956pxu}%
  \BibitemOpen
  \bibfield  {author} {\bibinfo {author} {\bibfnamefont {B.}~\bibnamefont
  {Bertotti}},\ }\href {\doibase 10.1007/bf02746175} {\bibfield  {journal}
  {\bibinfo  {journal} {Nuovo Cim.}\ }\textbf {\bibinfo {volume} {4}},\
  \bibinfo {pages} {898} (\bibinfo {year} {1956})}\BibitemShut {NoStop}%
\bibitem [{\citenamefont {Kerr}(1959)}]{Kerr:1959zlt}%
  \BibitemOpen
  \bibfield  {author} {\bibinfo {author} {\bibfnamefont {R.~P.}\ \bibnamefont
  {Kerr}},\ }\href {\doibase 10.1007/bf02732767} {\bibfield  {journal}
  {\bibinfo  {journal} {Nuovo Cim.}\ }\textbf {\bibinfo {volume} {13}},\
  \bibinfo {pages} {469} (\bibinfo {year} {1959})}\BibitemShut {NoStop}%
\bibitem [{\citenamefont {Bertotti}\ and\ \citenamefont
  {Plebanski}(1960)}]{Bertotti:1960wuq}%
  \BibitemOpen
  \bibfield  {author} {\bibinfo {author} {\bibfnamefont {B.}~\bibnamefont
  {Bertotti}}\ and\ \bibinfo {author} {\bibfnamefont {J.}~\bibnamefont
  {Plebanski}},\ }\href {\doibase 10.1016/0003-4916(60)90132-9} {\bibfield
  {journal} {\bibinfo  {journal} {Annals Phys.}\ }\textbf {\bibinfo {volume}
  {11}},\ \bibinfo {pages} {169} (\bibinfo {year} {1960})}\BibitemShut
  {NoStop}%
\bibitem [{\citenamefont {Westpfahl}\ and\ \citenamefont
  {Goller}(1979)}]{Westpfahl:1979gu}%
  \BibitemOpen
  \bibfield  {author} {\bibinfo {author} {\bibfnamefont {K.}~\bibnamefont
  {Westpfahl}}\ and\ \bibinfo {author} {\bibfnamefont {M.}~\bibnamefont
  {Goller}},\ }\href {\doibase 10.1007/BF02817047} {\bibfield  {journal}
  {\bibinfo  {journal} {Lett. Nuovo Cim.}\ }\textbf {\bibinfo {volume} {26}},\
  \bibinfo {pages} {573} (\bibinfo {year} {1979})}\BibitemShut {NoStop}%
\bibitem [{\citenamefont {Portilla}(1980)}]{Portilla:1980uz}%
  \BibitemOpen
  \bibfield  {author} {\bibinfo {author} {\bibfnamefont {M.}~\bibnamefont
  {Portilla}},\ }\href {\doibase 10.1088/0305-4470/13/12/017} {\bibfield
  {journal} {\bibinfo  {journal} {J. Phys. A}\ }\textbf {\bibinfo {volume}
  {13}},\ \bibinfo {pages} {3677} (\bibinfo {year} {1980})}\BibitemShut
  {NoStop}%
\bibitem [{\citenamefont {Bel}\ \emph {et~al.}(1981)\citenamefont {Bel},
  \citenamefont {Damour}, \citenamefont {Deruelle}, \citenamefont {Ibanez},\
  and\ \citenamefont {Martin}}]{Bel:1981be}%
  \BibitemOpen
  \bibfield  {author} {\bibinfo {author} {\bibfnamefont {L.}~\bibnamefont
  {Bel}}, \bibinfo {author} {\bibfnamefont {T.}~\bibnamefont {Damour}},
  \bibinfo {author} {\bibfnamefont {N.}~\bibnamefont {Deruelle}}, \bibinfo
  {author} {\bibfnamefont {J.}~\bibnamefont {Ibanez}}, \ and\ \bibinfo {author}
  {\bibfnamefont {J.}~\bibnamefont {Martin}},\ }\href {\doibase
  10.1007/BF00756073} {\bibfield  {journal} {\bibinfo  {journal} {Gen. Rel.
  Grav.}\ }\textbf {\bibinfo {volume} {13}},\ \bibinfo {pages} {963} (\bibinfo
  {year} {1981})}\BibitemShut {NoStop}%
\bibitem [{\citenamefont {Buonanno}\ \emph {et~al.}(2022)\citenamefont
  {Buonanno}, \citenamefont {Khalil}, \citenamefont {O'Connell}, \citenamefont
  {Roiban}, \citenamefont {Solon},\ and\ \citenamefont
  {Zeng}}]{Buonanno:2022pgc}%
  \BibitemOpen
  \bibfield  {author} {\bibinfo {author} {\bibfnamefont {A.}~\bibnamefont
  {Buonanno}}, \bibinfo {author} {\bibfnamefont {M.}~\bibnamefont {Khalil}},
  \bibinfo {author} {\bibfnamefont {D.}~\bibnamefont {O'Connell}}, \bibinfo
  {author} {\bibfnamefont {R.}~\bibnamefont {Roiban}}, \bibinfo {author}
  {\bibfnamefont {M.~P.}\ \bibnamefont {Solon}}, \ and\ \bibinfo {author}
  {\bibfnamefont {M.}~\bibnamefont {Zeng}},\ }in\ \href@noop {} {\emph
  {\bibinfo {booktitle} {{Snowmass 2021}}}}\ (\bibinfo {year} {2022})\ \Eprint
  {http://arxiv.org/abs/2204.05194} {arXiv:2204.05194 [hep-th]} \BibitemShut
  {NoStop}%
\bibitem [{\citenamefont {Buonanno}\ and\ \citenamefont
  {Damour}(1999)}]{Buonanno:1998gg}%
  \BibitemOpen
  \bibfield  {author} {\bibinfo {author} {\bibfnamefont {A.}~\bibnamefont
  {Buonanno}}\ and\ \bibinfo {author} {\bibfnamefont {T.}~\bibnamefont
  {Damour}},\ }\href {\doibase 10.1103/PhysRevD.59.084006} {\bibfield
  {journal} {\bibinfo  {journal} {Phys. Rev. D}\ }\textbf {\bibinfo {volume}
  {59}},\ \bibinfo {pages} {084006} (\bibinfo {year} {1999})},\ \Eprint
  {http://arxiv.org/abs/gr-qc/9811091} {arXiv:gr-qc/9811091} \BibitemShut
  {NoStop}%
\bibitem [{\citenamefont {Buonanno}\ and\ \citenamefont
  {Damour}(2000)}]{Buonanno:2000ef}%
  \BibitemOpen
  \bibfield  {author} {\bibinfo {author} {\bibfnamefont {A.}~\bibnamefont
  {Buonanno}}\ and\ \bibinfo {author} {\bibfnamefont {T.}~\bibnamefont
  {Damour}},\ }\href {\doibase 10.1103/PhysRevD.62.064015} {\bibfield
  {journal} {\bibinfo  {journal} {Phys. Rev. D}\ }\textbf {\bibinfo {volume}
  {62}},\ \bibinfo {pages} {064015} (\bibinfo {year} {2000})},\ \Eprint
  {http://arxiv.org/abs/gr-qc/0001013} {arXiv:gr-qc/0001013} \BibitemShut
  {NoStop}%
\bibitem [{\citenamefont {Khalil}\ \emph {et~al.}(2022)\citenamefont {Khalil},
  \citenamefont {Buonanno}, \citenamefont {Steinhoff},\ and\ \citenamefont
  {Vines}}]{Khalil:2022ylj}%
  \BibitemOpen
  \bibfield  {author} {\bibinfo {author} {\bibfnamefont {M.}~\bibnamefont
  {Khalil}}, \bibinfo {author} {\bibfnamefont {A.}~\bibnamefont {Buonanno}},
  \bibinfo {author} {\bibfnamefont {J.}~\bibnamefont {Steinhoff}}, \ and\
  \bibinfo {author} {\bibfnamefont {J.}~\bibnamefont {Vines}},\ }\href
  {\doibase 10.1103/PhysRevD.106.024042} {\bibfield  {journal} {\bibinfo
  {journal} {Phys. Rev. D}\ }\textbf {\bibinfo {volume} {106}},\ \bibinfo
  {pages} {024042} (\bibinfo {year} {2022})},\ \Eprint
  {http://arxiv.org/abs/2204.05047} {arXiv:2204.05047 [gr-qc]} \BibitemShut
  {NoStop}%
\bibitem [{\citenamefont {Bjerrum-Bohr}\ \emph {et~al.}(2018)\citenamefont
  {Bjerrum-Bohr}, \citenamefont {Damgaard}, \citenamefont {Festuccia},
  \citenamefont {Plant{\'e}},\ and\ \citenamefont
  {Vanhove}}]{Bjerrum-Bohr:2018xdl}%
  \BibitemOpen
  \bibfield  {author} {\bibinfo {author} {\bibfnamefont {N.~E.~J.}\
  \bibnamefont {Bjerrum-Bohr}}, \bibinfo {author} {\bibfnamefont {P.~H.}\
  \bibnamefont {Damgaard}}, \bibinfo {author} {\bibfnamefont {G.}~\bibnamefont
  {Festuccia}}, \bibinfo {author} {\bibfnamefont {L.}~\bibnamefont
  {Plant{\'e}}}, \ and\ \bibinfo {author} {\bibfnamefont {P.}~\bibnamefont
  {Vanhove}},\ }\href {\doibase 10.1103/PhysRevLett.121.171601} {\bibfield
  {journal} {\bibinfo  {journal} {Phys. Rev. Lett.}\ }\textbf {\bibinfo
  {volume} {121}},\ \bibinfo {pages} {171601} (\bibinfo {year} {2018})},\
  \Eprint {http://arxiv.org/abs/1806.04920} {arXiv:1806.04920 [hep-th]}
  \BibitemShut {NoStop}%
\bibitem [{\citenamefont {Cheung}\ \emph {et~al.}(2018)\citenamefont {Cheung},
  \citenamefont {Rothstein},\ and\ \citenamefont {Solon}}]{Cheung:2018wkq}%
  \BibitemOpen
  \bibfield  {author} {\bibinfo {author} {\bibfnamefont {C.}~\bibnamefont
  {Cheung}}, \bibinfo {author} {\bibfnamefont {I.~Z.}\ \bibnamefont
  {Rothstein}}, \ and\ \bibinfo {author} {\bibfnamefont {M.~P.}\ \bibnamefont
  {Solon}},\ }\href {\doibase 10.1103/PhysRevLett.121.251101} {\bibfield
  {journal} {\bibinfo  {journal} {Phys. Rev. Lett.}\ }\textbf {\bibinfo
  {volume} {121}},\ \bibinfo {pages} {251101} (\bibinfo {year} {2018})},\
  \Eprint {http://arxiv.org/abs/1808.02489} {arXiv:1808.02489 [hep-th]}
  \BibitemShut {NoStop}%
\bibitem [{\citenamefont {Bern}\ \emph
  {et~al.}(2019{\natexlab{a}})\citenamefont {Bern}, \citenamefont {Cheung},
  \citenamefont {Roiban}, \citenamefont {Shen}, \citenamefont {Solon},\ and\
  \citenamefont {Zeng}}]{Bern:2019nnu}%
  \BibitemOpen
  \bibfield  {author} {\bibinfo {author} {\bibfnamefont {Z.}~\bibnamefont
  {Bern}}, \bibinfo {author} {\bibfnamefont {C.}~\bibnamefont {Cheung}},
  \bibinfo {author} {\bibfnamefont {R.}~\bibnamefont {Roiban}}, \bibinfo
  {author} {\bibfnamefont {C.-H.}\ \bibnamefont {Shen}}, \bibinfo {author}
  {\bibfnamefont {M.~P.}\ \bibnamefont {Solon}}, \ and\ \bibinfo {author}
  {\bibfnamefont {M.}~\bibnamefont {Zeng}},\ }\href {\doibase
  10.1103/PhysRevLett.122.201603} {\bibfield  {journal} {\bibinfo  {journal}
  {Phys. Rev. Lett.}\ }\textbf {\bibinfo {volume} {122}},\ \bibinfo {pages}
  {201603} (\bibinfo {year} {2019}{\natexlab{a}})},\ \Eprint
  {http://arxiv.org/abs/1901.04424} {arXiv:1901.04424 [hep-th]} \BibitemShut
  {NoStop}%
\bibitem [{\citenamefont {Bern}\ \emph {et~al.}(2021)\citenamefont {Bern},
  \citenamefont {Parra-Martinez}, \citenamefont {Roiban}, \citenamefont {Ruf},
  \citenamefont {Shen}, \citenamefont {Solon},\ and\ \citenamefont
  {Zeng}}]{Bern:2021dqo}%
  \BibitemOpen
  \bibfield  {author} {\bibinfo {author} {\bibfnamefont {Z.}~\bibnamefont
  {Bern}}, \bibinfo {author} {\bibfnamefont {J.}~\bibnamefont
  {Parra-Martinez}}, \bibinfo {author} {\bibfnamefont {R.}~\bibnamefont
  {Roiban}}, \bibinfo {author} {\bibfnamefont {M.~S.}\ \bibnamefont {Ruf}},
  \bibinfo {author} {\bibfnamefont {C.-H.}\ \bibnamefont {Shen}}, \bibinfo
  {author} {\bibfnamefont {M.~P.}\ \bibnamefont {Solon}}, \ and\ \bibinfo
  {author} {\bibfnamefont {M.}~\bibnamefont {Zeng}},\ }\href {\doibase
  10.1103/PhysRevLett.126.171601} {\bibfield  {journal} {\bibinfo  {journal}
  {Phys. Rev. Lett.}\ }\textbf {\bibinfo {volume} {126}},\ \bibinfo {pages}
  {171601} (\bibinfo {year} {2021})},\ \Eprint
  {http://arxiv.org/abs/2101.07254} {arXiv:2101.07254 [hep-th]} \BibitemShut
  {NoStop}%
\bibitem [{\citenamefont {Parra-Martinez}\ \emph {et~al.}(2020)\citenamefont
  {Parra-Martinez}, \citenamefont {Ruf},\ and\ \citenamefont
  {Zeng}}]{Parra-Martinez:2020dzs}%
  \BibitemOpen
  \bibfield  {author} {\bibinfo {author} {\bibfnamefont {J.}~\bibnamefont
  {Parra-Martinez}}, \bibinfo {author} {\bibfnamefont {M.~S.}\ \bibnamefont
  {Ruf}}, \ and\ \bibinfo {author} {\bibfnamefont {M.}~\bibnamefont {Zeng}},\
  }\href {\doibase 10.1007/JHEP11(2020)023} {\bibfield  {journal} {\bibinfo
  {journal} {JHEP}\ }\textbf {\bibinfo {volume} {11}},\ \bibinfo {pages} {023}
  (\bibinfo {year} {2020})},\ \Eprint {http://arxiv.org/abs/2005.04236}
  {arXiv:2005.04236 [hep-th]} \BibitemShut {NoStop}%
\bibitem [{\citenamefont {Di~Vecchia}\ \emph {et~al.}(2020)\citenamefont
  {Di~Vecchia}, \citenamefont {Heissenberg}, \citenamefont {Russo},\ and\
  \citenamefont {Veneziano}}]{DiVecchia:2020ymx}%
  \BibitemOpen
  \bibfield  {author} {\bibinfo {author} {\bibfnamefont {P.}~\bibnamefont
  {Di~Vecchia}}, \bibinfo {author} {\bibfnamefont {C.}~\bibnamefont
  {Heissenberg}}, \bibinfo {author} {\bibfnamefont {R.}~\bibnamefont {Russo}},
  \ and\ \bibinfo {author} {\bibfnamefont {G.}~\bibnamefont {Veneziano}},\
  }\href {\doibase 10.1016/j.physletb.2020.135924} {\bibfield  {journal}
  {\bibinfo  {journal} {Phys. Lett. B}\ }\textbf {\bibinfo {volume} {811}},\
  \bibinfo {pages} {135924} (\bibinfo {year} {2020})},\ \Eprint
  {http://arxiv.org/abs/2008.12743} {arXiv:2008.12743 [hep-th]} \BibitemShut
  {NoStop}%
\bibitem [{\citenamefont {Di~Vecchia}\ \emph {et~al.}(2021)\citenamefont
  {Di~Vecchia}, \citenamefont {Heissenberg}, \citenamefont {Russo},\ and\
  \citenamefont {Veneziano}}]{DiVecchia:2021bdo}%
  \BibitemOpen
  \bibfield  {author} {\bibinfo {author} {\bibfnamefont {P.}~\bibnamefont
  {Di~Vecchia}}, \bibinfo {author} {\bibfnamefont {C.}~\bibnamefont
  {Heissenberg}}, \bibinfo {author} {\bibfnamefont {R.}~\bibnamefont {Russo}},
  \ and\ \bibinfo {author} {\bibfnamefont {G.}~\bibnamefont {Veneziano}},\
  }\href {\doibase 10.1007/JHEP07(2021)169} {\bibfield  {journal} {\bibinfo
  {journal} {JHEP}\ }\textbf {\bibinfo {volume} {07}},\ \bibinfo {pages} {169}
  (\bibinfo {year} {2021})},\ \Eprint {http://arxiv.org/abs/2104.03256}
  {arXiv:2104.03256 [hep-th]} \BibitemShut {NoStop}%
\bibitem [{\citenamefont {Bjerrum-Bohr}\ \emph {et~al.}(2022)\citenamefont
  {Bjerrum-Bohr}, \citenamefont {Plant\'e},\ and\ \citenamefont
  {Vanhove}}]{Bjerrum-Bohr:2021wwt}%
  \BibitemOpen
  \bibfield  {author} {\bibinfo {author} {\bibfnamefont {N.~E.~J.}\
  \bibnamefont {Bjerrum-Bohr}}, \bibinfo {author} {\bibfnamefont
  {L.}~\bibnamefont {Plant\'e}}, \ and\ \bibinfo {author} {\bibfnamefont
  {P.}~\bibnamefont {Vanhove}},\ }\href {\doibase 10.1007/JHEP03(2022)071}
  {\bibfield  {journal} {\bibinfo  {journal} {JHEP}\ }\textbf {\bibinfo
  {volume} {03}},\ \bibinfo {pages} {071} (\bibinfo {year} {2022})},\ \Eprint
  {http://arxiv.org/abs/2111.02976} {arXiv:2111.02976 [hep-th]} \BibitemShut
  {NoStop}%
\bibitem [{\citenamefont {Damgaard}\ \emph {et~al.}(2019)\citenamefont
  {Damgaard}, \citenamefont {Haddad},\ and\ \citenamefont
  {Helset}}]{Damgaard:2019lfh}%
  \BibitemOpen
  \bibfield  {author} {\bibinfo {author} {\bibfnamefont {P.~H.}\ \bibnamefont
  {Damgaard}}, \bibinfo {author} {\bibfnamefont {K.}~\bibnamefont {Haddad}}, \
  and\ \bibinfo {author} {\bibfnamefont {A.}~\bibnamefont {Helset}},\ }\href
  {\doibase 10.1007/JHEP11(2019)070} {\bibfield  {journal} {\bibinfo  {journal}
  {JHEP}\ }\textbf {\bibinfo {volume} {11}},\ \bibinfo {pages} {070} (\bibinfo
  {year} {2019})},\ \Eprint {http://arxiv.org/abs/1908.10308} {arXiv:1908.10308
  [hep-ph]} \BibitemShut {NoStop}%
\bibitem [{\citenamefont {Aoude}\ \emph {et~al.}(2020)\citenamefont {Aoude},
  \citenamefont {Haddad},\ and\ \citenamefont {Helset}}]{Aoude:2020onz}%
  \BibitemOpen
  \bibfield  {author} {\bibinfo {author} {\bibfnamefont {R.}~\bibnamefont
  {Aoude}}, \bibinfo {author} {\bibfnamefont {K.}~\bibnamefont {Haddad}}, \
  and\ \bibinfo {author} {\bibfnamefont {A.}~\bibnamefont {Helset}},\ }\href
  {\doibase 10.1007/JHEP05(2020)051} {\bibfield  {journal} {\bibinfo  {journal}
  {JHEP}\ }\textbf {\bibinfo {volume} {05}},\ \bibinfo {pages} {051} (\bibinfo
  {year} {2020})},\ \Eprint {http://arxiv.org/abs/2001.09164} {arXiv:2001.09164
  [hep-th]} \BibitemShut {NoStop}%
\bibitem [{\citenamefont {Brandhuber}\ \emph
  {et~al.}(2021{\natexlab{a}})\citenamefont {Brandhuber}, \citenamefont {Chen},
  \citenamefont {Travaglini},\ and\ \citenamefont {Wen}}]{Brandhuber:2021kpo}%
  \BibitemOpen
  \bibfield  {author} {\bibinfo {author} {\bibfnamefont {A.}~\bibnamefont
  {Brandhuber}}, \bibinfo {author} {\bibfnamefont {G.}~\bibnamefont {Chen}},
  \bibinfo {author} {\bibfnamefont {G.}~\bibnamefont {Travaglini}}, \ and\
  \bibinfo {author} {\bibfnamefont {C.}~\bibnamefont {Wen}},\ }\href {\doibase
  10.1007/JHEP07(2021)047} {\bibfield  {journal} {\bibinfo  {journal} {JHEP}\
  }\textbf {\bibinfo {volume} {07}},\ \bibinfo {pages} {047} (\bibinfo {year}
  {2021}{\natexlab{a}})},\ \Eprint {http://arxiv.org/abs/2104.11206}
  {arXiv:2104.11206 [hep-th]} \BibitemShut {NoStop}%
\bibitem [{\citenamefont {Brandhuber}\ \emph {et~al.}(2023)\citenamefont
  {Brandhuber}, \citenamefont {Brown}, \citenamefont {Chen}, \citenamefont
  {De~Angelis}, \citenamefont {Gowdy},\ and\ \citenamefont
  {Travaglini}}]{Brandhuber:2023hhy}%
  \BibitemOpen
  \bibfield  {author} {\bibinfo {author} {\bibfnamefont {A.}~\bibnamefont
  {Brandhuber}}, \bibinfo {author} {\bibfnamefont {G.~R.}\ \bibnamefont
  {Brown}}, \bibinfo {author} {\bibfnamefont {G.}~\bibnamefont {Chen}},
  \bibinfo {author} {\bibfnamefont {S.}~\bibnamefont {De~Angelis}}, \bibinfo
  {author} {\bibfnamefont {J.}~\bibnamefont {Gowdy}}, \ and\ \bibinfo {author}
  {\bibfnamefont {G.}~\bibnamefont {Travaglini}},\ }\href {\doibase
  10.1007/JHEP06(2023)048} {\bibfield  {journal} {\bibinfo  {journal} {JHEP}\
  }\textbf {\bibinfo {volume} {06}},\ \bibinfo {pages} {048} (\bibinfo {year}
  {2023})},\ \Eprint {http://arxiv.org/abs/2303.06111} {arXiv:2303.06111
  [hep-th]} \BibitemShut {NoStop}%
\bibitem [{\citenamefont {Kosower}\ \emph {et~al.}(2019)\citenamefont
  {Kosower}, \citenamefont {Maybee},\ and\ \citenamefont
  {O'Connell}}]{Kosower:2018adc}%
  \BibitemOpen
  \bibfield  {author} {\bibinfo {author} {\bibfnamefont {D.~A.}\ \bibnamefont
  {Kosower}}, \bibinfo {author} {\bibfnamefont {B.}~\bibnamefont {Maybee}}, \
  and\ \bibinfo {author} {\bibfnamefont {D.}~\bibnamefont {O'Connell}},\ }\href
  {\doibase 10.1007/JHEP02(2019)137} {\bibfield  {journal} {\bibinfo  {journal}
  {JHEP}\ }\textbf {\bibinfo {volume} {02}},\ \bibinfo {pages} {137} (\bibinfo
  {year} {2019})},\ \Eprint {http://arxiv.org/abs/1811.10950} {arXiv:1811.10950
  [hep-th]} \BibitemShut {NoStop}%
\bibitem [{\citenamefont {Herrmann}\ \emph
  {et~al.}(2021{\natexlab{a}})\citenamefont {Herrmann}, \citenamefont
  {Parra-Martinez}, \citenamefont {Ruf},\ and\ \citenamefont
  {Zeng}}]{Herrmann:2021tct}%
  \BibitemOpen
  \bibfield  {author} {\bibinfo {author} {\bibfnamefont {E.}~\bibnamefont
  {Herrmann}}, \bibinfo {author} {\bibfnamefont {J.}~\bibnamefont
  {Parra-Martinez}}, \bibinfo {author} {\bibfnamefont {M.~S.}\ \bibnamefont
  {Ruf}}, \ and\ \bibinfo {author} {\bibfnamefont {M.}~\bibnamefont {Zeng}},\
  }\href {\doibase 10.1007/JHEP10(2021)148} {\bibfield  {journal} {\bibinfo
  {journal} {JHEP}\ }\textbf {\bibinfo {volume} {10}},\ \bibinfo {pages} {148}
  (\bibinfo {year} {2021}{\natexlab{a}})},\ \Eprint
  {http://arxiv.org/abs/2104.03957} {arXiv:2104.03957 [hep-th]} \BibitemShut
  {NoStop}%
\bibitem [{\citenamefont {Cristofoli}\ \emph {et~al.}(2022)\citenamefont
  {Cristofoli}, \citenamefont {Gonzo}, \citenamefont {Kosower},\ and\
  \citenamefont {O'Connell}}]{Cristofoli:2021vyo}%
  \BibitemOpen
  \bibfield  {author} {\bibinfo {author} {\bibfnamefont {A.}~\bibnamefont
  {Cristofoli}}, \bibinfo {author} {\bibfnamefont {R.}~\bibnamefont {Gonzo}},
  \bibinfo {author} {\bibfnamefont {D.~A.}\ \bibnamefont {Kosower}}, \ and\
  \bibinfo {author} {\bibfnamefont {D.}~\bibnamefont {O'Connell}},\ }\href
  {\doibase 10.1103/PhysRevD.106.056007} {\bibfield  {journal} {\bibinfo
  {journal} {Phys. Rev. D}\ }\textbf {\bibinfo {volume} {106}},\ \bibinfo
  {pages} {056007} (\bibinfo {year} {2022})},\ \Eprint
  {http://arxiv.org/abs/2107.10193} {arXiv:2107.10193 [hep-th]} \BibitemShut
  {NoStop}%
\bibitem [{\citenamefont {Cristofoli}\ \emph {et~al.}(2024)\citenamefont
  {Cristofoli}, \citenamefont {Gonzo}, \citenamefont {Moynihan}, \citenamefont
  {O'Connell}, \citenamefont {Ross}, \citenamefont {Sergola},\ and\
  \citenamefont {White}}]{Cristofoli:2021jas}%
  \BibitemOpen
  \bibfield  {author} {\bibinfo {author} {\bibfnamefont {A.}~\bibnamefont
  {Cristofoli}}, \bibinfo {author} {\bibfnamefont {R.}~\bibnamefont {Gonzo}},
  \bibinfo {author} {\bibfnamefont {N.}~\bibnamefont {Moynihan}}, \bibinfo
  {author} {\bibfnamefont {D.}~\bibnamefont {O'Connell}}, \bibinfo {author}
  {\bibfnamefont {A.}~\bibnamefont {Ross}}, \bibinfo {author} {\bibfnamefont
  {M.}~\bibnamefont {Sergola}}, \ and\ \bibinfo {author} {\bibfnamefont
  {C.~D.}\ \bibnamefont {White}},\ }\href {\doibase 10.1007/JHEP06(2024)181}
  {\bibfield  {journal} {\bibinfo  {journal} {JHEP}\ }\textbf {\bibinfo
  {volume} {06}},\ \bibinfo {pages} {181} (\bibinfo {year} {2024})},\ \Eprint
  {http://arxiv.org/abs/2112.07556} {arXiv:2112.07556 [hep-th]} \BibitemShut
  {NoStop}%
\bibitem [{\citenamefont {K{\"a}lin}\ and\ \citenamefont
  {Porto}(2020{\natexlab{a}})}]{Kalin:2020mvi}%
  \BibitemOpen
  \bibfield  {author} {\bibinfo {author} {\bibfnamefont {G.}~\bibnamefont
  {K{\"a}lin}}\ and\ \bibinfo {author} {\bibfnamefont {R.~A.}\ \bibnamefont
  {Porto}},\ }\href {\doibase 10.1007/JHEP11(2020)106} {\bibfield  {journal}
  {\bibinfo  {journal} {JHEP}\ }\textbf {\bibinfo {volume} {11}},\ \bibinfo
  {pages} {106} (\bibinfo {year} {2020}{\natexlab{a}})},\ \Eprint
  {http://arxiv.org/abs/2006.01184} {arXiv:2006.01184 [hep-th]} \BibitemShut
  {NoStop}%
\bibitem [{\citenamefont {Mougiakakos}\ \emph {et~al.}(2021)\citenamefont
  {Mougiakakos}, \citenamefont {Riva},\ and\ \citenamefont
  {Vernizzi}}]{Mougiakakos:2021ckm}%
  \BibitemOpen
  \bibfield  {author} {\bibinfo {author} {\bibfnamefont {S.}~\bibnamefont
  {Mougiakakos}}, \bibinfo {author} {\bibfnamefont {M.~M.}\ \bibnamefont
  {Riva}}, \ and\ \bibinfo {author} {\bibfnamefont {F.}~\bibnamefont
  {Vernizzi}},\ }\href {\doibase 10.1103/PhysRevD.104.024041} {\bibfield
  {journal} {\bibinfo  {journal} {Phys. Rev. D}\ }\textbf {\bibinfo {volume}
  {104}},\ \bibinfo {pages} {024041} (\bibinfo {year} {2021})},\ \Eprint
  {http://arxiv.org/abs/2102.08339} {arXiv:2102.08339 [gr-qc]} \BibitemShut
  {NoStop}%
\bibitem [{\citenamefont {Mogull}\ \emph {et~al.}(2021)\citenamefont {Mogull},
  \citenamefont {Plefka},\ and\ \citenamefont {Steinhoff}}]{Mogull:2020sak}%
  \BibitemOpen
  \bibfield  {author} {\bibinfo {author} {\bibfnamefont {G.}~\bibnamefont
  {Mogull}}, \bibinfo {author} {\bibfnamefont {J.}~\bibnamefont {Plefka}}, \
  and\ \bibinfo {author} {\bibfnamefont {J.}~\bibnamefont {Steinhoff}},\ }\href
  {\doibase 10.1007/JHEP02(2021)048} {\bibfield  {journal} {\bibinfo  {journal}
  {JHEP}\ }\textbf {\bibinfo {volume} {02}},\ \bibinfo {pages} {048} (\bibinfo
  {year} {2021})},\ \Eprint {http://arxiv.org/abs/2010.02865} {arXiv:2010.02865
  [hep-th]} \BibitemShut {NoStop}%
\bibitem [{\citenamefont {Jakobsen}\ \emph {et~al.}(2021)\citenamefont
  {Jakobsen}, \citenamefont {Mogull}, \citenamefont {Plefka},\ and\
  \citenamefont {Steinhoff}}]{Jakobsen:2021smu}%
  \BibitemOpen
  \bibfield  {author} {\bibinfo {author} {\bibfnamefont {G.~U.}\ \bibnamefont
  {Jakobsen}}, \bibinfo {author} {\bibfnamefont {G.}~\bibnamefont {Mogull}},
  \bibinfo {author} {\bibfnamefont {J.}~\bibnamefont {Plefka}}, \ and\ \bibinfo
  {author} {\bibfnamefont {J.}~\bibnamefont {Steinhoff}},\ }\href {\doibase
  10.1103/PhysRevLett.126.201103} {\bibfield  {journal} {\bibinfo  {journal}
  {Phys. Rev. Lett.}\ }\textbf {\bibinfo {volume} {126}},\ \bibinfo {pages}
  {201103} (\bibinfo {year} {2021})},\ \Eprint
  {http://arxiv.org/abs/2101.12688} {arXiv:2101.12688 [gr-qc]} \BibitemShut
  {NoStop}%
\bibitem [{\citenamefont {Jakobsen}\ \emph {et~al.}(2022)\citenamefont
  {Jakobsen}, \citenamefont {Mogull}, \citenamefont {Plefka},\ and\
  \citenamefont {Sauer}}]{Jakobsen:2022psy}%
  \BibitemOpen
  \bibfield  {author} {\bibinfo {author} {\bibfnamefont {G.~U.}\ \bibnamefont
  {Jakobsen}}, \bibinfo {author} {\bibfnamefont {G.}~\bibnamefont {Mogull}},
  \bibinfo {author} {\bibfnamefont {J.}~\bibnamefont {Plefka}}, \ and\ \bibinfo
  {author} {\bibfnamefont {B.}~\bibnamefont {Sauer}},\ }\href {\doibase
  10.1007/JHEP10(2022)128} {\bibfield  {journal} {\bibinfo  {journal} {JHEP}\
  }\textbf {\bibinfo {volume} {10}},\ \bibinfo {pages} {128} (\bibinfo {year}
  {2022})},\ \Eprint {http://arxiv.org/abs/2207.00569} {arXiv:2207.00569
  [hep-th]} \BibitemShut {NoStop}%
\bibitem [{\citenamefont {Cheung}\ \emph {et~al.}(2024)\citenamefont {Cheung},
  \citenamefont {Parra-Martinez}, \citenamefont {Rothstein}, \citenamefont
  {Shah},\ and\ \citenamefont {Wilson-Gerow}}]{Cheung:2023lnj}%
  \BibitemOpen
  \bibfield  {author} {\bibinfo {author} {\bibfnamefont {C.}~\bibnamefont
  {Cheung}}, \bibinfo {author} {\bibfnamefont {J.}~\bibnamefont
  {Parra-Martinez}}, \bibinfo {author} {\bibfnamefont {I.~Z.}\ \bibnamefont
  {Rothstein}}, \bibinfo {author} {\bibfnamefont {N.}~\bibnamefont {Shah}}, \
  and\ \bibinfo {author} {\bibfnamefont {J.}~\bibnamefont {Wilson-Gerow}},\
  }\href {\doibase 10.1103/PhysRevLett.132.091402} {\bibfield  {journal}
  {\bibinfo  {journal} {Phys. Rev. Lett.}\ }\textbf {\bibinfo {volume} {132}},\
  \bibinfo {pages} {091402} (\bibinfo {year} {2024})},\ \Eprint
  {http://arxiv.org/abs/2308.14832} {arXiv:2308.14832 [hep-th]} \BibitemShut
  {NoStop}%
\bibitem [{\citenamefont {Kosmopoulos}\ and\ \citenamefont
  {Solon}(2024)}]{Kosmopoulos:2023bwc}%
  \BibitemOpen
  \bibfield  {author} {\bibinfo {author} {\bibfnamefont {D.}~\bibnamefont
  {Kosmopoulos}}\ and\ \bibinfo {author} {\bibfnamefont {M.~P.}\ \bibnamefont
  {Solon}},\ }\href {\doibase 10.1007/JHEP03(2024)125} {\bibfield  {journal}
  {\bibinfo  {journal} {JHEP}\ }\textbf {\bibinfo {volume} {03}},\ \bibinfo
  {pages} {125} (\bibinfo {year} {2024})},\ \Eprint
  {http://arxiv.org/abs/2308.15304} {arXiv:2308.15304 [hep-th]} \BibitemShut
  {NoStop}%
\bibitem [{\citenamefont {Bern}\ \emph
  {et~al.}(2019{\natexlab{b}})\citenamefont {Bern}, \citenamefont {Cheung},
  \citenamefont {Roiban}, \citenamefont {Shen}, \citenamefont {Solon},\ and\
  \citenamefont {Zeng}}]{Bern:2019crd}%
  \BibitemOpen
  \bibfield  {author} {\bibinfo {author} {\bibfnamefont {Z.}~\bibnamefont
  {Bern}}, \bibinfo {author} {\bibfnamefont {C.}~\bibnamefont {Cheung}},
  \bibinfo {author} {\bibfnamefont {R.}~\bibnamefont {Roiban}}, \bibinfo
  {author} {\bibfnamefont {C.-H.}\ \bibnamefont {Shen}}, \bibinfo {author}
  {\bibfnamefont {M.~P.}\ \bibnamefont {Solon}}, \ and\ \bibinfo {author}
  {\bibfnamefont {M.}~\bibnamefont {Zeng}},\ }\href {\doibase
  10.1007/JHEP10(2019)206} {\bibfield  {journal} {\bibinfo  {journal} {JHEP}\
  }\textbf {\bibinfo {volume} {10}},\ \bibinfo {pages} {206} (\bibinfo {year}
  {2019}{\natexlab{b}})},\ \Eprint {http://arxiv.org/abs/1908.01493}
  {arXiv:1908.01493 [hep-th]} \BibitemShut {NoStop}%
\bibitem [{\citenamefont {K\"alin}\ \emph {et~al.}(2020)\citenamefont
  {K\"alin}, \citenamefont {Liu},\ and\ \citenamefont {Porto}}]{Kalin:2020fhe}%
  \BibitemOpen
  \bibfield  {author} {\bibinfo {author} {\bibfnamefont {G.}~\bibnamefont
  {K\"alin}}, \bibinfo {author} {\bibfnamefont {Z.}~\bibnamefont {Liu}}, \ and\
  \bibinfo {author} {\bibfnamefont {R.~A.}\ \bibnamefont {Porto}},\ }\href
  {\doibase 10.1103/PhysRevLett.125.261103} {\bibfield  {journal} {\bibinfo
  {journal} {Phys. Rev. Lett.}\ }\textbf {\bibinfo {volume} {125}},\ \bibinfo
  {pages} {261103} (\bibinfo {year} {2020})},\ \Eprint
  {http://arxiv.org/abs/2007.04977} {arXiv:2007.04977 [hep-th]} \BibitemShut
  {NoStop}%
\bibitem [{\citenamefont {Brandhuber}\ \emph
  {et~al.}(2021{\natexlab{b}})\citenamefont {Brandhuber}, \citenamefont {Chen},
  \citenamefont {Travaglini},\ and\ \citenamefont {Wen}}]{Brandhuber:2021eyq}%
  \BibitemOpen
  \bibfield  {author} {\bibinfo {author} {\bibfnamefont {A.}~\bibnamefont
  {Brandhuber}}, \bibinfo {author} {\bibfnamefont {G.}~\bibnamefont {Chen}},
  \bibinfo {author} {\bibfnamefont {G.}~\bibnamefont {Travaglini}}, \ and\
  \bibinfo {author} {\bibfnamefont {C.}~\bibnamefont {Wen}},\ }\href {\doibase
  10.1007/JHEP10(2021)118} {\bibfield  {journal} {\bibinfo  {journal} {JHEP}\
  }\textbf {\bibinfo {volume} {10}},\ \bibinfo {pages} {118} (\bibinfo {year}
  {2021}{\natexlab{b}})},\ \Eprint {http://arxiv.org/abs/2108.04216}
  {arXiv:2108.04216 [hep-th]} \BibitemShut {NoStop}%
\bibitem [{\citenamefont {Di~Vecchia}\ \emph {et~al.}(2024)\citenamefont
  {Di~Vecchia}, \citenamefont {Heissenberg}, \citenamefont {Russo},\ and\
  \citenamefont {Veneziano}}]{DiVecchia:2023frv}%
  \BibitemOpen
  \bibfield  {author} {\bibinfo {author} {\bibfnamefont {P.}~\bibnamefont
  {Di~Vecchia}}, \bibinfo {author} {\bibfnamefont {C.}~\bibnamefont
  {Heissenberg}}, \bibinfo {author} {\bibfnamefont {R.}~\bibnamefont {Russo}},
  \ and\ \bibinfo {author} {\bibfnamefont {G.}~\bibnamefont {Veneziano}},\
  }\href {\doibase 10.1016/j.physrep.2024.06.002} {\bibfield  {journal}
  {\bibinfo  {journal} {Phys. Rept.}\ }\textbf {\bibinfo {volume} {1083}},\
  \bibinfo {pages} {1} (\bibinfo {year} {2024})},\ \Eprint
  {http://arxiv.org/abs/2306.16488} {arXiv:2306.16488 [hep-th]} \BibitemShut
  {NoStop}%
\bibitem [{\citenamefont {Dlapa}\ \emph
  {et~al.}(2022{\natexlab{a}})\citenamefont {Dlapa}, \citenamefont {K\"alin},
  \citenamefont {Liu},\ and\ \citenamefont {Porto}}]{Dlapa:2021npj}%
  \BibitemOpen
  \bibfield  {author} {\bibinfo {author} {\bibfnamefont {C.}~\bibnamefont
  {Dlapa}}, \bibinfo {author} {\bibfnamefont {G.}~\bibnamefont {K\"alin}},
  \bibinfo {author} {\bibfnamefont {Z.}~\bibnamefont {Liu}}, \ and\ \bibinfo
  {author} {\bibfnamefont {R.~A.}\ \bibnamefont {Porto}},\ }\href {\doibase
  10.1016/j.physletb.2022.137203} {\bibfield  {journal} {\bibinfo  {journal}
  {Phys. Lett. B}\ }\textbf {\bibinfo {volume} {831}},\ \bibinfo {pages}
  {137203} (\bibinfo {year} {2022}{\natexlab{a}})},\ \Eprint
  {http://arxiv.org/abs/2106.08276} {arXiv:2106.08276 [hep-th]} \BibitemShut
  {NoStop}%
\bibitem [{\citenamefont {Bern}\ \emph {et~al.}(2022)\citenamefont {Bern},
  \citenamefont {Parra-Martinez}, \citenamefont {Roiban}, \citenamefont {Ruf},
  \citenamefont {Shen}, \citenamefont {Solon},\ and\ \citenamefont
  {Zeng}}]{Bern:2021yeh}%
  \BibitemOpen
  \bibfield  {author} {\bibinfo {author} {\bibfnamefont {Z.}~\bibnamefont
  {Bern}}, \bibinfo {author} {\bibfnamefont {J.}~\bibnamefont
  {Parra-Martinez}}, \bibinfo {author} {\bibfnamefont {R.}~\bibnamefont
  {Roiban}}, \bibinfo {author} {\bibfnamefont {M.~S.}\ \bibnamefont {Ruf}},
  \bibinfo {author} {\bibfnamefont {C.-H.}\ \bibnamefont {Shen}}, \bibinfo
  {author} {\bibfnamefont {M.~P.}\ \bibnamefont {Solon}}, \ and\ \bibinfo
  {author} {\bibfnamefont {M.}~\bibnamefont {Zeng}},\ }\href {\doibase
  10.1103/PhysRevLett.128.161103} {\bibfield  {journal} {\bibinfo  {journal}
  {Phys. Rev. Lett.}\ }\textbf {\bibinfo {volume} {128}},\ \bibinfo {pages}
  {161103} (\bibinfo {year} {2022})},\ \Eprint
  {http://arxiv.org/abs/2112.10750} {arXiv:2112.10750 [hep-th]} \BibitemShut
  {NoStop}%
\bibitem [{\citenamefont {Dlapa}\ \emph
  {et~al.}(2022{\natexlab{b}})\citenamefont {Dlapa}, \citenamefont {K\"alin},
  \citenamefont {Liu},\ and\ \citenamefont {Porto}}]{Dlapa:2021vgp}%
  \BibitemOpen
  \bibfield  {author} {\bibinfo {author} {\bibfnamefont {C.}~\bibnamefont
  {Dlapa}}, \bibinfo {author} {\bibfnamefont {G.}~\bibnamefont {K\"alin}},
  \bibinfo {author} {\bibfnamefont {Z.}~\bibnamefont {Liu}}, \ and\ \bibinfo
  {author} {\bibfnamefont {R.~A.}\ \bibnamefont {Porto}},\ }\href {\doibase
  10.1103/PhysRevLett.128.161104} {\bibfield  {journal} {\bibinfo  {journal}
  {Phys. Rev. Lett.}\ }\textbf {\bibinfo {volume} {128}},\ \bibinfo {pages}
  {161104} (\bibinfo {year} {2022}{\natexlab{b}})},\ \Eprint
  {http://arxiv.org/abs/2112.11296} {arXiv:2112.11296 [hep-th]} \BibitemShut
  {NoStop}%
\bibitem [{\citenamefont {Dlapa}\ \emph
  {et~al.}(2023{\natexlab{a}})\citenamefont {Dlapa}, \citenamefont {K\"alin},
  \citenamefont {Liu}, \citenamefont {Neef},\ and\ \citenamefont
  {Porto}}]{Dlapa:2022lmu}%
  \BibitemOpen
  \bibfield  {author} {\bibinfo {author} {\bibfnamefont {C.}~\bibnamefont
  {Dlapa}}, \bibinfo {author} {\bibfnamefont {G.}~\bibnamefont {K\"alin}},
  \bibinfo {author} {\bibfnamefont {Z.}~\bibnamefont {Liu}}, \bibinfo {author}
  {\bibfnamefont {J.}~\bibnamefont {Neef}}, \ and\ \bibinfo {author}
  {\bibfnamefont {R.~A.}\ \bibnamefont {Porto}},\ }\href {\doibase
  10.1103/PhysRevLett.130.101401} {\bibfield  {journal} {\bibinfo  {journal}
  {Phys. Rev. Lett.}\ }\textbf {\bibinfo {volume} {130}},\ \bibinfo {pages}
  {101401} (\bibinfo {year} {2023}{\natexlab{a}})},\ \Eprint
  {http://arxiv.org/abs/2210.05541} {arXiv:2210.05541 [hep-th]} \BibitemShut
  {NoStop}%
\bibitem [{\citenamefont {Jakobsen}\ \emph
  {et~al.}(2023{\natexlab{a}})\citenamefont {Jakobsen}, \citenamefont {Mogull},
  \citenamefont {Plefka}, \citenamefont {Sauer},\ and\ \citenamefont
  {Xu}}]{Jakobsen:2023ndj}%
  \BibitemOpen
  \bibfield  {author} {\bibinfo {author} {\bibfnamefont {G.~U.}\ \bibnamefont
  {Jakobsen}}, \bibinfo {author} {\bibfnamefont {G.}~\bibnamefont {Mogull}},
  \bibinfo {author} {\bibfnamefont {J.}~\bibnamefont {Plefka}}, \bibinfo
  {author} {\bibfnamefont {B.}~\bibnamefont {Sauer}}, \ and\ \bibinfo {author}
  {\bibfnamefont {Y.}~\bibnamefont {Xu}},\ }\href {\doibase
  10.1103/PhysRevLett.131.151401} {\bibfield  {journal} {\bibinfo  {journal}
  {Phys. Rev. Lett.}\ }\textbf {\bibinfo {volume} {131}},\ \bibinfo {pages}
  {151401} (\bibinfo {year} {2023}{\natexlab{a}})},\ \Eprint
  {http://arxiv.org/abs/2306.01714} {arXiv:2306.01714 [hep-th]} \BibitemShut
  {NoStop}%
\bibitem [{\citenamefont {Damgaard}\ \emph {et~al.}(2023)\citenamefont
  {Damgaard}, \citenamefont {Hansen}, \citenamefont {Plant\'e},\ and\
  \citenamefont {Vanhove}}]{Damgaard:2023ttc}%
  \BibitemOpen
  \bibfield  {author} {\bibinfo {author} {\bibfnamefont {P.~H.}\ \bibnamefont
  {Damgaard}}, \bibinfo {author} {\bibfnamefont {E.~R.}\ \bibnamefont
  {Hansen}}, \bibinfo {author} {\bibfnamefont {L.}~\bibnamefont {Plant\'e}}, \
  and\ \bibinfo {author} {\bibfnamefont {P.}~\bibnamefont {Vanhove}},\ }\href
  {\doibase 10.1007/JHEP09(2023)183} {\bibfield  {journal} {\bibinfo  {journal}
  {JHEP}\ }\textbf {\bibinfo {volume} {09}},\ \bibinfo {pages} {183} (\bibinfo
  {year} {2023})},\ \Eprint {http://arxiv.org/abs/2307.04746} {arXiv:2307.04746
  [hep-th]} \BibitemShut {NoStop}%
\bibitem [{\citenamefont {Jakobsen}\ \emph
  {et~al.}(2023{\natexlab{b}})\citenamefont {Jakobsen}, \citenamefont {Mogull},
  \citenamefont {Plefka},\ and\ \citenamefont {Sauer}}]{Jakobsen:2023hig}%
  \BibitemOpen
  \bibfield  {author} {\bibinfo {author} {\bibfnamefont {G.~U.}\ \bibnamefont
  {Jakobsen}}, \bibinfo {author} {\bibfnamefont {G.}~\bibnamefont {Mogull}},
  \bibinfo {author} {\bibfnamefont {J.}~\bibnamefont {Plefka}}, \ and\ \bibinfo
  {author} {\bibfnamefont {B.}~\bibnamefont {Sauer}},\ }\href {\doibase
  10.1103/PhysRevLett.131.241402} {\bibfield  {journal} {\bibinfo  {journal}
  {Phys. Rev. Lett.}\ }\textbf {\bibinfo {volume} {131}},\ \bibinfo {pages}
  {241402} (\bibinfo {year} {2023}{\natexlab{b}})},\ \Eprint
  {http://arxiv.org/abs/2308.11514} {arXiv:2308.11514 [hep-th]} \BibitemShut
  {NoStop}%
\bibitem [{\citenamefont {Driesse}\ \emph {et~al.}(2024)\citenamefont
  {Driesse}, \citenamefont {Jakobsen}, \citenamefont {Mogull}, \citenamefont
  {Plefka}, \citenamefont {Sauer},\ and\ \citenamefont
  {Usovitsch}}]{Driesse:2024xad}%
  \BibitemOpen
  \bibfield  {author} {\bibinfo {author} {\bibfnamefont {M.}~\bibnamefont
  {Driesse}}, \bibinfo {author} {\bibfnamefont {G.~U.}\ \bibnamefont
  {Jakobsen}}, \bibinfo {author} {\bibfnamefont {G.}~\bibnamefont {Mogull}},
  \bibinfo {author} {\bibfnamefont {J.}~\bibnamefont {Plefka}}, \bibinfo
  {author} {\bibfnamefont {B.}~\bibnamefont {Sauer}}, \ and\ \bibinfo {author}
  {\bibfnamefont {J.}~\bibnamefont {Usovitsch}},\ }\href {\doibase
  10.1103/PhysRevLett.132.241402} {\bibfield  {journal} {\bibinfo  {journal}
  {Phys. Rev. Lett.}\ }\textbf {\bibinfo {volume} {132}},\ \bibinfo {pages}
  {241402} (\bibinfo {year} {2024})},\ \Eprint
  {http://arxiv.org/abs/2403.07781} {arXiv:2403.07781 [hep-th]} \BibitemShut
  {NoStop}%
\bibitem [{\citenamefont {Bern}\ \emph
  {et~al.}(2024{\natexlab{a}})\citenamefont {Bern}, \citenamefont {Herrmann},
  \citenamefont {Roiban}, \citenamefont {Ruf}, \citenamefont {Smirnov},
  \citenamefont {Smirnov},\ and\ \citenamefont {Zeng}}]{Bern:2024adl}%
  \BibitemOpen
  \bibfield  {author} {\bibinfo {author} {\bibfnamefont {Z.}~\bibnamefont
  {Bern}}, \bibinfo {author} {\bibfnamefont {E.}~\bibnamefont {Herrmann}},
  \bibinfo {author} {\bibfnamefont {R.}~\bibnamefont {Roiban}}, \bibinfo
  {author} {\bibfnamefont {M.~S.}\ \bibnamefont {Ruf}}, \bibinfo {author}
  {\bibfnamefont {A.~V.}\ \bibnamefont {Smirnov}}, \bibinfo {author}
  {\bibfnamefont {V.~A.}\ \bibnamefont {Smirnov}}, \ and\ \bibinfo {author}
  {\bibfnamefont {M.}~\bibnamefont {Zeng}},\ }\href {\doibase
  10.1007/JHEP10(2024)023} {\bibfield  {journal} {\bibinfo  {journal} {JHEP}\
  }\textbf {\bibinfo {volume} {10}},\ \bibinfo {pages} {023} (\bibinfo {year}
  {2024}{\natexlab{a}})},\ \Eprint {http://arxiv.org/abs/2406.01554}
  {arXiv:2406.01554 [hep-th]} \BibitemShut {NoStop}%
\bibitem [{\citenamefont {Driesse}\ \emph {et~al.}(2025)\citenamefont
  {Driesse}, \citenamefont {Jakobsen}, \citenamefont {Klemm}, \citenamefont
  {Mogull}, \citenamefont {Nega}, \citenamefont {Plefka}, \citenamefont
  {Sauer},\ and\ \citenamefont {Usovitsch}}]{Driesse:2024feo}%
  \BibitemOpen
  \bibfield  {author} {\bibinfo {author} {\bibfnamefont {M.}~\bibnamefont
  {Driesse}}, \bibinfo {author} {\bibfnamefont {G.~U.}\ \bibnamefont
  {Jakobsen}}, \bibinfo {author} {\bibfnamefont {A.}~\bibnamefont {Klemm}},
  \bibinfo {author} {\bibfnamefont {G.}~\bibnamefont {Mogull}}, \bibinfo
  {author} {\bibfnamefont {C.}~\bibnamefont {Nega}}, \bibinfo {author}
  {\bibfnamefont {J.}~\bibnamefont {Plefka}}, \bibinfo {author} {\bibfnamefont
  {B.}~\bibnamefont {Sauer}}, \ and\ \bibinfo {author} {\bibfnamefont
  {J.}~\bibnamefont {Usovitsch}},\ }\href {\doibase 10.1038/s41586-025-08984-2}
  {\bibfield  {journal} {\bibinfo  {journal} {Nature}\ }\textbf {\bibinfo
  {volume} {641}},\ \bibinfo {pages} {603} (\bibinfo {year} {2025})},\ \Eprint
  {http://arxiv.org/abs/2411.11846} {arXiv:2411.11846 [hep-th]} \BibitemShut
  {NoStop}%
\bibitem [{\citenamefont {Bern}\ \emph
  {et~al.}(2026{\natexlab{a}})\citenamefont {Bern}, \citenamefont {Herrmann},
  \citenamefont {Roiban}, \citenamefont {Ruf}, \citenamefont {Smirnov},
  \citenamefont {Smirnov},\ and\ \citenamefont {Zeng}}]{Bern:2025zno}%
  \BibitemOpen
  \bibfield  {author} {\bibinfo {author} {\bibfnamefont {Z.}~\bibnamefont
  {Bern}}, \bibinfo {author} {\bibfnamefont {E.}~\bibnamefont {Herrmann}},
  \bibinfo {author} {\bibfnamefont {R.}~\bibnamefont {Roiban}}, \bibinfo
  {author} {\bibfnamefont {M.~S.}\ \bibnamefont {Ruf}}, \bibinfo {author}
  {\bibfnamefont {A.~V.}\ \bibnamefont {Smirnov}}, \bibinfo {author}
  {\bibfnamefont {V.~A.}\ \bibnamefont {Smirnov}}, \ and\ \bibinfo {author}
  {\bibfnamefont {M.}~\bibnamefont {Zeng}},\ }\href {\doibase
  10.1103/jmby-htz9} {\bibfield  {journal} {\bibinfo  {journal} {Phys. Rev.
  Lett.}\ }\textbf {\bibinfo {volume} {136}},\ \bibinfo {pages} {081401}
  (\bibinfo {year} {2026}{\natexlab{a}})},\ \Eprint
  {http://arxiv.org/abs/2509.17412} {arXiv:2509.17412 [hep-th]} \BibitemShut
  {NoStop}%
\bibitem [{\citenamefont {Bern}\ \emph
  {et~al.}(2026{\natexlab{b}})\citenamefont {Bern}, \citenamefont {Herrmann},
  \citenamefont {Roiban}, \citenamefont {Ruf}, \citenamefont {Smirnov},
  \citenamefont {Smith},\ and\ \citenamefont {Zeng}}]{Bern:2025wyd}%
  \BibitemOpen
  \bibfield  {author} {\bibinfo {author} {\bibfnamefont {Z.}~\bibnamefont
  {Bern}}, \bibinfo {author} {\bibfnamefont {E.}~\bibnamefont {Herrmann}},
  \bibinfo {author} {\bibfnamefont {R.}~\bibnamefont {Roiban}}, \bibinfo
  {author} {\bibfnamefont {M.~S.}\ \bibnamefont {Ruf}}, \bibinfo {author}
  {\bibfnamefont {A.~V.}\ \bibnamefont {Smirnov}}, \bibinfo {author}
  {\bibfnamefont {S.}~\bibnamefont {Smith}}, \ and\ \bibinfo {author}
  {\bibfnamefont {M.}~\bibnamefont {Zeng}},\ }\href {\doibase
  10.1103/zjcp-ssrw} {\bibfield  {journal} {\bibinfo  {journal} {Phys. Rev.
  Lett.}\ }\textbf {\bibinfo {volume} {137}},\ \bibinfo {pages} {021402}
  (\bibinfo {year} {2026}{\natexlab{b}})},\ \Eprint
  {http://arxiv.org/abs/2512.23654} {arXiv:2512.23654 [hep-th]} \BibitemShut
  {NoStop}%
\bibitem [{\citenamefont {Driesse}\ \emph {et~al.}(2026)\citenamefont
  {Driesse}, \citenamefont {Jakobsen}, \citenamefont {Mogull}, \citenamefont
  {Nega}, \citenamefont {Plefka}, \citenamefont {Sauer},\ and\ \citenamefont
  {Usovitsch}}]{Driesse:2026qiz}%
  \BibitemOpen
  \bibfield  {author} {\bibinfo {author} {\bibfnamefont {M.}~\bibnamefont
  {Driesse}}, \bibinfo {author} {\bibfnamefont {G.~U.}\ \bibnamefont
  {Jakobsen}}, \bibinfo {author} {\bibfnamefont {G.}~\bibnamefont {Mogull}},
  \bibinfo {author} {\bibfnamefont {C.}~\bibnamefont {Nega}}, \bibinfo {author}
  {\bibfnamefont {J.}~\bibnamefont {Plefka}}, \bibinfo {author} {\bibfnamefont
  {B.}~\bibnamefont {Sauer}}, \ and\ \bibinfo {author} {\bibfnamefont
  {J.}~\bibnamefont {Usovitsch}},\ }\href {\doibase 10.1103/4dvk-nglx}
  {\bibfield  {journal} {\bibinfo  {journal} {Phys. Rev. Lett.}\ }\textbf
  {\bibinfo {volume} {137}},\ \bibinfo {pages} {081402} (\bibinfo {year}
  {2026})},\ \Eprint {http://arxiv.org/abs/2601.16256} {arXiv:2601.16256
  [hep-th]} \BibitemShut {NoStop}%
\bibitem [{\citenamefont {Foffa}\ \emph {et~al.}(2017)\citenamefont {Foffa},
  \citenamefont {Mastrolia}, \citenamefont {Sturani},\ and\ \citenamefont
  {Sturm}}]{Foffa:2016rgu}%
  \BibitemOpen
  \bibfield  {author} {\bibinfo {author} {\bibfnamefont {S.}~\bibnamefont
  {Foffa}}, \bibinfo {author} {\bibfnamefont {P.}~\bibnamefont {Mastrolia}},
  \bibinfo {author} {\bibfnamefont {R.}~\bibnamefont {Sturani}}, \ and\
  \bibinfo {author} {\bibfnamefont {C.}~\bibnamefont {Sturm}},\ }\href
  {\doibase 10.1103/PhysRevD.95.104009} {\bibfield  {journal} {\bibinfo
  {journal} {Phys. Rev. D}\ }\textbf {\bibinfo {volume} {95}},\ \bibinfo
  {pages} {104009} (\bibinfo {year} {2017})},\ \Eprint
  {http://arxiv.org/abs/1612.00482} {arXiv:1612.00482 [gr-qc]} \BibitemShut
  {NoStop}%
\bibitem [{\citenamefont {Levi}(2020)}]{Levi:2018nxp}%
  \BibitemOpen
  \bibfield  {author} {\bibinfo {author} {\bibfnamefont {M.}~\bibnamefont
  {Levi}},\ }\href {\doibase 10.1088/1361-6633/ab12bc} {\bibfield  {journal}
  {\bibinfo  {journal} {Rept. Prog. Phys.}\ }\textbf {\bibinfo {volume} {83}},\
  \bibinfo {pages} {075901} (\bibinfo {year} {2020})},\ \Eprint
  {http://arxiv.org/abs/1807.01699} {arXiv:1807.01699 [hep-th]} \BibitemShut
  {NoStop}%
\bibitem [{\citenamefont {Foffa}\ and\ \citenamefont
  {Sturani}(2019)}]{Foffa:2019rdf}%
  \BibitemOpen
  \bibfield  {author} {\bibinfo {author} {\bibfnamefont {S.}~\bibnamefont
  {Foffa}}\ and\ \bibinfo {author} {\bibfnamefont {R.}~\bibnamefont
  {Sturani}},\ }\href {\doibase 10.1103/PhysRevD.100.024047} {\bibfield
  {journal} {\bibinfo  {journal} {Phys. Rev. D}\ }\textbf {\bibinfo {volume}
  {100}},\ \bibinfo {pages} {024047} (\bibinfo {year} {2019})},\ \Eprint
  {http://arxiv.org/abs/1903.05113} {arXiv:1903.05113 [gr-qc]} \BibitemShut
  {NoStop}%
\bibitem [{\citenamefont {Bini}\ \emph {et~al.}(2019)\citenamefont {Bini},
  \citenamefont {Damour},\ and\ \citenamefont {Geralico}}]{Bini:2019nra}%
  \BibitemOpen
  \bibfield  {author} {\bibinfo {author} {\bibfnamefont {D.}~\bibnamefont
  {Bini}}, \bibinfo {author} {\bibfnamefont {T.}~\bibnamefont {Damour}}, \ and\
  \bibinfo {author} {\bibfnamefont {A.}~\bibnamefont {Geralico}},\ }\href
  {\doibase 10.1103/PhysRevLett.123.231104} {\bibfield  {journal} {\bibinfo
  {journal} {Phys. Rev. Lett.}\ }\textbf {\bibinfo {volume} {123}},\ \bibinfo
  {pages} {231104} (\bibinfo {year} {2019})},\ \Eprint
  {http://arxiv.org/abs/1909.02375} {arXiv:1909.02375 [gr-qc]} \BibitemShut
  {NoStop}%
\bibitem [{\citenamefont {Bini}\ \emph {et~al.}(2020)\citenamefont {Bini},
  \citenamefont {Damour},\ and\ \citenamefont {Geralico}}]{Bini:2020nsb}%
  \BibitemOpen
  \bibfield  {author} {\bibinfo {author} {\bibfnamefont {D.}~\bibnamefont
  {Bini}}, \bibinfo {author} {\bibfnamefont {T.}~\bibnamefont {Damour}}, \ and\
  \bibinfo {author} {\bibfnamefont {A.}~\bibnamefont {Geralico}},\ }\href
  {\doibase 10.1103/PhysRevD.102.024061} {\bibfield  {journal} {\bibinfo
  {journal} {Phys. Rev. D}\ }\textbf {\bibinfo {volume} {102}},\ \bibinfo
  {pages} {024061} (\bibinfo {year} {2020})},\ \Eprint
  {http://arxiv.org/abs/2004.05407} {arXiv:2004.05407 [gr-qc]} \BibitemShut
  {NoStop}%
\bibitem [{\citenamefont {Bl{\"u}mlein}\ \emph {et~al.}(2021)\citenamefont
  {Bl{\"u}mlein}, \citenamefont {Maier}, \citenamefont {Marquard},\ and\
  \citenamefont {Sch{\"a}fer}}]{Blumlein:2020pyo}%
  \BibitemOpen
  \bibfield  {author} {\bibinfo {author} {\bibfnamefont {J.}~\bibnamefont
  {Bl{\"u}mlein}}, \bibinfo {author} {\bibfnamefont {A.}~\bibnamefont {Maier}},
  \bibinfo {author} {\bibfnamefont {P.}~\bibnamefont {Marquard}}, \ and\
  \bibinfo {author} {\bibfnamefont {G.}~\bibnamefont {Sch{\"a}fer}},\ }\href
  {\doibase 10.1016/j.nuclphysb.2021.115352} {\bibfield  {journal} {\bibinfo
  {journal} {Nucl. Phys. B}\ }\textbf {\bibinfo {volume} {965}},\ \bibinfo
  {pages} {115352} (\bibinfo {year} {2021})},\ \Eprint
  {http://arxiv.org/abs/2010.13672} {arXiv:2010.13672 [gr-qc]} \BibitemShut
  {NoStop}%
\bibitem [{\citenamefont {Bl{\"u}mlein}\ \emph {et~al.}(2022)\citenamefont
  {Bl{\"u}mlein}, \citenamefont {Maier}, \citenamefont {Marquard},\ and\
  \citenamefont {Sch{\"a}fer}}]{Blumlein:2021txe}%
  \BibitemOpen
  \bibfield  {author} {\bibinfo {author} {\bibfnamefont {J.}~\bibnamefont
  {Bl{\"u}mlein}}, \bibinfo {author} {\bibfnamefont {A.}~\bibnamefont {Maier}},
  \bibinfo {author} {\bibfnamefont {P.}~\bibnamefont {Marquard}}, \ and\
  \bibinfo {author} {\bibfnamefont {G.}~\bibnamefont {Sch{\"a}fer}},\ }\href
  {\doibase 10.1016/j.nuclphysb.2022.115900} {\bibfield  {journal} {\bibinfo
  {journal} {Nucl. Phys. B}\ }\textbf {\bibinfo {volume} {983}},\ \bibinfo
  {pages} {115900} (\bibinfo {year} {2022})},\ \bibinfo {note} {[Erratum:
  Nucl.Phys.B 985, 115991 (2022)]},\ \Eprint {http://arxiv.org/abs/2110.13822}
  {arXiv:2110.13822 [gr-qc]} \BibitemShut {NoStop}%
\bibitem [{\citenamefont {Blanchet}\ \emph {et~al.}(2023)\citenamefont
  {Blanchet}, \citenamefont {Faye}, \citenamefont {Henry}, \citenamefont
  {Larrouturou},\ and\ \citenamefont {Trestini}}]{Blanchet:2023bwj}%
  \BibitemOpen
  \bibfield  {author} {\bibinfo {author} {\bibfnamefont {L.}~\bibnamefont
  {Blanchet}}, \bibinfo {author} {\bibfnamefont {G.}~\bibnamefont {Faye}},
  \bibinfo {author} {\bibfnamefont {Q.}~\bibnamefont {Henry}}, \bibinfo
  {author} {\bibfnamefont {F.}~\bibnamefont {Larrouturou}}, \ and\ \bibinfo
  {author} {\bibfnamefont {D.}~\bibnamefont {Trestini}},\ }\href {\doibase
  10.1103/PhysRevLett.131.121402} {\bibfield  {journal} {\bibinfo  {journal}
  {Phys. Rev. Lett.}\ }\textbf {\bibinfo {volume} {131}},\ \bibinfo {pages}
  {121402} (\bibinfo {year} {2023})},\ \Eprint
  {http://arxiv.org/abs/2304.11185} {arXiv:2304.11185 [gr-qc]} \BibitemShut
  {NoStop}%
\bibitem [{\citenamefont {Brunello}\ \emph
  {et~al.}(2026{\natexlab{a}})\citenamefont {Brunello}, \citenamefont {Mandal},
  \citenamefont {Mastrolia}, \citenamefont {Patil}, \citenamefont {Pegorin},
  \citenamefont {Ronca}, \citenamefont {Smith}, \citenamefont {Steinhoff},\
  and\ \citenamefont {Torres~Bobadilla}}]{Brunello:2025gpf}%
  \BibitemOpen
  \bibfield  {author} {\bibinfo {author} {\bibfnamefont {G.}~\bibnamefont
  {Brunello}}, \bibinfo {author} {\bibfnamefont {M.~K.}\ \bibnamefont
  {Mandal}}, \bibinfo {author} {\bibfnamefont {P.}~\bibnamefont {Mastrolia}},
  \bibinfo {author} {\bibfnamefont {R.}~\bibnamefont {Patil}}, \bibinfo
  {author} {\bibfnamefont {M.}~\bibnamefont {Pegorin}}, \bibinfo {author}
  {\bibfnamefont {J.}~\bibnamefont {Ronca}}, \bibinfo {author} {\bibfnamefont
  {S.}~\bibnamefont {Smith}}, \bibinfo {author} {\bibfnamefont
  {J.}~\bibnamefont {Steinhoff}}, \ and\ \bibinfo {author} {\bibfnamefont
  {W.~J.}\ \bibnamefont {Torres~Bobadilla}},\ }\href {\doibase
  10.1103/c2r3-cqtf} {\bibfield  {journal} {\bibinfo  {journal} {Phys. Rev.
  Lett.}\ }\textbf {\bibinfo {volume} {137}},\ \bibinfo {pages} {111401}
  (\bibinfo {year} {2026}{\natexlab{a}})},\ \Eprint
  {http://arxiv.org/abs/2512.19498} {arXiv:2512.19498 [hep-th]} \BibitemShut
  {NoStop}%
\bibitem [{\citenamefont {Porto}\ and\ \citenamefont
  {Riva}(2026)}]{Porto:2026fsd}%
  \BibitemOpen
  \bibfield  {author} {\bibinfo {author} {\bibfnamefont {R.~A.}\ \bibnamefont
  {Porto}}\ and\ \bibinfo {author} {\bibfnamefont {M.~M.}\ \bibnamefont
  {Riva}},\ }\href {\doibase 10.1007/JHEP09(2026)075} {\bibfield  {journal}
  {\bibinfo  {journal} {JHEP}\ }\textbf {\bibinfo {volume} {09}},\ \bibinfo
  {pages} {075} (\bibinfo {year} {2026})},\ \Eprint
  {http://arxiv.org/abs/2604.09545} {arXiv:2604.09545 [gr-qc]} \BibitemShut
  {NoStop}%
\bibitem [{\citenamefont {Brunello}\ \emph
  {et~al.}(2026{\natexlab{b}})\citenamefont {Brunello}, \citenamefont {Mandal},
  \citenamefont {Mastrolia}, \citenamefont {Patil}, \citenamefont {Pegorin},
  \citenamefont {Smith},\ and\ \citenamefont {Steinhoff}}]{Brunello:2026anu}%
  \BibitemOpen
  \bibfield  {author} {\bibinfo {author} {\bibfnamefont {G.}~\bibnamefont
  {Brunello}}, \bibinfo {author} {\bibfnamefont {M.~K.}\ \bibnamefont
  {Mandal}}, \bibinfo {author} {\bibfnamefont {P.}~\bibnamefont {Mastrolia}},
  \bibinfo {author} {\bibfnamefont {R.}~\bibnamefont {Patil}}, \bibinfo
  {author} {\bibfnamefont {M.}~\bibnamefont {Pegorin}}, \bibinfo {author}
  {\bibfnamefont {S.}~\bibnamefont {Smith}}, \ and\ \bibinfo {author}
  {\bibfnamefont {J.}~\bibnamefont {Steinhoff}},\ }\href {\doibase
  10.1103/kcxq-7zsk} {\bibfield  {journal} {\bibinfo  {journal} {Phys. Rev.
  Lett.}\ }\textbf {\bibinfo {volume} {137}},\ \bibinfo {pages} {201401}
  (\bibinfo {year} {2026}{\natexlab{b}})},\ \Eprint
  {http://arxiv.org/abs/2604.14134} {arXiv:2604.14134 [hep-th]} \BibitemShut
  {NoStop}%
\bibitem [{\citenamefont {Brunello}(2026)}]{Brunello:2026mkv}%
  \BibitemOpen
  \bibfield  {author} {\bibinfo {author} {\bibfnamefont {G.}~\bibnamefont
  {Brunello}},\ }\href@noop {} {\  (\bibinfo {year} {2026})},\ \Eprint
  {http://arxiv.org/abs/2610.42057} {arXiv:2610.42057 [hep-th]} \BibitemShut
  {NoStop}%
\bibitem [{\citenamefont {Chetyrkin}\ and\ \citenamefont
  {Tkachov}(1981)}]{Chetyrkin:1981qh}%
  \BibitemOpen
  \bibfield  {author} {\bibinfo {author} {\bibfnamefont {K.~G.}\ \bibnamefont
  {Chetyrkin}}\ and\ \bibinfo {author} {\bibfnamefont {F.~V.}\ \bibnamefont
  {Tkachov}},\ }\href {\doibase 10.1016/0550-3213(81)90199-1} {\bibfield
  {journal} {\bibinfo  {journal} {Nucl. Phys. B}\ }\textbf {\bibinfo {volume}
  {192}},\ \bibinfo {pages} {159} (\bibinfo {year} {1981})}\BibitemShut
  {NoStop}%
\bibitem [{\citenamefont {Tkachov}(1981)}]{Tkachov:1981wb}%
  \BibitemOpen
  \bibfield  {author} {\bibinfo {author} {\bibfnamefont {F.~V.}\ \bibnamefont
  {Tkachov}},\ }\href {\doibase 10.1016/0370-2693(81)90288-4} {\bibfield
  {journal} {\bibinfo  {journal} {Phys. Lett. B}\ }\textbf {\bibinfo {volume}
  {100}},\ \bibinfo {pages} {65} (\bibinfo {year} {1981})}\BibitemShut
  {NoStop}%
\bibitem [{\citenamefont {Kotikov}(1991)}]{Kotikov:1990kg}%
  \BibitemOpen
  \bibfield  {author} {\bibinfo {author} {\bibfnamefont {A.~V.}\ \bibnamefont
  {Kotikov}},\ }\href {\doibase 10.1016/0370-2693(91)90413-K} {\bibfield
  {journal} {\bibinfo  {journal} {Phys. Lett. B}\ }\textbf {\bibinfo {volume}
  {254}},\ \bibinfo {pages} {158} (\bibinfo {year} {1991})}\BibitemShut
  {NoStop}%
\bibitem [{\citenamefont {Bern}\ \emph
  {et~al.}(1994{\natexlab{a}})\citenamefont {Bern}, \citenamefont {Dixon},\
  and\ \citenamefont {Kosower}}]{Bern:1993kr}%
  \BibitemOpen
  \bibfield  {author} {\bibinfo {author} {\bibfnamefont {Z.}~\bibnamefont
  {Bern}}, \bibinfo {author} {\bibfnamefont {L.~J.}\ \bibnamefont {Dixon}}, \
  and\ \bibinfo {author} {\bibfnamefont {D.~A.}\ \bibnamefont {Kosower}},\
  }\href {\doibase 10.1016/0550-3213(94)90398-0} {\bibfield  {journal}
  {\bibinfo  {journal} {Nucl. Phys. B}\ }\textbf {\bibinfo {volume} {412}},\
  \bibinfo {pages} {751} (\bibinfo {year} {1994}{\natexlab{a}})},\ \Eprint
  {http://arxiv.org/abs/hep-ph/9306240} {arXiv:hep-ph/9306240} \BibitemShut
  {NoStop}%
\bibitem [{\citenamefont {Remiddi}(1997)}]{Remiddi:1997ny}%
  \BibitemOpen
  \bibfield  {author} {\bibinfo {author} {\bibfnamefont {E.}~\bibnamefont
  {Remiddi}},\ }\href {\doibase 10.1007/BF03185566} {\bibfield  {journal}
  {\bibinfo  {journal} {Nuovo Cim. A}\ }\textbf {\bibinfo {volume} {110}},\
  \bibinfo {pages} {1435} (\bibinfo {year} {1997})},\ \Eprint
  {http://arxiv.org/abs/hep-th/9711188} {arXiv:hep-th/9711188} \BibitemShut
  {NoStop}%
\bibitem [{\citenamefont {Gehrmann}\ and\ \citenamefont
  {Remiddi}(2000)}]{Gehrmann:1999as}%
  \BibitemOpen
  \bibfield  {author} {\bibinfo {author} {\bibfnamefont {T.}~\bibnamefont
  {Gehrmann}}\ and\ \bibinfo {author} {\bibfnamefont {E.}~\bibnamefont
  {Remiddi}},\ }\href {\doibase 10.1016/S0550-3213(00)00223-6} {\bibfield
  {journal} {\bibinfo  {journal} {Nucl. Phys. B}\ }\textbf {\bibinfo {volume}
  {580}},\ \bibinfo {pages} {485} (\bibinfo {year} {2000})},\ \Eprint
  {http://arxiv.org/abs/hep-ph/9912329} {arXiv:hep-ph/9912329} \BibitemShut
  {NoStop}%
\bibitem [{\citenamefont {Henn}(2013)}]{Henn:2013pwa}%
  \BibitemOpen
  \bibfield  {author} {\bibinfo {author} {\bibfnamefont {J.~M.}\ \bibnamefont
  {Henn}},\ }\href {\doibase 10.1103/PhysRevLett.110.251601} {\bibfield
  {journal} {\bibinfo  {journal} {Phys. Rev. Lett.}\ }\textbf {\bibinfo
  {volume} {110}},\ \bibinfo {pages} {251601} (\bibinfo {year} {2013})},\
  \Eprint {http://arxiv.org/abs/1304.1806} {arXiv:1304.1806 [hep-th]}
  \BibitemShut {NoStop}%
\bibitem [{\citenamefont {Bern}\ \emph
  {et~al.}(1994{\natexlab{b}})\citenamefont {Bern}, \citenamefont {Dixon},
  \citenamefont {Dunbar},\ and\ \citenamefont {Kosower}}]{Bern:1994zx}%
  \BibitemOpen
  \bibfield  {author} {\bibinfo {author} {\bibfnamefont {Z.}~\bibnamefont
  {Bern}}, \bibinfo {author} {\bibfnamefont {L.~J.}\ \bibnamefont {Dixon}},
  \bibinfo {author} {\bibfnamefont {D.~C.}\ \bibnamefont {Dunbar}}, \ and\
  \bibinfo {author} {\bibfnamefont {D.~A.}\ \bibnamefont {Kosower}},\ }\href
  {\doibase 10.1016/0550-3213(94)90179-1} {\bibfield  {journal} {\bibinfo
  {journal} {Nucl. Phys. B}\ }\textbf {\bibinfo {volume} {425}},\ \bibinfo
  {pages} {217} (\bibinfo {year} {1994}{\natexlab{b}})},\ \Eprint
  {http://arxiv.org/abs/hep-ph/9403226} {arXiv:hep-ph/9403226} \BibitemShut
  {NoStop}%
\bibitem [{\citenamefont {Bern}\ \emph {et~al.}(1995)\citenamefont {Bern},
  \citenamefont {Dixon}, \citenamefont {Dunbar},\ and\ \citenamefont
  {Kosower}}]{Bern:1994cg}%
  \BibitemOpen
  \bibfield  {author} {\bibinfo {author} {\bibfnamefont {Z.}~\bibnamefont
  {Bern}}, \bibinfo {author} {\bibfnamefont {L.~J.}\ \bibnamefont {Dixon}},
  \bibinfo {author} {\bibfnamefont {D.~C.}\ \bibnamefont {Dunbar}}, \ and\
  \bibinfo {author} {\bibfnamefont {D.~A.}\ \bibnamefont {Kosower}},\ }\href
  {\doibase 10.1016/0550-3213(94)00488-Z} {\bibfield  {journal} {\bibinfo
  {journal} {Nucl. Phys. B}\ }\textbf {\bibinfo {volume} {435}},\ \bibinfo
  {pages} {59} (\bibinfo {year} {1995})},\ \Eprint
  {http://arxiv.org/abs/hep-ph/9409265} {arXiv:hep-ph/9409265} \BibitemShut
  {NoStop}%
\bibitem [{\citenamefont {Bern}\ \emph {et~al.}(1998)\citenamefont {Bern},
  \citenamefont {Dixon},\ and\ \citenamefont {Kosower}}]{Bern:1997sc}%
  \BibitemOpen
  \bibfield  {author} {\bibinfo {author} {\bibfnamefont {Z.}~\bibnamefont
  {Bern}}, \bibinfo {author} {\bibfnamefont {L.~J.}\ \bibnamefont {Dixon}}, \
  and\ \bibinfo {author} {\bibfnamefont {D.~A.}\ \bibnamefont {Kosower}},\
  }\href {\doibase 10.1016/S0550-3213(97)00703-7} {\bibfield  {journal}
  {\bibinfo  {journal} {Nucl. Phys. B}\ }\textbf {\bibinfo {volume} {513}},\
  \bibinfo {pages} {3} (\bibinfo {year} {1998})},\ \Eprint
  {http://arxiv.org/abs/hep-ph/9708239} {arXiv:hep-ph/9708239} \BibitemShut
  {NoStop}%
\bibitem [{\citenamefont {Bern}\ \emph {et~al.}(2004)\citenamefont {Bern},
  \citenamefont {Dixon},\ and\ \citenamefont {Kosower}}]{Bern:2004cz}%
  \BibitemOpen
  \bibfield  {author} {\bibinfo {author} {\bibfnamefont {Z.}~\bibnamefont
  {Bern}}, \bibinfo {author} {\bibfnamefont {L.~J.}\ \bibnamefont {Dixon}}, \
  and\ \bibinfo {author} {\bibfnamefont {D.~A.}\ \bibnamefont {Kosower}},\
  }\href {\doibase 10.1088/1126-6708/2004/08/012} {\bibfield  {journal}
  {\bibinfo  {journal} {JHEP}\ }\textbf {\bibinfo {volume} {08}},\ \bibinfo
  {pages} {012} (\bibinfo {year} {2004})},\ \Eprint
  {http://arxiv.org/abs/hep-ph/0404293} {arXiv:hep-ph/0404293} \BibitemShut
  {NoStop}%
\bibitem [{\citenamefont {Britto}\ \emph {et~al.}(2005)\citenamefont {Britto},
  \citenamefont {Cachazo},\ and\ \citenamefont {Feng}}]{Britto:2004nc}%
  \BibitemOpen
  \bibfield  {author} {\bibinfo {author} {\bibfnamefont {R.}~\bibnamefont
  {Britto}}, \bibinfo {author} {\bibfnamefont {F.}~\bibnamefont {Cachazo}}, \
  and\ \bibinfo {author} {\bibfnamefont {B.}~\bibnamefont {Feng}},\ }\href
  {\doibase 10.1016/j.nuclphysb.2005.07.014} {\bibfield  {journal} {\bibinfo
  {journal} {Nucl. Phys. B}\ }\textbf {\bibinfo {volume} {725}},\ \bibinfo
  {pages} {275} (\bibinfo {year} {2005})},\ \Eprint
  {http://arxiv.org/abs/hep-th/0412103} {arXiv:hep-th/0412103} \BibitemShut
  {NoStop}%
\bibitem [{\citenamefont {Bern}\ \emph {et~al.}(2007)\citenamefont {Bern},
  \citenamefont {Carrasco}, \citenamefont {Johansson},\ and\ \citenamefont
  {Kosower}}]{Bern:2007ct}%
  \BibitemOpen
  \bibfield  {author} {\bibinfo {author} {\bibfnamefont {Z.}~\bibnamefont
  {Bern}}, \bibinfo {author} {\bibfnamefont {J.~J.~M.}\ \bibnamefont
  {Carrasco}}, \bibinfo {author} {\bibfnamefont {H.}~\bibnamefont {Johansson}},
  \ and\ \bibinfo {author} {\bibfnamefont {D.~A.}\ \bibnamefont {Kosower}},\
  }\href {\doibase 10.1103/PhysRevD.76.125020} {\bibfield  {journal} {\bibinfo
  {journal} {Phys. Rev. D}\ }\textbf {\bibinfo {volume} {76}},\ \bibinfo
  {pages} {125020} (\bibinfo {year} {2007})},\ \Eprint
  {http://arxiv.org/abs/0705.1864} {arXiv:0705.1864 [hep-th]} \BibitemShut
  {NoStop}%
\bibitem [{\citenamefont {Kawai}\ \emph {et~al.}(1986)\citenamefont {Kawai},
  \citenamefont {Lewellen},\ and\ \citenamefont {Tye}}]{Kawai:1985xq}%
  \BibitemOpen
  \bibfield  {author} {\bibinfo {author} {\bibfnamefont {H.}~\bibnamefont
  {Kawai}}, \bibinfo {author} {\bibfnamefont {D.~C.}\ \bibnamefont {Lewellen}},
  \ and\ \bibinfo {author} {\bibfnamefont {S.~H.~H.}\ \bibnamefont {Tye}},\
  }\href {\doibase 10.1016/0550-3213(86)90362-7} {\bibfield  {journal}
  {\bibinfo  {journal} {Nucl. Phys. B}\ }\textbf {\bibinfo {volume} {269}},\
  \bibinfo {pages} {1} (\bibinfo {year} {1986})}\BibitemShut {NoStop}%
\bibitem [{\citenamefont {Bern}\ \emph {et~al.}(2008)\citenamefont {Bern},
  \citenamefont {Carrasco},\ and\ \citenamefont {Johansson}}]{Bern:2008qj}%
  \BibitemOpen
  \bibfield  {author} {\bibinfo {author} {\bibfnamefont {Z.}~\bibnamefont
  {Bern}}, \bibinfo {author} {\bibfnamefont {J.~J.~M.}\ \bibnamefont
  {Carrasco}}, \ and\ \bibinfo {author} {\bibfnamefont {H.}~\bibnamefont
  {Johansson}},\ }\href {\doibase 10.1103/PhysRevD.78.085011} {\bibfield
  {journal} {\bibinfo  {journal} {Phys. Rev. D}\ }\textbf {\bibinfo {volume}
  {78}},\ \bibinfo {pages} {085011} (\bibinfo {year} {2008})},\ \Eprint
  {http://arxiv.org/abs/0805.3993} {arXiv:0805.3993 [hep-ph]} \BibitemShut
  {NoStop}%
\bibitem [{\citenamefont {Bern}\ \emph {et~al.}(2010)\citenamefont {Bern},
  \citenamefont {Carrasco},\ and\ \citenamefont {Johansson}}]{Bern:2010ue}%
  \BibitemOpen
  \bibfield  {author} {\bibinfo {author} {\bibfnamefont {Z.}~\bibnamefont
  {Bern}}, \bibinfo {author} {\bibfnamefont {J.~J.~M.}\ \bibnamefont
  {Carrasco}}, \ and\ \bibinfo {author} {\bibfnamefont {H.}~\bibnamefont
  {Johansson}},\ }\href {\doibase 10.1103/PhysRevLett.105.061602} {\bibfield
  {journal} {\bibinfo  {journal} {Phys. Rev. Lett.}\ }\textbf {\bibinfo
  {volume} {105}},\ \bibinfo {pages} {061602} (\bibinfo {year} {2010})},\
  \Eprint {http://arxiv.org/abs/1004.0476} {arXiv:1004.0476 [hep-th]}
  \BibitemShut {NoStop}%
\bibitem [{\citenamefont {Bern}\ \emph
  {et~al.}(2024{\natexlab{b}})\citenamefont {Bern}, \citenamefont {Carrasco},
  \citenamefont {Chiodaroli}, \citenamefont {Johansson},\ and\ \citenamefont
  {Roiban}}]{Bern:2019prr}%
  \BibitemOpen
  \bibfield  {author} {\bibinfo {author} {\bibfnamefont {Z.}~\bibnamefont
  {Bern}}, \bibinfo {author} {\bibfnamefont {J.~J.}\ \bibnamefont {Carrasco}},
  \bibinfo {author} {\bibfnamefont {M.}~\bibnamefont {Chiodaroli}}, \bibinfo
  {author} {\bibfnamefont {H.}~\bibnamefont {Johansson}}, \ and\ \bibinfo
  {author} {\bibfnamefont {R.}~\bibnamefont {Roiban}},\ }\href {\doibase
  10.1088/1751-8121/ad5fd0} {\bibfield  {journal} {\bibinfo  {journal} {J.
  Phys. A}\ }\textbf {\bibinfo {volume} {57}},\ \bibinfo {pages} {333002}
  (\bibinfo {year} {2024}{\natexlab{b}})},\ \Eprint
  {http://arxiv.org/abs/1909.01358} {arXiv:1909.01358 [hep-th]} \BibitemShut
  {NoStop}%
\bibitem [{\citenamefont {Pound}(2012)}]{Pound:2012nt}%
  \BibitemOpen
  \bibfield  {author} {\bibinfo {author} {\bibfnamefont {A.}~\bibnamefont
  {Pound}},\ }\href {\doibase 10.1103/PhysRevLett.109.051101} {\bibfield
  {journal} {\bibinfo  {journal} {Phys. Rev. Lett.}\ }\textbf {\bibinfo
  {volume} {109}},\ \bibinfo {pages} {051101} (\bibinfo {year} {2012})},\
  \Eprint {http://arxiv.org/abs/1201.5089} {arXiv:1201.5089 [gr-qc]}
  \BibitemShut {NoStop}%
\bibitem [{\citenamefont {Gralla}(2012)}]{Gralla:2012db}%
  \BibitemOpen
  \bibfield  {author} {\bibinfo {author} {\bibfnamefont {S.~E.}\ \bibnamefont
  {Gralla}},\ }\href {\doibase 10.1103/PhysRevD.85.124011} {\bibfield
  {journal} {\bibinfo  {journal} {Phys. Rev. D}\ }\textbf {\bibinfo {volume}
  {85}},\ \bibinfo {pages} {124011} (\bibinfo {year} {2012})},\ \Eprint
  {http://arxiv.org/abs/1203.3189} {arXiv:1203.3189 [gr-qc]} \BibitemShut
  {NoStop}%
\bibitem [{\citenamefont {Pound}(2014)}]{Pound:2014koa}%
  \BibitemOpen
  \bibfield  {author} {\bibinfo {author} {\bibfnamefont {A.}~\bibnamefont
  {Pound}},\ }\href {\doibase 10.1103/PhysRevD.90.084039} {\bibfield  {journal}
  {\bibinfo  {journal} {Phys. Rev. D}\ }\textbf {\bibinfo {volume} {90}},\
  \bibinfo {pages} {084039} (\bibinfo {year} {2014})},\ \Eprint
  {http://arxiv.org/abs/1404.1543} {arXiv:1404.1543 [gr-qc]} \BibitemShut
  {NoStop}%
\bibitem [{\citenamefont {Pound}\ \emph {et~al.}(2020)\citenamefont {Pound},
  \citenamefont {Wardell}, \citenamefont {Warburton},\ and\ \citenamefont
  {Miller}}]{Pound:2019lzj}%
  \BibitemOpen
  \bibfield  {author} {\bibinfo {author} {\bibfnamefont {A.}~\bibnamefont
  {Pound}}, \bibinfo {author} {\bibfnamefont {B.}~\bibnamefont {Wardell}},
  \bibinfo {author} {\bibfnamefont {N.}~\bibnamefont {Warburton}}, \ and\
  \bibinfo {author} {\bibfnamefont {J.}~\bibnamefont {Miller}},\ }\href
  {\doibase 10.1103/PhysRevLett.124.021101} {\bibfield  {journal} {\bibinfo
  {journal} {Phys. Rev. Lett.}\ }\textbf {\bibinfo {volume} {124}},\ \bibinfo
  {pages} {021101} (\bibinfo {year} {2020})},\ \Eprint
  {http://arxiv.org/abs/1908.07419} {arXiv:1908.07419 [gr-qc]} \BibitemShut
  {NoStop}%
\bibitem [{\citenamefont {Blanco}\ \emph {et~al.}(2026)\citenamefont {Blanco},
  \citenamefont {Flanagan},\ and\ \citenamefont {Harte}}]{Blanco:2026wwi}%
  \BibitemOpen
  \bibfield  {author} {\bibinfo {author} {\bibfnamefont {F.~M.}\ \bibnamefont
  {Blanco}}, \bibinfo {author} {\bibfnamefont {E.~E.}\ \bibnamefont
  {Flanagan}}, \ and\ \bibinfo {author} {\bibfnamefont {A.~I.}\ \bibnamefont
  {Harte}},\ }\href@noop {} {\  (\bibinfo {year} {2026})},\ \Eprint
  {http://arxiv.org/abs/2605.14958} {arXiv:2605.14958 [gr-qc]} \BibitemShut
  {NoStop}%
\bibitem [{\citenamefont {Laporta}(2000)}]{Laporta:2000dsw}%
  \BibitemOpen
  \bibfield  {author} {\bibinfo {author} {\bibfnamefont {S.}~\bibnamefont
  {Laporta}},\ }\href {\doibase 10.1142/S0217751X00002159} {\bibfield
  {journal} {\bibinfo  {journal} {Int. J. Mod. Phys. A}\ }\textbf {\bibinfo
  {volume} {15}},\ \bibinfo {pages} {5087} (\bibinfo {year} {2000})},\ \Eprint
  {http://arxiv.org/abs/hep-ph/0102033} {arXiv:hep-ph/0102033} \BibitemShut
  {NoStop}%
\bibitem [{\citenamefont {Smith}()}]{PRISM}%
  \BibitemOpen
  \bibfield  {author} {\bibinfo {author} {\bibfnamefont {S.}~\bibnamefont
  {Smith}},\ }\href@noop {} {\bibinfo  {journal} {in progress}\ }\BibitemShut
  {NoStop}%
\bibitem [{\citenamefont {K{\"a}lin}\ and\ \citenamefont
  {Lim}(2026)}]{Kalin:2026txf}%
  \BibitemOpen
\bibfield  {journal} {  }\bibfield  {author} {\bibinfo {author} {\bibfnamefont
  {G.}~\bibnamefont {K{\"a}lin}}\ and\ \bibinfo {author} {\bibfnamefont
  {J.}~\bibnamefont {Lim}},\ }\href@noop {} {\  (\bibinfo {year} {2026})},\
  \Eprint {http://arxiv.org/abs/2610.35007} {arXiv:2610.35007 [hep-th]}
  \BibitemShut {NoStop}%
\bibitem [{\citenamefont {Chen}(1977)}]{Chen:1977oja}%
  \BibitemOpen
  \bibfield  {author} {\bibinfo {author} {\bibfnamefont {K.-T.}\ \bibnamefont
  {Chen}},\ }\href {\doibase 10.1090/S0002-9904-1977-14320-6} {\bibfield
  {journal} {\bibinfo  {journal} {Bull. Am. Math. Soc.}\ }\textbf {\bibinfo
  {volume} {83}},\ \bibinfo {pages} {831} (\bibinfo {year} {1977})}\BibitemShut
  {NoStop}%
\bibitem [{\citenamefont {Bini}\ \emph {et~al.}(2021)\citenamefont {Bini},
  \citenamefont {Damour},\ and\ \citenamefont {Geralico}}]{Bini:2021gat}%
  \BibitemOpen
  \bibfield  {author} {\bibinfo {author} {\bibfnamefont {D.}~\bibnamefont
  {Bini}}, \bibinfo {author} {\bibfnamefont {T.}~\bibnamefont {Damour}}, \ and\
  \bibinfo {author} {\bibfnamefont {A.}~\bibnamefont {Geralico}},\ }\href
  {\doibase 10.1103/PhysRevD.104.084031} {\bibfield  {journal} {\bibinfo
  {journal} {Phys. Rev. D}\ }\textbf {\bibinfo {volume} {104}},\ \bibinfo
  {pages} {084031} (\bibinfo {year} {2021})},\ \Eprint
  {http://arxiv.org/abs/2107.08896} {arXiv:2107.08896 [gr-qc]} \BibitemShut
  {NoStop}%
\bibitem [{\citenamefont {Damour}(2020)}]{Damour:2019lcq}%
  \BibitemOpen
  \bibfield  {author} {\bibinfo {author} {\bibfnamefont {T.}~\bibnamefont
  {Damour}},\ }\href {\doibase 10.1103/PhysRevD.102.024060} {\bibfield
  {journal} {\bibinfo  {journal} {Phys. Rev. D}\ }\textbf {\bibinfo {volume}
  {102}},\ \bibinfo {pages} {024060} (\bibinfo {year} {2020})},\ \Eprint
  {http://arxiv.org/abs/1912.02139} {arXiv:1912.02139 [gr-qc]} \BibitemShut
  {NoStop}%
\bibitem [{\citenamefont {Larsen}\ and\ \citenamefont
  {Zhang}(2016)}]{Larsen:2015ped}%
  \BibitemOpen
  \bibfield  {author} {\bibinfo {author} {\bibfnamefont {K.~J.}\ \bibnamefont
  {Larsen}}\ and\ \bibinfo {author} {\bibfnamefont {Y.}~\bibnamefont {Zhang}},\
  }\href {\doibase 10.1103/PhysRevD.93.041701} {\bibfield  {journal} {\bibinfo
  {journal} {Phys. Rev. D}\ }\textbf {\bibinfo {volume} {93}},\ \bibinfo
  {pages} {041701} (\bibinfo {year} {2016})},\ \Eprint
  {http://arxiv.org/abs/1511.01071} {arXiv:1511.01071 [hep-th]} \BibitemShut
  {NoStop}%
\bibitem [{\citenamefont {Peraro}(2019)}]{Peraro:2019svx}%
  \BibitemOpen
  \bibfield  {author} {\bibinfo {author} {\bibfnamefont {T.}~\bibnamefont
  {Peraro}},\ }\href {\doibase 10.1007/JHEP07(2019)031} {\bibfield  {journal}
  {\bibinfo  {journal} {JHEP}\ }\textbf {\bibinfo {volume} {07}},\ \bibinfo
  {pages} {031} (\bibinfo {year} {2019})},\ \Eprint
  {http://arxiv.org/abs/1905.08019} {arXiv:1905.08019 [hep-ph]} \BibitemShut
  {NoStop}%
\bibitem [{\citenamefont {von Manteuffel}\ and\ \citenamefont
  {Schabinger}(2015)}]{vonManteuffel:2014ixa}%
  \BibitemOpen
  \bibfield  {author} {\bibinfo {author} {\bibfnamefont {A.}~\bibnamefont {von
  Manteuffel}}\ and\ \bibinfo {author} {\bibfnamefont {R.~M.}\ \bibnamefont
  {Schabinger}},\ }\href {\doibase 10.1016/j.physletb.2015.03.029} {\bibfield
  {journal} {\bibinfo  {journal} {Phys. Lett. B}\ }\textbf {\bibinfo {volume}
  {744}},\ \bibinfo {pages} {101} (\bibinfo {year} {2015})},\ \Eprint
  {http://arxiv.org/abs/1406.4513} {arXiv:1406.4513 [hep-ph]} \BibitemShut
  {NoStop}%
\bibitem [{\citenamefont {Usovitsch}(2020)}]{Usovitsch:2020jrk}%
  \BibitemOpen
  \bibfield  {author} {\bibinfo {author} {\bibfnamefont {J.}~\bibnamefont
  {Usovitsch}},\ }\href@noop {} {\  (\bibinfo {year} {2020})},\ \Eprint
  {http://arxiv.org/abs/2002.08173} {arXiv:2002.08173 [hep-ph]} \BibitemShut
  {NoStop}%
\bibitem [{\citenamefont {Smirnov}\ and\ \citenamefont
  {Smirnov}(2020)}]{Smirnov:2020quc}%
  \BibitemOpen
  \bibfield  {author} {\bibinfo {author} {\bibfnamefont {A.~V.}\ \bibnamefont
  {Smirnov}}\ and\ \bibinfo {author} {\bibfnamefont {V.~A.}\ \bibnamefont
  {Smirnov}},\ }\href {\doibase 10.1016/j.nuclphysb.2020.115213} {\bibfield
  {journal} {\bibinfo  {journal} {Nucl. Phys. B}\ }\textbf {\bibinfo {volume}
  {960}},\ \bibinfo {pages} {115213} (\bibinfo {year} {2020})},\ \Eprint
  {http://arxiv.org/abs/2002.08042} {arXiv:2002.08042 [hep-ph]} \BibitemShut
  {NoStop}%
\bibitem [{\citenamefont {Gluza}\ \emph {et~al.}(2011)\citenamefont {Gluza},
  \citenamefont {Kajda},\ and\ \citenamefont {Kosower}}]{Gluza:2010ws}%
  \BibitemOpen
  \bibfield  {author} {\bibinfo {author} {\bibfnamefont {J.}~\bibnamefont
  {Gluza}}, \bibinfo {author} {\bibfnamefont {K.}~\bibnamefont {Kajda}}, \ and\
  \bibinfo {author} {\bibfnamefont {D.~A.}\ \bibnamefont {Kosower}},\ }\href
  {\doibase 10.1103/PhysRevD.83.045012} {\bibfield  {journal} {\bibinfo
  {journal} {Phys. Rev. D}\ }\textbf {\bibinfo {volume} {83}},\ \bibinfo
  {pages} {045012} (\bibinfo {year} {2011})},\ \Eprint
  {http://arxiv.org/abs/1009.0472} {arXiv:1009.0472 [hep-th]} \BibitemShut
  {NoStop}%
\bibitem [{\citenamefont {Schabinger}(2012)}]{Schabinger:2011dz}%
  \BibitemOpen
  \bibfield  {author} {\bibinfo {author} {\bibfnamefont {R.~M.}\ \bibnamefont
  {Schabinger}},\ }\href {\doibase 10.1007/JHEP01(2012)077} {\bibfield
  {journal} {\bibinfo  {journal} {JHEP}\ }\textbf {\bibinfo {volume} {01}},\
  \bibinfo {pages} {077} (\bibinfo {year} {2012})},\ \Eprint
  {http://arxiv.org/abs/1111.4220} {arXiv:1111.4220 [hep-ph]} \BibitemShut
  {NoStop}%
\bibitem [{\citenamefont {Ita}(2016)}]{Ita:2015tya}%
  \BibitemOpen
  \bibfield  {author} {\bibinfo {author} {\bibfnamefont {H.}~\bibnamefont
  {Ita}},\ }\href {\doibase 10.1103/PhysRevD.94.116015} {\bibfield  {journal}
  {\bibinfo  {journal} {Phys. Rev. D}\ }\textbf {\bibinfo {volume} {94}},\
  \bibinfo {pages} {116015} (\bibinfo {year} {2016})},\ \Eprint
  {http://arxiv.org/abs/1510.05626} {arXiv:1510.05626 [hep-th]} \BibitemShut
  {NoStop}%
\bibitem [{\citenamefont {B{\"o}hm}\ \emph {et~al.}(2018)\citenamefont
  {B{\"o}hm}, \citenamefont {Georgoudis}, \citenamefont {Larsen}, \citenamefont
  {Schulze},\ and\ \citenamefont {Zhang}}]{Bohm:2017qme}%
  \BibitemOpen
  \bibfield  {author} {\bibinfo {author} {\bibfnamefont {J.}~\bibnamefont
  {B{\"o}hm}}, \bibinfo {author} {\bibfnamefont {A.}~\bibnamefont
  {Georgoudis}}, \bibinfo {author} {\bibfnamefont {K.~J.}\ \bibnamefont
  {Larsen}}, \bibinfo {author} {\bibfnamefont {M.}~\bibnamefont {Schulze}}, \
  and\ \bibinfo {author} {\bibfnamefont {Y.}~\bibnamefont {Zhang}},\ }\href
  {\doibase 10.1103/PhysRevD.98.025023} {\bibfield  {journal} {\bibinfo
  {journal} {Phys. Rev. D}\ }\textbf {\bibinfo {volume} {98}},\ \bibinfo
  {pages} {025023} (\bibinfo {year} {2018})},\ \Eprint
  {http://arxiv.org/abs/1712.09737} {arXiv:1712.09737 [hep-th]} \BibitemShut
  {NoStop}%
\bibitem [{\citenamefont {B\"ohm}\ \emph {et~al.}(2018)\citenamefont {B\"ohm},
  \citenamefont {Georgoudis}, \citenamefont {Larsen}, \citenamefont
  {Sch\"onemann},\ and\ \citenamefont {Zhang}}]{Bohm:2018bdy}%
  \BibitemOpen
  \bibfield  {author} {\bibinfo {author} {\bibfnamefont {J.}~\bibnamefont
  {B\"ohm}}, \bibinfo {author} {\bibfnamefont {A.}~\bibnamefont {Georgoudis}},
  \bibinfo {author} {\bibfnamefont {K.~J.}\ \bibnamefont {Larsen}}, \bibinfo
  {author} {\bibfnamefont {H.}~\bibnamefont {Sch\"onemann}}, \ and\ \bibinfo
  {author} {\bibfnamefont {Y.}~\bibnamefont {Zhang}},\ }\href {\doibase
  10.1007/JHEP09(2018)024} {\bibfield  {journal} {\bibinfo  {journal} {JHEP}\
  }\textbf {\bibinfo {volume} {09}},\ \bibinfo {pages} {024} (\bibinfo {year}
  {2018})},\ \Eprint {http://arxiv.org/abs/1805.01873} {arXiv:1805.01873
  [hep-th]} \BibitemShut {NoStop}%
\bibitem [{\citenamefont {Wu}\ \emph {et~al.}(2024)\citenamefont {Wu},
  \citenamefont {Boehm}, \citenamefont {Ma}, \citenamefont {Xu},\ and\
  \citenamefont {Zhang}}]{Wu:2023upw}%
  \BibitemOpen
  \bibfield  {author} {\bibinfo {author} {\bibfnamefont {Z.}~\bibnamefont
  {Wu}}, \bibinfo {author} {\bibfnamefont {J.}~\bibnamefont {Boehm}}, \bibinfo
  {author} {\bibfnamefont {R.}~\bibnamefont {Ma}}, \bibinfo {author}
  {\bibfnamefont {H.}~\bibnamefont {Xu}}, \ and\ \bibinfo {author}
  {\bibfnamefont {Y.}~\bibnamefont {Zhang}},\ }\href {\doibase
  10.1016/j.cpc.2023.108999} {\bibfield  {journal} {\bibinfo  {journal}
  {Comput. Phys. Commun.}\ }\textbf {\bibinfo {volume} {295}},\ \bibinfo
  {pages} {108999} (\bibinfo {year} {2024})},\ \Eprint
  {http://arxiv.org/abs/2305.08783} {arXiv:2305.08783 [hep-ph]} \BibitemShut
  {NoStop}%
\bibitem [{\citenamefont {Grozin}\ \emph {et~al.}(2006)\citenamefont {Grozin},
  \citenamefont {Smirnov},\ and\ \citenamefont {Smirnov}}]{Grozin:2006xm}%
  \BibitemOpen
  \bibfield  {author} {\bibinfo {author} {\bibfnamefont {A.~G.}\ \bibnamefont
  {Grozin}}, \bibinfo {author} {\bibfnamefont {A.~V.}\ \bibnamefont {Smirnov}},
  \ and\ \bibinfo {author} {\bibfnamefont {V.~A.}\ \bibnamefont {Smirnov}},\
  }\href {\doibase 10.1088/1126-6708/2006/11/022} {\bibfield  {journal}
  {\bibinfo  {journal} {JHEP}\ }\textbf {\bibinfo {volume} {11}},\ \bibinfo
  {pages} {022} (\bibinfo {year} {2006})},\ \Eprint
  {http://arxiv.org/abs/hep-ph/0609280} {arXiv:hep-ph/0609280} \BibitemShut
  {NoStop}%
\bibitem [{\citenamefont {Smirnov}\ and\ \citenamefont {Zeng}(2026)}]{FIRE7}%
  \BibitemOpen
  \bibfield  {author} {\bibinfo {author} {\bibfnamefont {A.~V.}\ \bibnamefont
  {Smirnov}}\ and\ \bibinfo {author} {\bibfnamefont {M.}~\bibnamefont {Zeng}},\
  }\href {\doibase 10.1016/j.cpc.2026.110200} {\bibfield  {journal} {\bibinfo
  {journal} {Comput. Phys. Commun.}\ }\textbf {\bibinfo {volume} {325}},\
  \bibinfo {pages} {110200} (\bibinfo {year} {2026})},\ \Eprint
  {http://arxiv.org/abs/2510.07150} {arXiv:2510.07150 [hep-ph]} \BibitemShut
  {NoStop}%
\bibitem [{\citenamefont {Guan}\ \emph {et~al.}(2025)\citenamefont {Guan},
  \citenamefont {Liu}, \citenamefont {Ma},\ and\ \citenamefont
  {Wu}}]{Guan:2024byi}%
  \BibitemOpen
  \bibfield  {author} {\bibinfo {author} {\bibfnamefont {X.}~\bibnamefont
  {Guan}}, \bibinfo {author} {\bibfnamefont {X.}~\bibnamefont {Liu}}, \bibinfo
  {author} {\bibfnamefont {Y.-Q.}\ \bibnamefont {Ma}}, \ and\ \bibinfo {author}
  {\bibfnamefont {W.-H.}\ \bibnamefont {Wu}},\ }\href {\doibase
  10.1016/j.cpc.2025.109538} {\bibfield  {journal} {\bibinfo  {journal}
  {Comput. Phys. Commun.}\ }\textbf {\bibinfo {volume} {310}},\ \bibinfo
  {pages} {109538} (\bibinfo {year} {2025})},\ \Eprint
  {http://arxiv.org/abs/2405.14621} {arXiv:2405.14621 [hep-ph]} \BibitemShut
  {NoStop}%
\bibitem [{\citenamefont {Lange}\ \emph {et~al.}(2026)\citenamefont {Lange},
  \citenamefont {Usovitsch},\ and\ \citenamefont {Wu}}]{Lange:2025fba}%
  \BibitemOpen
  \bibfield  {author} {\bibinfo {author} {\bibfnamefont {F.}~\bibnamefont
  {Lange}}, \bibinfo {author} {\bibfnamefont {J.}~\bibnamefont {Usovitsch}}, \
  and\ \bibinfo {author} {\bibfnamefont {Z.}~\bibnamefont {Wu}},\ }\href
  {\doibase 10.1016/j.cpc.2025.109999} {\bibfield  {journal} {\bibinfo
  {journal} {Comput. Phys. Commun.}\ }\textbf {\bibinfo {volume} {322}},\
  \bibinfo {pages} {109999} (\bibinfo {year} {2026})},\ \Eprint
  {http://arxiv.org/abs/2505.20197} {arXiv:2505.20197 [hep-ph]} \BibitemShut
  {NoStop}%
\bibitem [{\citenamefont {Berman}\ \emph {et~al.}(2026)\citenamefont {Berman},
  \citenamefont {Charton}, \citenamefont {Luna}, \citenamefont {Wilhelm},\ and\
  \citenamefont {Zeng}}]{Berman:2026jgq}%
  \BibitemOpen
  \bibfield  {author} {\bibinfo {author} {\bibfnamefont {J.}~\bibnamefont
  {Berman}}, \bibinfo {author} {\bibfnamefont {F.}~\bibnamefont {Charton}},
  \bibinfo {author} {\bibfnamefont {A.}~\bibnamefont {Luna}}, \bibinfo {author}
  {\bibfnamefont {M.}~\bibnamefont {Wilhelm}}, \ and\ \bibinfo {author}
  {\bibfnamefont {M.}~\bibnamefont {Zeng}},\ }\href@noop {} {\  (\bibinfo
  {year} {2026})},\ \Eprint {http://arxiv.org/abs/2606.10698} {arXiv:2606.10698
  [hep-ph]} \BibitemShut {NoStop}%
\bibitem [{\citenamefont {Maierh\"ofer}\ \emph {et~al.}(2018)\citenamefont
  {Maierh\"ofer}, \citenamefont {Usovitsch},\ and\ \citenamefont
  {Uwer}}]{Maierhofer:2017gsa}%
  \BibitemOpen
  \bibfield  {author} {\bibinfo {author} {\bibfnamefont {P.}~\bibnamefont
  {Maierh\"ofer}}, \bibinfo {author} {\bibfnamefont {J.}~\bibnamefont
  {Usovitsch}}, \ and\ \bibinfo {author} {\bibfnamefont {P.}~\bibnamefont
  {Uwer}},\ }\href {\doibase 10.1016/j.cpc.2018.04.012} {\bibfield  {journal}
  {\bibinfo  {journal} {Comput. Phys. Commun.}\ }\textbf {\bibinfo {volume}
  {230}},\ \bibinfo {pages} {99} (\bibinfo {year} {2018})},\ \Eprint
  {http://arxiv.org/abs/1705.05610} {arXiv:1705.05610 [hep-ph]} \BibitemShut
  {NoStop}%
\bibitem [{\citenamefont {Klappert}\ \emph {et~al.}(2021)\citenamefont
  {Klappert}, \citenamefont {Lange}, \citenamefont {Maierh{\"o}fer},\ and\
  \citenamefont {Usovitsch}}]{Klappert:2020nbg}%
  \BibitemOpen
  \bibfield  {author} {\bibinfo {author} {\bibfnamefont {J.}~\bibnamefont
  {Klappert}}, \bibinfo {author} {\bibfnamefont {F.}~\bibnamefont {Lange}},
  \bibinfo {author} {\bibfnamefont {P.}~\bibnamefont {Maierh{\"o}fer}}, \ and\
  \bibinfo {author} {\bibfnamefont {J.}~\bibnamefont {Usovitsch}},\ }\href
  {\doibase 10.1016/j.cpc.2021.108024} {\bibfield  {journal} {\bibinfo
  {journal} {Comput. Phys. Commun.}\ }\textbf {\bibinfo {volume} {266}},\
  \bibinfo {pages} {108024} (\bibinfo {year} {2021})},\ \Eprint
  {http://arxiv.org/abs/2008.06494} {arXiv:2008.06494 [hep-ph]} \BibitemShut
  {NoStop}%
\bibitem [{\citenamefont {Magerya}(2022)}]{Magerya:2022hvj}%
  \BibitemOpen
  \bibfield  {author} {\bibinfo {author} {\bibfnamefont {V.}~\bibnamefont
  {Magerya}},\ }\href@noop {} {\  (\bibinfo {year} {2022})},\ \Eprint
  {http://arxiv.org/abs/2211.03572} {arXiv:2211.03572 [physics.data-an]}
  \BibitemShut {NoStop}%
\bibitem [{\citenamefont {Lee}(2015)}]{Lee:2014ioa}%
  \BibitemOpen
  \bibfield  {author} {\bibinfo {author} {\bibfnamefont {R.~N.}\ \bibnamefont
  {Lee}},\ }\href {\doibase 10.1007/JHEP04(2015)108} {\bibfield  {journal}
  {\bibinfo  {journal} {JHEP}\ }\textbf {\bibinfo {volume} {04}},\ \bibinfo
  {pages} {108} (\bibinfo {year} {2015})},\ \Eprint
  {http://arxiv.org/abs/1411.0911} {arXiv:1411.0911 [hep-ph]} \BibitemShut
  {NoStop}%
\bibitem [{\citenamefont {Adams}\ and\ \citenamefont
  {Weinzierl}(2018)}]{Adams:2018yfj}%
  \BibitemOpen
  \bibfield  {author} {\bibinfo {author} {\bibfnamefont {L.}~\bibnamefont
  {Adams}}\ and\ \bibinfo {author} {\bibfnamefont {S.}~\bibnamefont
  {Weinzierl}},\ }\href {\doibase 10.1016/j.physletb.2018.04.002} {\bibfield
  {journal} {\bibinfo  {journal} {Phys. Lett. B}\ }\textbf {\bibinfo {volume}
  {781}},\ \bibinfo {pages} {270} (\bibinfo {year} {2018})},\ \Eprint
  {http://arxiv.org/abs/1802.05020} {arXiv:1802.05020 [hep-ph]} \BibitemShut
  {NoStop}%
\bibitem [{\citenamefont {Dlapa}\ \emph
  {et~al.}(2023{\natexlab{b}})\citenamefont {Dlapa}, \citenamefont {Henn},\
  and\ \citenamefont {Wagner}}]{Dlapa:2022wdu}%
  \BibitemOpen
  \bibfield  {author} {\bibinfo {author} {\bibfnamefont {C.}~\bibnamefont
  {Dlapa}}, \bibinfo {author} {\bibfnamefont {J.~M.}\ \bibnamefont {Henn}}, \
  and\ \bibinfo {author} {\bibfnamefont {F.~J.}\ \bibnamefont {Wagner}},\
  }\href {\doibase 10.1007/JHEP08(2023)120} {\bibfield  {journal} {\bibinfo
  {journal} {JHEP}\ }\textbf {\bibinfo {volume} {08}},\ \bibinfo {pages} {120}
  (\bibinfo {year} {2023}{\natexlab{b}})},\ \Eprint
  {http://arxiv.org/abs/2211.16357} {arXiv:2211.16357 [hep-ph]} \BibitemShut
  {NoStop}%
\bibitem [{\citenamefont {Wang}(1981)}]{Wang:1981}%
  \BibitemOpen
  \bibfield  {author} {\bibinfo {author} {\bibfnamefont {P.~S.}\ \bibnamefont
  {Wang}},\ }in\ \href {\doibase 10.1145/800206.806398} {\emph {\bibinfo
  {booktitle} {Proceedings of the Fourth ACM Symposium on Symbolic and
  Algebraic Computation}}},\ \bibinfo {series and number} {SYMSAC '81}\
  (\bibinfo  {publisher} {Association for Computing Machinery},\ \bibinfo
  {address} {New York, NY, USA},\ \bibinfo {year} {1981})\ p.\ \bibinfo {pages}
  {212–217}\BibitemShut {NoStop}%
\bibitem [{\citenamefont {P{\"o}gel}\ \emph
  {et~al.}(2023{\natexlab{a}})\citenamefont {P{\"o}gel}, \citenamefont {Wang},\
  and\ \citenamefont {Weinzierl}}]{Pogel:2022ken}%
  \BibitemOpen
  \bibfield  {author} {\bibinfo {author} {\bibfnamefont {S.}~\bibnamefont
  {P{\"o}gel}}, \bibinfo {author} {\bibfnamefont {X.}~\bibnamefont {Wang}}, \
  and\ \bibinfo {author} {\bibfnamefont {S.}~\bibnamefont {Weinzierl}},\ }\href
  {\doibase 10.1103/PhysRevLett.130.101601} {\bibfield  {journal} {\bibinfo
  {journal} {Phys. Rev. Lett.}\ }\textbf {\bibinfo {volume} {130}},\ \bibinfo
  {pages} {101601} (\bibinfo {year} {2023}{\natexlab{a}})},\ \Eprint
  {http://arxiv.org/abs/2211.04292} {arXiv:2211.04292 [hep-th]} \BibitemShut
  {NoStop}%
\bibitem [{\citenamefont {P{\"o}gel}\ \emph
  {et~al.}(2023{\natexlab{b}})\citenamefont {P{\"o}gel}, \citenamefont {Wang},\
  and\ \citenamefont {Weinzierl}}]{Pogel:2022vat}%
  \BibitemOpen
  \bibfield  {author} {\bibinfo {author} {\bibfnamefont {S.}~\bibnamefont
  {P{\"o}gel}}, \bibinfo {author} {\bibfnamefont {X.}~\bibnamefont {Wang}}, \
  and\ \bibinfo {author} {\bibfnamefont {S.}~\bibnamefont {Weinzierl}},\ }\href
  {\doibase 10.1007/JHEP04(2023)117} {\bibfield  {journal} {\bibinfo  {journal}
  {JHEP}\ }\textbf {\bibinfo {volume} {04}},\ \bibinfo {pages} {117} (\bibinfo
  {year} {2023}{\natexlab{b}})},\ \Eprint {http://arxiv.org/abs/2212.08908}
  {arXiv:2212.08908 [hep-th]} \BibitemShut {NoStop}%
\bibitem [{\citenamefont {G{\"o}rges}\ \emph {et~al.}(2023)\citenamefont
  {G{\"o}rges}, \citenamefont {Nega}, \citenamefont {Tancredi},\ and\
  \citenamefont {Wagner}}]{Gorges:2023zgv}%
  \BibitemOpen
  \bibfield  {author} {\bibinfo {author} {\bibfnamefont {L.}~\bibnamefont
  {G{\"o}rges}}, \bibinfo {author} {\bibfnamefont {C.}~\bibnamefont {Nega}},
  \bibinfo {author} {\bibfnamefont {L.}~\bibnamefont {Tancredi}}, \ and\
  \bibinfo {author} {\bibfnamefont {F.~J.}\ \bibnamefont {Wagner}},\ }\href
  {\doibase 10.1007/JHEP07(2023)206} {\bibfield  {journal} {\bibinfo  {journal}
  {JHEP}\ }\textbf {\bibinfo {volume} {07}},\ \bibinfo {pages} {206} (\bibinfo
  {year} {2023})},\ \Eprint {http://arxiv.org/abs/2305.14090} {arXiv:2305.14090
  [hep-th]} \BibitemShut {NoStop}%
\bibitem [{\citenamefont {Duhr}\ \emph {et~al.}(2025)\citenamefont {Duhr},
  \citenamefont {Maggio}, \citenamefont {Nega}, \citenamefont {Sauer},
  \citenamefont {Tancredi},\ and\ \citenamefont {Wagner}}]{Duhr:2025lbz}%
  \BibitemOpen
  \bibfield  {author} {\bibinfo {author} {\bibfnamefont {C.}~\bibnamefont
  {Duhr}}, \bibinfo {author} {\bibfnamefont {S.}~\bibnamefont {Maggio}},
  \bibinfo {author} {\bibfnamefont {C.}~\bibnamefont {Nega}}, \bibinfo {author}
  {\bibfnamefont {B.}~\bibnamefont {Sauer}}, \bibinfo {author} {\bibfnamefont
  {L.}~\bibnamefont {Tancredi}}, \ and\ \bibinfo {author} {\bibfnamefont
  {F.~J.}\ \bibnamefont {Wagner}},\ }\href {\doibase 10.1007/JHEP06(2025)128}
  {\bibfield  {journal} {\bibinfo  {journal} {JHEP}\ }\textbf {\bibinfo
  {volume} {06}},\ \bibinfo {pages} {128} (\bibinfo {year} {2025})},\ \Eprint
  {http://arxiv.org/abs/2503.20655} {arXiv:2503.20655 [hep-th]} \BibitemShut
  {NoStop}%
\bibitem [{\citenamefont {Bree}\ \emph
  {et~al.}(2026{\natexlab{a}})\citenamefont {Bree} \emph
  {et~al.}}]{Bree:2025maw}%
  \BibitemOpen
  \bibfield  {author} {\bibinfo {author} {\bibfnamefont {I.}~\bibnamefont
  {Bree}} \emph {et~al.} (\bibinfo {collaboration} {{\ensuremath{\epsilon}}}),\
  }\href {\doibase 10.1103/pyt8-d7rt} {\bibfield  {journal} {\bibinfo
  {journal} {Phys. Rev. Lett.}\ }\textbf {\bibinfo {volume} {136}},\ \bibinfo
  {pages} {241602} (\bibinfo {year} {2026}{\natexlab{a}})},\ \Eprint
  {http://arxiv.org/abs/2506.09124} {arXiv:2506.09124 [hep-th]} \BibitemShut
  {NoStop}%
\bibitem [{\citenamefont {Bree}\ \emph
  {et~al.}(2026{\natexlab{b}})\citenamefont {Bree} \emph
  {et~al.}}]{Bree:2025tug}%
  \BibitemOpen
  \bibfield  {author} {\bibinfo {author} {\bibfnamefont {I.}~\bibnamefont
  {Bree}} \emph {et~al.} (\bibinfo {collaboration} {{\ensuremath{\epsilon}}}),\
  }\href {\doibase 10.1103/mjpn-61yv} {\bibfield  {journal} {\bibinfo
  {journal} {Phys. Rev. D}\ }\textbf {\bibinfo {volume} {113}},\ \bibinfo
  {pages} {116019} (\bibinfo {year} {2026}{\natexlab{b}})},\ \Eprint
  {http://arxiv.org/abs/2511.15381} {arXiv:2511.15381 [hep-th]} \BibitemShut
  {NoStop}%
\bibitem [{\citenamefont {Forner}\ \emph {et~al.}(2026)\citenamefont {Forner},
  \citenamefont {Mella}, \citenamefont {Nega}, \citenamefont {Tancredi},\ and\
  \citenamefont {Wagner}}]{Forner:2026vby}%
  \BibitemOpen
  \bibfield  {author} {\bibinfo {author} {\bibfnamefont {F.}~\bibnamefont
  {Forner}}, \bibinfo {author} {\bibfnamefont {C.~C.}\ \bibnamefont {Mella}},
  \bibinfo {author} {\bibfnamefont {C.}~\bibnamefont {Nega}}, \bibinfo {author}
  {\bibfnamefont {L.}~\bibnamefont {Tancredi}}, \ and\ \bibinfo {author}
  {\bibfnamefont {F.~J.}\ \bibnamefont {Wagner}},\ }\href {\doibase
  10.1007/JHEP10(2026)213} {\bibfield  {journal} {\bibinfo  {journal} {JHEP}\
  }\textbf {\bibinfo {volume} {10}},\ \bibinfo {pages} {213} (\bibinfo {year}
  {2026})},\ \Eprint {http://arxiv.org/abs/2604.25270} {arXiv:2604.25270
  [hep-th]} \BibitemShut {NoStop}%
\bibitem [{\citenamefont {Frellesvig}\ \emph {et~al.}(2024)\citenamefont
  {Frellesvig}, \citenamefont {Morales},\ and\ \citenamefont
  {Wilhelm}}]{Frellesvig:2023bbf}%
  \BibitemOpen
  \bibfield  {author} {\bibinfo {author} {\bibfnamefont {H.}~\bibnamefont
  {Frellesvig}}, \bibinfo {author} {\bibfnamefont {R.}~\bibnamefont {Morales}},
  \ and\ \bibinfo {author} {\bibfnamefont {M.}~\bibnamefont {Wilhelm}},\ }\href
  {\doibase 10.1103/PhysRevLett.132.201602} {\bibfield  {journal} {\bibinfo
  {journal} {Phys. Rev. Lett.}\ }\textbf {\bibinfo {volume} {132}},\ \bibinfo
  {pages} {201602} (\bibinfo {year} {2024})},\ \Eprint
  {http://arxiv.org/abs/2312.11371} {arXiv:2312.11371 [hep-th]} \BibitemShut
  {NoStop}%
\bibitem [{\citenamefont {Klemm}\ \emph {et~al.}(2024)\citenamefont {Klemm},
  \citenamefont {Nega}, \citenamefont {Sauer},\ and\ \citenamefont
  {Plefka}}]{Klemm:2024wtd}%
  \BibitemOpen
  \bibfield  {author} {\bibinfo {author} {\bibfnamefont {A.}~\bibnamefont
  {Klemm}}, \bibinfo {author} {\bibfnamefont {C.}~\bibnamefont {Nega}},
  \bibinfo {author} {\bibfnamefont {B.}~\bibnamefont {Sauer}}, \ and\ \bibinfo
  {author} {\bibfnamefont {J.}~\bibnamefont {Plefka}},\ }\href {\doibase
  10.1103/PhysRevD.109.124046} {\bibfield  {journal} {\bibinfo  {journal}
  {Phys. Rev. D}\ }\textbf {\bibinfo {volume} {109}},\ \bibinfo {pages}
  {124046} (\bibinfo {year} {2024})},\ \Eprint
  {http://arxiv.org/abs/2401.07899} {arXiv:2401.07899 [hep-th]} \BibitemShut
  {NoStop}%
\bibitem [{\citenamefont {Brammer}\ \emph {et~al.}(2025)\citenamefont
  {Brammer}, \citenamefont {Frellesvig}, \citenamefont {Morales},\ and\
  \citenamefont {Wilhelm}}]{Brammer:2025rqo}%
  \BibitemOpen
  \bibfield  {author} {\bibinfo {author} {\bibfnamefont {D.}~\bibnamefont
  {Brammer}}, \bibinfo {author} {\bibfnamefont {H.}~\bibnamefont {Frellesvig}},
  \bibinfo {author} {\bibfnamefont {R.}~\bibnamefont {Morales}}, \ and\
  \bibinfo {author} {\bibfnamefont {M.}~\bibnamefont {Wilhelm}},\ }\href
  {\doibase 10.1007/JHEP10(2025)212} {\bibfield  {journal} {\bibinfo  {journal}
  {JHEP}\ }\textbf {\bibinfo {volume} {10}},\ \bibinfo {pages} {212} (\bibinfo
  {year} {2025})},\ \Eprint {http://arxiv.org/abs/2505.10274} {arXiv:2505.10274
  [hep-th]} \BibitemShut {NoStop}%
\bibitem [{\citenamefont {Frellesvig}\ \emph {et~al.}(2025)\citenamefont
  {Frellesvig}, \citenamefont {Morales}, \citenamefont {P{\"o}gel},
  \citenamefont {Weinzierl},\ and\ \citenamefont
  {Wilhelm}}]{Frellesvig:2024rea}%
  \BibitemOpen
  \bibfield  {author} {\bibinfo {author} {\bibfnamefont {H.}~\bibnamefont
  {Frellesvig}}, \bibinfo {author} {\bibfnamefont {R.}~\bibnamefont {Morales}},
  \bibinfo {author} {\bibfnamefont {S.}~\bibnamefont {P{\"o}gel}}, \bibinfo
  {author} {\bibfnamefont {S.}~\bibnamefont {Weinzierl}}, \ and\ \bibinfo
  {author} {\bibfnamefont {M.}~\bibnamefont {Wilhelm}},\ }\href {\doibase
  10.1007/JHEP02(2025)209} {\bibfield  {journal} {\bibinfo  {journal} {JHEP}\
  }\textbf {\bibinfo {volume} {02}},\ \bibinfo {pages} {209} (\bibinfo {year}
  {2025})},\ \Eprint {http://arxiv.org/abs/2412.12057} {arXiv:2412.12057
  [hep-th]} \BibitemShut {NoStop}%
\bibitem [{\citenamefont {Beneke}\ and\ \citenamefont
  {Smirnov}(1998)}]{Beneke:1997zp}%
  \BibitemOpen
  \bibfield  {author} {\bibinfo {author} {\bibfnamefont {M.}~\bibnamefont
  {Beneke}}\ and\ \bibinfo {author} {\bibfnamefont {V.~A.}\ \bibnamefont
  {Smirnov}},\ }\href {\doibase 10.1016/S0550-3213(98)00138-2} {\bibfield
  {journal} {\bibinfo  {journal} {Nucl. Phys. B}\ }\textbf {\bibinfo {volume}
  {522}},\ \bibinfo {pages} {321} (\bibinfo {year} {1998})},\ \Eprint
  {http://arxiv.org/abs/hep-ph/9711391} {arXiv:hep-ph/9711391} \BibitemShut
  {NoStop}%
\bibitem [{\citenamefont {Jantzen}(2011)}]{Jantzen:2011nz}%
  \BibitemOpen
  \bibfield  {author} {\bibinfo {author} {\bibfnamefont {B.}~\bibnamefont
  {Jantzen}},\ }\href {\doibase 10.1007/JHEP12(2011)076} {\bibfield  {journal}
  {\bibinfo  {journal} {JHEP}\ }\textbf {\bibinfo {volume} {12}},\ \bibinfo
  {pages} {076} (\bibinfo {year} {2011})},\ \Eprint
  {http://arxiv.org/abs/1111.2589} {arXiv:1111.2589 [hep-ph]} \BibitemShut
  {NoStop}%
\bibitem [{\citenamefont {Damour}\ and\ \citenamefont
  {Jaranowski}(2017)}]{Damour:2017ced}%
  \BibitemOpen
  \bibfield  {author} {\bibinfo {author} {\bibfnamefont {T.}~\bibnamefont
  {Damour}}\ and\ \bibinfo {author} {\bibfnamefont {P.}~\bibnamefont
  {Jaranowski}},\ }\href {\doibase 10.1103/PhysRevD.95.084005} {\bibfield
  {journal} {\bibinfo  {journal} {Phys. Rev. D}\ }\textbf {\bibinfo {volume}
  {95}},\ \bibinfo {pages} {084005} (\bibinfo {year} {2017})},\ \Eprint
  {http://arxiv.org/abs/1701.02645} {arXiv:1701.02645 [gr-qc]} \BibitemShut
  {NoStop}%
\bibitem [{\citenamefont {Lee}(2010)}]{Lee:2009dh}%
  \BibitemOpen
  \bibfield  {author} {\bibinfo {author} {\bibfnamefont {R.~N.}\ \bibnamefont
  {Lee}},\ }\href {\doibase 10.1016/j.nuclphysb.2009.12.025} {\bibfield
  {journal} {\bibinfo  {journal} {Nucl. Phys. B}\ }\textbf {\bibinfo {volume}
  {830}},\ \bibinfo {pages} {474} (\bibinfo {year} {2010})},\ \Eprint
  {http://arxiv.org/abs/0911.0252} {arXiv:0911.0252 [hep-ph]} \BibitemShut
  {NoStop}%
\bibitem [{\citenamefont {Lee}\ \emph {et~al.}(2012)\citenamefont {Lee},
  \citenamefont {Smirnov},\ and\ \citenamefont {Smirnov}}]{Lee:2011jt}%
  \BibitemOpen
  \bibfield  {author} {\bibinfo {author} {\bibfnamefont {R.~N.}\ \bibnamefont
  {Lee}}, \bibinfo {author} {\bibfnamefont {A.~V.}\ \bibnamefont {Smirnov}}, \
  and\ \bibinfo {author} {\bibfnamefont {V.~A.}\ \bibnamefont {Smirnov}},\
  }\href {\doibase 10.1016/j.nuclphysb.2011.11.005} {\bibfield  {journal}
  {\bibinfo  {journal} {Nucl. Phys. B}\ }\textbf {\bibinfo {volume} {856}},\
  \bibinfo {pages} {95} (\bibinfo {year} {2012})},\ \Eprint
  {http://arxiv.org/abs/1108.0732} {arXiv:1108.0732 [hep-th]} \BibitemShut
  {NoStop}%
\bibitem [{\citenamefont {Henn}(2015)}]{Henn:2014qga}%
  \BibitemOpen
  \bibfield  {author} {\bibinfo {author} {\bibfnamefont {J.~M.}\ \bibnamefont
  {Henn}},\ }\href {\doibase 10.1088/1751-8113/48/15/153001} {\bibfield
  {journal} {\bibinfo  {journal} {J. Phys. A}\ }\textbf {\bibinfo {volume}
  {48}},\ \bibinfo {pages} {153001} (\bibinfo {year} {2015})},\ \Eprint
  {http://arxiv.org/abs/1412.2296} {arXiv:1412.2296 [hep-ph]} \BibitemShut
  {NoStop}%
\bibitem [{\citenamefont {Ruf}(2023)}]{MRAmplitudes2023}%
  \BibitemOpen
  \bibfield  {author} {\bibinfo {author} {\bibfnamefont {M.}~\bibnamefont
  {Ruf}},\ }\href {https://indico.cern.ch/event/1228963/contributions/5506364/}
  {\enquote {\bibinfo {title} {Towards gravitational scattering at the fifth
  order in $g$},}\ } (\bibinfo {year} {2023}),\ \bibinfo {note} {{Amplitudes
  2023 Conference}}\BibitemShut {NoStop}%
\bibitem [{\citenamefont {Bern}\ \emph
  {et~al.}(2024{\natexlab{c}})\citenamefont {Bern}, \citenamefont {Herrmann},
  \citenamefont {Roiban}, \citenamefont {Ruf}, \citenamefont {Smirnov},
  \citenamefont {Smirnov},\ and\ \citenamefont {Zeng}}]{Bern:2023ccb}%
  \BibitemOpen
  \bibfield  {author} {\bibinfo {author} {\bibfnamefont {Z.}~\bibnamefont
  {Bern}}, \bibinfo {author} {\bibfnamefont {E.}~\bibnamefont {Herrmann}},
  \bibinfo {author} {\bibfnamefont {R.}~\bibnamefont {Roiban}}, \bibinfo
  {author} {\bibfnamefont {M.~S.}\ \bibnamefont {Ruf}}, \bibinfo {author}
  {\bibfnamefont {A.~V.}\ \bibnamefont {Smirnov}}, \bibinfo {author}
  {\bibfnamefont {V.~A.}\ \bibnamefont {Smirnov}}, \ and\ \bibinfo {author}
  {\bibfnamefont {M.}~\bibnamefont {Zeng}},\ }\href {\doibase
  10.1103/PhysRevLett.132.251601} {\bibfield  {journal} {\bibinfo  {journal}
  {Phys. Rev. Lett.}\ }\textbf {\bibinfo {volume} {132}},\ \bibinfo {pages}
  {251601} (\bibinfo {year} {2024}{\natexlab{c}})},\ \Eprint
  {http://arxiv.org/abs/2305.08981} {arXiv:2305.08981 [hep-th]} \BibitemShut
  {NoStop}%
\bibitem [{\citenamefont {Bern}\ \emph {et~al.}()\citenamefont {Bern},
  \citenamefont {Roiban}, \citenamefont {Ruf}, \citenamefont {Sergola},
  \citenamefont {Smith}, \citenamefont {Wilhelm},\ and\ \citenamefont
  {Zeng}}]{ancillaryFile}%
  \BibitemOpen
  \bibfield  {author} {\bibinfo {author} {\bibfnamefont {Z.}~\bibnamefont
  {Bern}}, \bibinfo {author} {\bibfnamefont {R.}~\bibnamefont {Roiban}},
  \bibinfo {author} {\bibfnamefont {M.}~\bibnamefont {Ruf}}, \bibinfo {author}
  {\bibfnamefont {M.}~\bibnamefont {Sergola}}, \bibinfo {author} {\bibfnamefont
  {S.}~\bibnamefont {Smith}}, \bibinfo {author} {\bibfnamefont
  {M.}~\bibnamefont {Wilhelm}}, \ and\ \bibinfo {author} {\bibfnamefont
  {M.}~\bibnamefont {Zeng}},\ }\href@noop {} {\enquote {\bibinfo {title}
  {Ancillary material for this manuscript.}}\ }\BibitemShut {NoStop}%
\bibitem [{\citenamefont {Bern}\ \emph
  {et~al.}(2026{\natexlab{c}})\citenamefont {Bern}, \citenamefont {Jackman},
  \citenamefont {Mansfield},\ and\ \citenamefont {Ruf}}]{Bern:2026oqp}%
  \BibitemOpen
  \bibfield  {author} {\bibinfo {author} {\bibfnamefont {Z.}~\bibnamefont
  {Bern}}, \bibinfo {author} {\bibfnamefont {A.}~\bibnamefont {Jackman}},
  \bibinfo {author} {\bibfnamefont {G.}~\bibnamefont {Mansfield}}, \ and\
  \bibinfo {author} {\bibfnamefont {M.~S.}\ \bibnamefont {Ruf}},\ }\href@noop
  {} {\  (\bibinfo {year} {2026}{\natexlab{c}})},\ \Eprint
  {http://arxiv.org/abs/2603.15383} {arXiv:2603.15383 [hep-th]} \BibitemShut
  {NoStop}%
\bibitem [{\citenamefont {Bini}\ and\ \citenamefont
  {Damour}(2025)}]{Bini:2025vuk}%
  \BibitemOpen
  \bibfield  {author} {\bibinfo {author} {\bibfnamefont {D.}~\bibnamefont
  {Bini}}\ and\ \bibinfo {author} {\bibfnamefont {T.}~\bibnamefont {Damour}},\
  }\href {\doibase 10.1103/8ks7-2blq} {\bibfield  {journal} {\bibinfo
  {journal} {Phys. Rev. D}\ }\textbf {\bibinfo {volume} {112}},\ \bibinfo
  {pages} {044002} (\bibinfo {year} {2025})},\ \Eprint
  {http://arxiv.org/abs/2504.20204} {arXiv:2504.20204 [hep-th]} \BibitemShut
  {NoStop}%
\bibitem [{\citenamefont {Pozzorini}\ and\ \citenamefont
  {Remiddi}(2006)}]{Pozzorini:2005ff}%
  \BibitemOpen
  \bibfield  {author} {\bibinfo {author} {\bibfnamefont {S.}~\bibnamefont
  {Pozzorini}}\ and\ \bibinfo {author} {\bibfnamefont {E.}~\bibnamefont
  {Remiddi}},\ }\href {\doibase 10.1016/j.cpc.2006.05.005} {\bibfield
  {journal} {\bibinfo  {journal} {Comput. Phys. Commun.}\ }\textbf {\bibinfo
  {volume} {175}},\ \bibinfo {pages} {381} (\bibinfo {year} {2006})},\ \Eprint
  {http://arxiv.org/abs/hep-ph/0505041} {arXiv:hep-ph/0505041} \BibitemShut
  {NoStop}%
\bibitem [{\citenamefont {Lee}\ \emph {et~al.}(2018)\citenamefont {Lee},
  \citenamefont {Smirnov},\ and\ \citenamefont {Smirnov}}]{Lee:2017qql}%
  \BibitemOpen
  \bibfield  {author} {\bibinfo {author} {\bibfnamefont {R.~N.}\ \bibnamefont
  {Lee}}, \bibinfo {author} {\bibfnamefont {A.~V.}\ \bibnamefont {Smirnov}}, \
  and\ \bibinfo {author} {\bibfnamefont {V.~A.}\ \bibnamefont {Smirnov}},\
  }\href {\doibase 10.1007/JHEP03(2018)008} {\bibfield  {journal} {\bibinfo
  {journal} {JHEP}\ }\textbf {\bibinfo {volume} {03}},\ \bibinfo {pages} {008}
  (\bibinfo {year} {2018})},\ \Eprint {http://arxiv.org/abs/1709.07525}
  {arXiv:1709.07525 [hep-ph]} \BibitemShut {NoStop}%
\bibitem [{\citenamefont {Moriello}(2020)}]{Moriello:2019yhu}%
  \BibitemOpen
  \bibfield  {author} {\bibinfo {author} {\bibfnamefont {F.}~\bibnamefont
  {Moriello}},\ }\href {\doibase 10.1007/JHEP01(2020)150} {\bibfield  {journal}
  {\bibinfo  {journal} {JHEP}\ }\textbf {\bibinfo {volume} {01}},\ \bibinfo
  {pages} {150} (\bibinfo {year} {2020})},\ \Eprint
  {http://arxiv.org/abs/1907.13234} {arXiv:1907.13234 [hep-ph]} \BibitemShut
  {NoStop}%
\bibitem [{\citenamefont {Hidding}(2021)}]{Hidding:2020ytt}%
  \BibitemOpen
  \bibfield  {author} {\bibinfo {author} {\bibfnamefont {M.}~\bibnamefont
  {Hidding}},\ }\href {\doibase 10.1016/j.cpc.2021.108125} {\bibfield
  {journal} {\bibinfo  {journal} {Comput. Phys. Commun.}\ }\textbf {\bibinfo
  {volume} {269}},\ \bibinfo {pages} {108125} (\bibinfo {year} {2021})},\
  \Eprint {http://arxiv.org/abs/2006.05510} {arXiv:2006.05510 [hep-ph]}
  \BibitemShut {NoStop}%
\bibitem [{\citenamefont {Goldberger}\ and\ \citenamefont
  {Rothstein}(2006{\natexlab{b}})}]{Goldberger:2005cd}%
  \BibitemOpen
  \bibfield  {author} {\bibinfo {author} {\bibfnamefont {W.~D.}\ \bibnamefont
  {Goldberger}}\ and\ \bibinfo {author} {\bibfnamefont {I.~Z.}\ \bibnamefont
  {Rothstein}},\ }\href {\doibase 10.1103/PhysRevD.73.104030} {\bibfield
  {journal} {\bibinfo  {journal} {Phys. Rev. D}\ }\textbf {\bibinfo {volume}
  {73}},\ \bibinfo {pages} {104030} (\bibinfo {year} {2006}{\natexlab{b}})},\
  \Eprint {http://arxiv.org/abs/hep-th/0511133} {arXiv:hep-th/0511133}
  \BibitemShut {NoStop}%
\bibitem [{\citenamefont {Jones}\ and\ \citenamefont
  {Ruf}(2024)}]{Jones:2023ugm}%
  \BibitemOpen
  \bibfield  {author} {\bibinfo {author} {\bibfnamefont {C.~R.~T.}\
  \bibnamefont {Jones}}\ and\ \bibinfo {author} {\bibfnamefont {M.~S.}\
  \bibnamefont {Ruf}},\ }\href {\doibase 10.1007/JHEP03(2024)015} {\bibfield
  {journal} {\bibinfo  {journal} {JHEP}\ }\textbf {\bibinfo {volume} {03}},\
  \bibinfo {pages} {015} (\bibinfo {year} {2024})},\ \Eprint
  {http://arxiv.org/abs/2310.00069} {arXiv:2310.00069 [hep-th]} \BibitemShut
  {NoStop}%
\bibitem [{\citenamefont {Kol}\ \emph {et~al.}(2022)\citenamefont {Kol},
  \citenamefont {O'Connell},\ and\ \citenamefont {Telem}}]{Kol:2021jjc}%
  \BibitemOpen
  \bibfield  {author} {\bibinfo {author} {\bibfnamefont {U.}~\bibnamefont
  {Kol}}, \bibinfo {author} {\bibfnamefont {D.}~\bibnamefont {O'Connell}}, \
  and\ \bibinfo {author} {\bibfnamefont {O.}~\bibnamefont {Telem}},\ }\href
  {\doibase 10.1007/JHEP03(2022)141} {\bibfield  {journal} {\bibinfo  {journal}
  {JHEP}\ }\textbf {\bibinfo {volume} {03}},\ \bibinfo {pages} {141} (\bibinfo
  {year} {2022})},\ \Eprint {http://arxiv.org/abs/2109.12092} {arXiv:2109.12092
  [hep-th]} \BibitemShut {NoStop}%
\bibitem [{\citenamefont {Saavedra}(2026)}]{Saavedra:2026ttk}%
  \BibitemOpen
  \bibfield  {author} {\bibinfo {author} {\bibfnamefont {M.}~\bibnamefont
  {Saavedra}},\ }\href@noop {} {\  (\bibinfo {year} {2026})},\ \Eprint
  {http://arxiv.org/abs/2605.18544} {arXiv:2605.18544 [hep-th]} \BibitemShut
  {NoStop}%
\bibitem [{\citenamefont {Capatti}\ and\ \citenamefont
  {Zeng}(2025)}]{Capatti:2024bid}%
  \BibitemOpen
  \bibfield  {author} {\bibinfo {author} {\bibfnamefont {Z.}~\bibnamefont
  {Capatti}}\ and\ \bibinfo {author} {\bibfnamefont {M.}~\bibnamefont {Zeng}},\
  }\href {\doibase 10.1103/PhysRevD.111.125002} {\bibfield  {journal} {\bibinfo
   {journal} {Phys. Rev. D}\ }\textbf {\bibinfo {volume} {111}},\ \bibinfo
  {pages} {125002} (\bibinfo {year} {2025})},\ \Eprint
  {http://arxiv.org/abs/2412.10864} {arXiv:2412.10864 [hep-th]} \BibitemShut
  {NoStop}%
\bibitem [{\citenamefont {Bautista}\ \emph {et~al.}(2026)\citenamefont
  {Bautista}, \citenamefont {De~Angelis}, \citenamefont {Kosower},
  \citenamefont {O'Connell},\ and\ \citenamefont {Sergola}}]{Bautista:2026ozj}%
  \BibitemOpen
  \bibfield  {author} {\bibinfo {author} {\bibfnamefont {Y.~F.}\ \bibnamefont
  {Bautista}}, \bibinfo {author} {\bibfnamefont {S.}~\bibnamefont
  {De~Angelis}}, \bibinfo {author} {\bibfnamefont {D.~A.}\ \bibnamefont
  {Kosower}}, \bibinfo {author} {\bibfnamefont {D.}~\bibnamefont {O'Connell}},
  \ and\ \bibinfo {author} {\bibfnamefont {M.}~\bibnamefont {Sergola}},\
  }\href@noop {} {\  (\bibinfo {year} {2026})},\ \Eprint
  {http://arxiv.org/abs/2611.31369} {arXiv:2611.31369 [hep-th]} \BibitemShut
  {NoStop}%
\bibitem [{\citenamefont {Damour}(2016)}]{Damour:2016gwp}%
  \BibitemOpen
  \bibfield  {author} {\bibinfo {author} {\bibfnamefont {T.}~\bibnamefont
  {Damour}},\ }\href {\doibase 10.1103/PhysRevD.94.104015} {\bibfield
  {journal} {\bibinfo  {journal} {Phys. Rev. D}\ }\textbf {\bibinfo {volume}
  {94}},\ \bibinfo {pages} {104015} (\bibinfo {year} {2016})},\ \Eprint
  {http://arxiv.org/abs/1609.00354} {arXiv:1609.00354 [gr-qc]} \BibitemShut
  {NoStop}%
\bibitem [{\citenamefont {Antonelli}\ \emph {et~al.}(2019)\citenamefont
  {Antonelli}, \citenamefont {Buonanno}, \citenamefont {Steinhoff},
  \citenamefont {van~de Meent},\ and\ \citenamefont
  {Vines}}]{Antonelli:2019ytb}%
  \BibitemOpen
  \bibfield  {author} {\bibinfo {author} {\bibfnamefont {A.}~\bibnamefont
  {Antonelli}}, \bibinfo {author} {\bibfnamefont {A.}~\bibnamefont {Buonanno}},
  \bibinfo {author} {\bibfnamefont {J.}~\bibnamefont {Steinhoff}}, \bibinfo
  {author} {\bibfnamefont {M.}~\bibnamefont {van~de Meent}}, \ and\ \bibinfo
  {author} {\bibfnamefont {J.}~\bibnamefont {Vines}},\ }\href {\doibase
  10.1103/PhysRevD.99.104004} {\bibfield  {journal} {\bibinfo  {journal} {Phys.
  Rev. D}\ }\textbf {\bibinfo {volume} {99}},\ \bibinfo {pages} {104004}
  (\bibinfo {year} {2019})},\ \Eprint {http://arxiv.org/abs/1901.07102}
  {arXiv:1901.07102 [gr-qc]} \BibitemShut {NoStop}%
\bibitem [{\citenamefont {Damour}\ and\ \citenamefont
  {Rettegno}(2023)}]{Damour:2022ybd}%
  \BibitemOpen
  \bibfield  {author} {\bibinfo {author} {\bibfnamefont {T.}~\bibnamefont
  {Damour}}\ and\ \bibinfo {author} {\bibfnamefont {P.}~\bibnamefont
  {Rettegno}},\ }\href {\doibase 10.1103/PhysRevD.107.064051} {\bibfield
  {journal} {\bibinfo  {journal} {Phys. Rev. D}\ }\textbf {\bibinfo {volume}
  {107}},\ \bibinfo {pages} {064051} (\bibinfo {year} {2023})},\ \Eprint
  {http://arxiv.org/abs/2211.01399} {arXiv:2211.01399 [gr-qc]} \BibitemShut
  {NoStop}%
\bibitem [{\citenamefont {Buonanno}\ \emph
  {et~al.}(2024{\natexlab{a}})\citenamefont {Buonanno}, \citenamefont
  {Jakobsen},\ and\ \citenamefont {Mogull}}]{Buonanno:2024vkx}%
  \BibitemOpen
  \bibfield  {author} {\bibinfo {author} {\bibfnamefont {A.}~\bibnamefont
  {Buonanno}}, \bibinfo {author} {\bibfnamefont {G.~U.}\ \bibnamefont
  {Jakobsen}}, \ and\ \bibinfo {author} {\bibfnamefont {G.}~\bibnamefont
  {Mogull}},\ }\href@noop {} {\  (\bibinfo {year} {2024}{\natexlab{a}})},\
  \Eprint {http://arxiv.org/abs/2402.12342} {arXiv:2402.12342 [gr-qc]}
  \BibitemShut {NoStop}%
\bibitem [{\citenamefont {Buonanno}\ \emph
  {et~al.}(2024{\natexlab{b}})\citenamefont {Buonanno}, \citenamefont {Mogull},
  \citenamefont {Patil},\ and\ \citenamefont {Pompili}}]{Buonanno:2024byg}%
  \BibitemOpen
  \bibfield  {author} {\bibinfo {author} {\bibfnamefont {A.}~\bibnamefont
  {Buonanno}}, \bibinfo {author} {\bibfnamefont {G.}~\bibnamefont {Mogull}},
  \bibinfo {author} {\bibfnamefont {R.}~\bibnamefont {Patil}}, \ and\ \bibinfo
  {author} {\bibfnamefont {L.}~\bibnamefont {Pompili}},\ }\href {\doibase
  10.1103/PhysRevLett.133.211402} {\bibfield  {journal} {\bibinfo  {journal}
  {Phys. Rev. Lett.}\ }\textbf {\bibinfo {volume} {133}},\ \bibinfo {pages}
  {211402} (\bibinfo {year} {2024}{\natexlab{b}})},\ \Eprint
  {http://arxiv.org/abs/2405.19181} {arXiv:2405.19181 [gr-qc]} \BibitemShut
  {NoStop}%
\bibitem [{\citenamefont {Damour}\ \emph {et~al.}(2026)\citenamefont {Damour},
  \citenamefont {Nagar}, \citenamefont {Placidi},\ and\ \citenamefont
  {Rettegno}}]{Damour:2025uka}%
  \BibitemOpen
  \bibfield  {author} {\bibinfo {author} {\bibfnamefont {T.}~\bibnamefont
  {Damour}}, \bibinfo {author} {\bibfnamefont {A.}~\bibnamefont {Nagar}},
  \bibinfo {author} {\bibfnamefont {A.}~\bibnamefont {Placidi}}, \ and\
  \bibinfo {author} {\bibfnamefont {P.}~\bibnamefont {Rettegno}},\ }\href
  {\doibase 10.1103/41sd-g2gb} {\bibfield  {journal} {\bibinfo  {journal}
  {Phys. Rev. D}\ }\textbf {\bibinfo {volume} {113}},\ \bibinfo {pages}
  {024042} (\bibinfo {year} {2026})},\ \Eprint
  {http://arxiv.org/abs/2503.05487} {arXiv:2503.05487 [gr-qc]} \BibitemShut
  {NoStop}%
\bibitem [{\citenamefont {Herrmann}\ \emph
  {et~al.}(2021{\natexlab{b}})\citenamefont {Herrmann}, \citenamefont
  {Parra-Martinez}, \citenamefont {Ruf},\ and\ \citenamefont
  {Zeng}}]{Herrmann:2021lqe}%
  \BibitemOpen
  \bibfield  {author} {\bibinfo {author} {\bibfnamefont {E.}~\bibnamefont
  {Herrmann}}, \bibinfo {author} {\bibfnamefont {J.}~\bibnamefont
  {Parra-Martinez}}, \bibinfo {author} {\bibfnamefont {M.~S.}\ \bibnamefont
  {Ruf}}, \ and\ \bibinfo {author} {\bibfnamefont {M.}~\bibnamefont {Zeng}},\
  }\href {\doibase 10.1103/PhysRevLett.126.201602} {\bibfield  {journal}
  {\bibinfo  {journal} {Phys. Rev. Lett.}\ }\textbf {\bibinfo {volume} {126}},\
  \bibinfo {pages} {201602} (\bibinfo {year} {2021}{\natexlab{b}})},\ \Eprint
  {http://arxiv.org/abs/2101.07255} {arXiv:2101.07255 [hep-th]} \BibitemShut
  {NoStop}%
\bibitem [{\citenamefont {Manohar}\ \emph {et~al.}(2022)\citenamefont
  {Manohar}, \citenamefont {Ridgway},\ and\ \citenamefont
  {Shen}}]{Manohar:2022dea}%
  \BibitemOpen
  \bibfield  {author} {\bibinfo {author} {\bibfnamefont {A.~V.}\ \bibnamefont
  {Manohar}}, \bibinfo {author} {\bibfnamefont {A.~K.}\ \bibnamefont
  {Ridgway}}, \ and\ \bibinfo {author} {\bibfnamefont {C.-H.}\ \bibnamefont
  {Shen}},\ }\href {\doibase 10.1103/PhysRevLett.129.121601} {\bibfield
  {journal} {\bibinfo  {journal} {Phys. Rev. Lett.}\ }\textbf {\bibinfo
  {volume} {129}},\ \bibinfo {pages} {121601} (\bibinfo {year} {2022})},\
  \Eprint {http://arxiv.org/abs/2203.04283} {arXiv:2203.04283 [hep-th]}
  \BibitemShut {NoStop}%
\bibitem [{\citenamefont {van~de Meent}\ \emph {et~al.}(2023)\citenamefont
  {van~de Meent}, \citenamefont {Buonanno}, \citenamefont {Mihaylov},
  \citenamefont {Ossokine}, \citenamefont {Pompili}, \citenamefont {Warburton},
  \citenamefont {Pound}, \citenamefont {Wardell}, \citenamefont {Durkan},\ and\
  \citenamefont {Miller}}]{vandeMeent:2023ols}%
  \BibitemOpen
  \bibfield  {author} {\bibinfo {author} {\bibfnamefont {M.}~\bibnamefont
  {van~de Meent}}, \bibinfo {author} {\bibfnamefont {A.}~\bibnamefont
  {Buonanno}}, \bibinfo {author} {\bibfnamefont {D.~P.}\ \bibnamefont
  {Mihaylov}}, \bibinfo {author} {\bibfnamefont {S.}~\bibnamefont {Ossokine}},
  \bibinfo {author} {\bibfnamefont {L.}~\bibnamefont {Pompili}}, \bibinfo
  {author} {\bibfnamefont {N.}~\bibnamefont {Warburton}}, \bibinfo {author}
  {\bibfnamefont {A.}~\bibnamefont {Pound}}, \bibinfo {author} {\bibfnamefont
  {B.}~\bibnamefont {Wardell}}, \bibinfo {author} {\bibfnamefont
  {L.}~\bibnamefont {Durkan}}, \ and\ \bibinfo {author} {\bibfnamefont
  {J.}~\bibnamefont {Miller}},\ }\href {\doibase 10.1103/PhysRevD.108.124038}
  {\bibfield  {journal} {\bibinfo  {journal} {Phys. Rev. D}\ }\textbf {\bibinfo
  {volume} {108}},\ \bibinfo {pages} {124038} (\bibinfo {year} {2023})},\
  \Eprint {http://arxiv.org/abs/2303.18026} {arXiv:2303.18026 [gr-qc]}
  \BibitemShut {NoStop}%
\bibitem [{\citenamefont {Damour}(2018)}]{Damour:2017zjx}%
  \BibitemOpen
  \bibfield  {author} {\bibinfo {author} {\bibfnamefont {T.}~\bibnamefont
  {Damour}},\ }\href {\doibase 10.1103/PhysRevD.97.044038} {\bibfield
  {journal} {\bibinfo  {journal} {Phys. Rev. D}\ }\textbf {\bibinfo {volume}
  {97}},\ \bibinfo {pages} {044038} (\bibinfo {year} {2018})},\ \Eprint
  {http://arxiv.org/abs/1710.10599} {arXiv:1710.10599 [gr-qc]} \BibitemShut
  {NoStop}%
\bibitem [{\citenamefont {Long}\ \emph {et~al.}(2024)\citenamefont {Long},
  \citenamefont {Whittall},\ and\ \citenamefont {Barack}}]{Long:2024ltn}%
  \BibitemOpen
  \bibfield  {author} {\bibinfo {author} {\bibfnamefont {O.}~\bibnamefont
  {Long}}, \bibinfo {author} {\bibfnamefont {C.}~\bibnamefont {Whittall}}, \
  and\ \bibinfo {author} {\bibfnamefont {L.}~\bibnamefont {Barack}},\ }\href
  {\doibase 10.1103/PhysRevD.110.044039} {\bibfield  {journal} {\bibinfo
  {journal} {Phys. Rev. D}\ }\textbf {\bibinfo {volume} {110}},\ \bibinfo
  {pages} {044039} (\bibinfo {year} {2024})},\ \Eprint
  {http://arxiv.org/abs/2406.08363} {arXiv:2406.08363 [gr-qc]} \BibitemShut
  {NoStop}%
\bibitem [{\citenamefont {Barack}\ \emph {et~al.}(2026)\citenamefont {Barack},
  \citenamefont {Gonzo}, \citenamefont {Leather}, \citenamefont {Long},\ and\
  \citenamefont {Warburton}}]{Barack:2026izc}%
  \BibitemOpen
  \bibfield  {author} {\bibinfo {author} {\bibfnamefont {L.}~\bibnamefont
  {Barack}}, \bibinfo {author} {\bibfnamefont {R.}~\bibnamefont {Gonzo}},
  \bibinfo {author} {\bibfnamefont {B.}~\bibnamefont {Leather}}, \bibinfo
  {author} {\bibfnamefont {O.}~\bibnamefont {Long}}, \ and\ \bibinfo {author}
  {\bibfnamefont {N.}~\bibnamefont {Warburton}},\ }\href {\doibase
  10.1103/pxzz-dl2b} {\bibfield  {journal} {\bibinfo  {journal} {Phys. Rev. D}\
  }\textbf {\bibinfo {volume} {113}},\ \bibinfo {pages} {104042} (\bibinfo
  {year} {2026})},\ \Eprint {http://arxiv.org/abs/2602.10089} {arXiv:2602.10089
  [gr-qc]} \BibitemShut {NoStop}%
\bibitem [{\citenamefont {K{\"a}lin}\ and\ \citenamefont
  {Porto}(2020{\natexlab{b}})}]{Kalin:2019rwq}%
  \BibitemOpen
  \bibfield  {author} {\bibinfo {author} {\bibfnamefont {G.}~\bibnamefont
  {K{\"a}lin}}\ and\ \bibinfo {author} {\bibfnamefont {R.~A.}\ \bibnamefont
  {Porto}},\ }\href {\doibase 10.1007/JHEP01(2020)072} {\bibfield  {journal}
  {\bibinfo  {journal} {JHEP}\ }\textbf {\bibinfo {volume} {01}},\ \bibinfo
  {pages} {072} (\bibinfo {year} {2020}{\natexlab{b}})},\ \Eprint
  {http://arxiv.org/abs/1910.03008} {arXiv:1910.03008 [hep-th]} \BibitemShut
  {NoStop}%
\bibitem [{\citenamefont {K{\"a}lin}\ and\ \citenamefont
  {Porto}(2020{\natexlab{c}})}]{Kalin:2019inp}%
  \BibitemOpen
  \bibfield  {author} {\bibinfo {author} {\bibfnamefont {G.}~\bibnamefont
  {K{\"a}lin}}\ and\ \bibinfo {author} {\bibfnamefont {R.~A.}\ \bibnamefont
  {Porto}},\ }\href {\doibase 10.1007/JHEP02(2020)120} {\bibfield  {journal}
  {\bibinfo  {journal} {JHEP}\ }\textbf {\bibinfo {volume} {02}},\ \bibinfo
  {pages} {120} (\bibinfo {year} {2020}{\natexlab{c}})},\ \Eprint
  {http://arxiv.org/abs/1911.09130} {arXiv:1911.09130 [hep-th]} \BibitemShut
  {NoStop}%
\bibitem [{\citenamefont {Cho}\ \emph {et~al.}(2022)\citenamefont {Cho},
  \citenamefont {K\"alin},\ and\ \citenamefont {Porto}}]{Cho:2021arx}%
  \BibitemOpen
  \bibfield  {author} {\bibinfo {author} {\bibfnamefont {G.}~\bibnamefont
  {Cho}}, \bibinfo {author} {\bibfnamefont {G.}~\bibnamefont {K\"alin}}, \ and\
  \bibinfo {author} {\bibfnamefont {R.~A.}\ \bibnamefont {Porto}},\ }\href
  {\doibase 10.1007/JHEP04(2022)154} {\bibfield  {journal} {\bibinfo  {journal}
  {JHEP}\ }\textbf {\bibinfo {volume} {04}},\ \bibinfo {pages} {154} (\bibinfo
  {year} {2022})},\ \bibinfo {note} {[Erratum: JHEP 07, 002 (2022)]},\ \Eprint
  {http://arxiv.org/abs/2112.03976} {arXiv:2112.03976 [hep-th]} \BibitemShut
  {NoStop}%
\bibitem [{\citenamefont {Khalaf}\ \emph {et~al.}(2026)\citenamefont {Khalaf},
  \citenamefont {Kosower}, \citenamefont {O'Connell}, \citenamefont {Telem},\
  and\ \citenamefont {Yan}}]{Khalaf:2026jaz}%
  \BibitemOpen
  \bibfield  {author} {\bibinfo {author} {\bibfnamefont {M.}~\bibnamefont
  {Khalaf}}, \bibinfo {author} {\bibfnamefont {D.~A.}\ \bibnamefont {Kosower}},
  \bibinfo {author} {\bibfnamefont {D.}~\bibnamefont {O'Connell}}, \bibinfo
  {author} {\bibfnamefont {O.}~\bibnamefont {Telem}}, \ and\ \bibinfo {author}
  {\bibfnamefont {S.}~\bibnamefont {Yan}},\ }\href@noop {} {\  (\bibinfo {year}
  {2026})},\ \Eprint {http://arxiv.org/abs/2611.37852} {arXiv:2611.37852
  [hep-th]} \BibitemShut {NoStop}%
\end{thebibliography}%

\end{document}